\documentclass[11pt]{article} 

\usepackage[a4paper, margin=1in]{geometry}
\usepackage[T1]{fontenc}
\usepackage[utf8]{inputenc}
\usepackage{lmodern}

\usepackage{amsmath, amsthm, amssymb}
\usepackage{mathtools}
\usepackage[scr=boondox]{mathalfa}

\usepackage[style=authoryear, natbib=true, doi=false, url=false, maxcitenames=3, mincitenames=1, maxbibnames=3, minbibnames=1]{biblatex}
\usepackage[colorlinks=true, linkcolor=blue, citecolor=green, filecolor=magenta, urlcolor=cyan]{hyperref}
\usepackage{xurl}

\usepackage{graphicx}
\usepackage{adjustbox}
\usepackage{subcaption}
\usepackage{caption}
\usepackage{tikz}
\usetikzlibrary{arrows.meta,decorations.pathreplacing}

\usepackage{multirow}
\usepackage{makecell}

\usepackage{xcolor}
\usepackage{siunitx}
\usepackage{todonotes}
\usepackage{enumitem}

\newtheorem{theorem}{Theorem}[section]
\newtheorem{corollary}[theorem]{Corollary}

\newtheorem{lemma}[theorem]{Lemma}
\newtheorem{prop}[theorem]{Proposition}

\theoremstyle{definition}
\newtheorem{definition}{Definition}[section]
\newtheorem{assumption}[definition]{Assumption}

\theoremstyle{remark}
\newtheorem{remark}{Remark}[section]

\numberwithin{equation}{section}

\definecolor{green}{rgb}{0.05, 0.5, 0.06}
\definecolor{auburn}{rgb}{0.43, 0.21, 0.1}
\definecolor{orange}{rgb}{0.93, 0.53, 0.18}
\definecolor{red}{rgb}{0.79, 0.0, 0.09}
\definecolor{darkgreen}{rgb}{0.0, 0.5, 0.0}

\newcommand{\mg}{{m}_{g}}

\newcommand{\gammaf}{\gamma}

\newcommand{\eF}{F}
\newcommand{\Sb}{\bar{\mathcal{S}}}
\newcommand{\cS}{\mathcal{S}}

\newcommand{\ab}{\alpha\beta}

\newcommand{\Tf}{T_{f}}
\newcommand{\Tb}{\bar{T}}
\newcommand{\tzr}{t_{0}}
\newcommand{\isEquivTo}[1]{\underset{#1}{\sim}}
\newcommand{\uLo}{\underline{L_o}}
\newcommand{\uLb}{\underline{L_b}}
\newcommand{\uLg}{\underline{L_g}}
\providecommand{\eR}{\mathbb{R}}

\newcommand{\mo}{{m}_{o}}

\newcommand{\Vans}{V_{\mathrm{c}}}

\newcommand{\f}{{u}_{\mathrm{c}}}
\newcommand{\eM}{M}

\newcommand{\cA}{\mathcal{A}}

\newcommand{\Vbau}{V_{\mathrm{u}}}
\newcommand{\flf}{{\f}_{\mathrm{u}}}

\newcommand{\Elf}{e^{\mathrm{u}}}
\newcommand{\Clf}{C_{\mathrm{u}}}

\newcommand{\bRpluss}{(0,+\infty)}

\newcommand{\Lgstar}{g}
\newcommand{\Cf}{C(K, S)}
\newcommand{\Lf}{L}
\newcommand{\Lot}{L_{o,t}}

\newcommand{\Ce}{\mathscr{C}}

\newcommand{\Lof}{L_{o}}
\newcommand{\Lbf}{L_{b}}
\newcommand{\Lgf}{L_{g}}
\newcommand{\kappab}{\kappa_{b}}
\newcommand{\kappag}{\kappa_{g}}

\newcommand{\Aof}{A_{o}}
\newcommand{\Abf}{A_{b}}
\newcommand{\Agf}{A_{g}}

\newcommand{\Kp}{K^{\prime}}
\newcommand{\Sp}{S^{\prime}}

\newcommand{\tY}{Y}

\newcommand{\cL}{\mathcal{L}}

\newcommand{\cV}{\mathcal{V}}

\newcommand{\de}{d}
\def\sp{\mathpunct{,\;}}
\newcommand{\Lim}{\displaystyle\lim}

\newcommand{\kp}{k^{\prime}}

\newcommand{\ello}{\ell_o}
\newcommand{\ellb}{\ell_b}
\newcommand{\ellg}{\ell_g}
\newcommand{\elb}{\ellb}
\newcommand{\elg}{\ellg}
\newcommand{\elo}{\ello}

\newcommand{\Lgsp}{{\Lgstar}^{\prime}}
\newcommand{\Lgss}{{\Lgstar}^{\prime\prime}}

\newcommand{\mup}{{\mu}^{\prime}}

\newcommand{\fp}{u^{\prime}_{\mathrm{c}}}
\newcommand{\fs}{u^{\prime\prime}_{\mathrm{c}}}
\newcommand{\Ep}{E^{\prime}}
\newcommand{\Es}{E^{\prime\prime}}
\newcommand{\Lgp}{\Lgf^{\prime}}
\newcommand{\Lop}{\Lof^{\prime}}
\newcommand{\Lbp}{\Lbf^{\prime}}

\newcommand{\Los}{\Lof^{\prime\prime}}

\DeclareMathOperator*{\argmax}{arg\,max}

\title{Social Cost of Carbon in a Deterministic Climate-Economy Equilibrium Model\footnote{This research benefited from the support of the Chair Stress Test, Risk Management and Financial Steering, led by the French \'Ecole Polytechnique and its Foundation, and sponsored by BNP Paribas. The PhD thesis of Dounia Essaket is supported by a Bloomberg Quant Finance Fellowship.}}
\author{Florian Bourgey\thanks{Bloomberg, Quantitative Research, New York, USA (\href{mailto:fbourgey@bloomberg.net}{fbourgey@bloomberg.net})}, St\'ephane Cr\'epey\thanks{Universit\'e Paris Cit\'e, LPSM, Paris, France (\href{mailto:stephane.crepey@lpsm.paris}{stephane.crepey@lpsm.paris})}, Dounia Essaket\thanks{Universit\'e Paris Cit\'e, LPSM, Paris, France (\href{mailto:essaket@lpsm.paris}{essaket@lpsm.paris})}, Noufel Frikha\thanks{Universit\'e Paris 1 Panth\'eon-Sorbonne, CES, Paris, France (\href{mailto:noufel.frikha@univ-paris1.fr}{noufel.frikha@univ-paris1.fr})}, Gauthier Vermandel\thanks{CMAP, Institut Polytechnique de Paris, Palaiseau, France (\href{mailto:gauthier.vermandel@polytechnique.edu}{gauthier.vermandel@polytechnique.edu})}}

\def\tax{\tau}
\begin{document}

\maketitle

\begin{abstract}
What if carbon policy required, starting today, that the atmospheric carbon stock never increase? We study this mandate in a brown-green extension of the climate-economy model of Golosov et al.~[``Optimal taxes on fossil fuel in general equilibrium'', \emph{Econometrica}, 2014]. There, the optimal carbon tax is obtained from first-order conditions, as the tax under which the market equilibrium replicates the planner's allocation. For the model with the mandate, we solve the planner's Bellman equation: under full capital depreciation and an elasticity of substitution between the two energy sources below one, we derive the stationary value function analytically. We define the tax as the gap between the marginal products of brown and final-good labor, divided by emissions per unit of brown labor, that is, the value of emitting one more unit at the planner's optimum, and show that, in the stationary regime, it equals the Golosov et al.\ tax under geometric carbon decay, evaluated at the constrained allocation and adjusted for a one-period delay in damages, plus a premium proportional to the mandate's multiplier. Below a threshold on the excess carbon stock, the stock constraint binds and emissions exactly offset natural carbon removal; at and above it, the premium vanishes.
\end{abstract}



\section{Introduction}
Determining the optimal price of carbon is one of the central problems in climate economics. Key contributions are the integrated assessment framework of~\textcite{nordhaus2013} and the dynamic general equilibrium model of~\textcite{golosov2014optimal}, who derive a tractable expression for the social cost of carbon in a multi-sector neoclassical growth model with climate damage. Their analysis characterizes the optimal carbon tax via first-order conditions, yielding an explicit formula for the Pigouvian tax in terms of output, the damage parameter, the discount factor and the decay structure of atmospheric carbon.

A growing literature has extended this framework to richer uncertainty structures. Simulation-based approaches, including the Dynamic Stochastic Integrated Climate-Economy (DSICE) model of \textcite{lontzek2015stochastic} and \textcite{cai2019social}, incorporate recursive preferences and explicit climate tipping dynamics, finding that the social cost of carbon is both state-dependent and stochastic, with risk premia driving up the efficient carbon price near tipping points.~\textcite{lemoine2016economics} study interacting irreversible tipping points in a stochastic Dynamic Integrated Climate-Economy (DICE) framework, finding that their joint presence nearly doubles the optimal carbon tax.~\textcite{gerlagh2018carbon} extend the~\textcite{golosov2014optimal} framework itself to incorporate exponential damages and tipping risks, and~\textcite{rudik2020optimal} integrates Bayesian learning of damage parameters, showing how optimal carbon prices adjust dynamically as uncertainty resolves. While these approaches yield rich quantitative insights, they do so at the cost of analytical tractability, typically relying on numerical dynamic programming.
A complementary strand keeps the tractability of~\textcite{golosov2014optimal}: \textcite{vanderploeg2021optimal} derive tractable rules for the optimal carbon price in an extended version of their model, including under a cap on cumulative emissions, where a Hotelling term growing at the rate of interest is added to the damage term. Caps on the stock of pollution have also been studied in Hotelling models without damages~\parencite{chakravorty2006hotelling}, where emissions exactly offset natural decay once the ceiling binds.

In this line of work, we solve~\textcite{golosov2014optimal}'s optimal control problem under the mandate that the atmospheric carbon stock $S$ be nonincreasing, corresponding to an additional constraint $S_{t+1}\le S_t$ for all $t$ in their optimization. Unlike a cap on cumulative emissions, which binds once the carbon budget is exhausted, the stock constraint binds from today and applies to a stock that decays, so that emissions are not driven to zero but to natural carbon removal. We take their analysis one step further by deriving the social planner's value function in closed form in the stationary regime with full depreciation, as an explicit function of capital and the atmospheric carbon stock. While their approach infers the carbon tax by comparing the central planner's optimum with a decentralized equilibrium, our closed-form value function $V_t$ makes the marginal cost of the carbon stock, $\chi_t=-C_t\partial_S V_t$ with $C_t$ denoting consumption, directly accessible. Here, the tax is the value of emitting one more unit at the planner's optimum; we do not derive it from a decentralized equilibrium. The tax differs from $\chi_t$ through the timing of damages and, when the stock constraint binds, the scarcity value of the cap (Remark~\ref{rem:stock-vs-emission-price}). To preserve tractability, we consolidate their three energy sectors into two (brown and green), linked through a constant elasticity of substitution (CES) composite. This structure directly captures the policy-relevant transition from fossil to renewable energy under a carbon constraint.

The carbon constraint we impose should be distinguished from the finite-resource formulation underlying the oil sector of~\textcite[Section~3]{golosov2014optimal} and the work of~\textcite{hassler2021directed,hassler2022finite}. In these models, scarcity stems from a finite stock $R_0$ of fossil fuel, $\sum_{t} E_t \le R_0$. When each unit extracted releases a fixed amount of carbon, this is formally equivalent to a cumulative carbon budget, as in the temperature cap of~\textcite{vanderploeg2021optimal}, and its shadow value obeys the rule of~\textcite{hotelling1931economics}, rising at the rate of interest~\parencite[Eq.~(22)]{golosov2014optimal}. Under logarithmic utility, Cobb-Douglas technology and full capital depreciation, fossil use then declines geometrically, $E_t=(1-\beta)\beta^t R_0$, in the planning solution of~\textcite[Section~4.2.1]{hassler2022finite}, which abstracts from the climate externality. Our brown energy, by contrast, is produced from labor without any stock limit, like coal in~\textcite{golosov2014optimal}, and the scarce factor is not the fossil stock but the absorptive capacity of the atmosphere: our constraint $S_{t+1}\le S_t$ caps emissions at the natural removal flow $\de S_t$. The atmosphere is thus treated as a renewable resource subject to a sustainable-use rule, rather than as a non-renewable stock to be depleted. Two consequences follow. First, the cap is not fixed but falls along with the carbon stock, so that emissions cannot be reallocated over time as under a cumulative budget: emitting less today lowers the cap at all later dates. Second, the associated shadow price does not follow a Hotelling path; it is state-dependent, through the multiplier of the constraint (Remark~\ref{rem:budget-vs-stabilization} and Section~\ref{s:Stationary}).

Our analysis yields two main results. First, we identify a threshold~$\Sigma$ on the excess carbon stock: below it, the stock constraint binds and brown labor is capped at the replacement level $\de S/A_b$; above it, the mandate is slack, the value function becomes affine in the carbon stock, and the carbon-stock cost~$\chi$ becomes $C \xi$, where $\xi$ is a closed-form constant proportional to the damage coefficient. Below~$\Sigma$, the multiplier of the mandate raises the tax but lowers~$\chi$ below $C \xi$; it may become negative since a higher stock also loosens the cap (Proposition~\ref{prop:emission-price-stationary}). Second, up to a one-period timing difference, the tax above~$\Sigma$ coincides with the optimal carbon tax formula of~\textcite{golosov2014optimal} (Corollary~\ref{cor:golosov-recovery}). Both results are established in a deterministic setting and under Assumption~\ref{assum:stationary-regime} (in particular $\rho<0$); an extension to stochastic damage modeled as a two-state Markov chain, yielding regime-contingent carbon prices in closed form, is studied in~\textcite{essaket2026}.

We then solve the model numerically from 2025, calibrated to observed data and to the five Shared Socioeconomic Pathways (SSPs), and compare three prices: the social cost of carbon, which values damages only, the carbon-stock cost $\chi$, and the tax. The mandate binds from today in every scenario. The tax is \$210 per ton of CO$_2$ in 2025, more than twice the social cost of carbon (\$88--99), and 54--60\% of it, depending on the scenario, is due to the mandate rather than to damages; the carbon-stock cost is negative in 2025. Holding the stock constant costs 0.6--0.9\% of consumption. Finally, the tax is much less sensitive to the discount rate than the social cost of carbon: lowering the pure rate of time preference from 1.5\% to 0.5\% raises the social cost of carbon by about 70\%, but leaves the 2025 tax unchanged.

The paper is organized as follows. Section~\ref{s:Baseline-Setup} sets out the model, defines the tax and the social cost of carbon, and relates them to the carbon-stock cost. Section~\ref{s:Stationary} derives the value function in the stationary regime and characterizes the threshold~$\Sigma$. Section~\ref{s:Calibration} calibrates the model to 2025 data and to the five SSPs, Section~\ref{subs:numerical-method} presents the numerical method, and Section~\ref{subs:numerics-results} reports the results, with and without the mandate. Section~\ref{s:Conclusion} concludes. Proofs are in the appendix.

\section{Baseline Setup}\label{s:Baseline-Setup}
We examine a modified version of the~\textcite{golosov2014optimal} multi-sector neoclassical growth model with climate damages, in infinite discrete time. We consider two intermediate goods: energy from brown sources $E_{b,t}$ and energy from green sources $E_{g,t}$, both required to produce the final good. We assume time $t \geq \tzr \geq \Tb$, where $\Tb \approx 1750$ is the pre-industrial baseline used to measure excess atmospheric carbon, and $\tzr$ is the pricing time of interest at which the social planner's problem is initiated. The final good's output $G_t$ is given by the following 
Cobb-Douglas production function:
\begin{equation}\label{eq:cobb-douglas}
    G_t = \Aof   K_t^\alpha   \Lot^{1-\alpha-\nu}   E_t^{\nu},
\end{equation}
where $\alpha>0$ is the elasticity of output with respect to capital, $ \nu > 0$ is the elasticity of output with respect to energy, and $0 < \alpha + \nu < 1$. $\Aof$ is the total factor productivity (TFP),~$K_t>0$ is the capital,~$L_{o,t}$ is the labor component, and~$E_t$ is the total energy consumed defined as:
\begin{equation}\label{eq:energy-composite}
    E_t = (\kappab E_{b,t}^\rho + \kappag E_{g,t}^\rho)^\frac{1}{\rho},
\end{equation}
in which non-negative constants $\kappab$ and $\kappag$ (satisfying $\kappab + \kappag = 1$) measure the relative energy efficiency of each source, and $\rho < 1$, $\rho \neq 0$ is the substitution 
parameter. Larger values of $\rho$ imply greater substitutability between energy types. Limiting cases include perfect substitution ($\rho \to 1$), Cobb-Douglas ($\rho \to 0$), and Leontief 
($\rho \to -\infty$). We consolidate the three energy types of~\textcite{golosov2014optimal} into two (brown and green) to preserve analytical tractability. Each energy $i\in \{b,g\}$ is the product of its corresponding TFP $A_{i, t}$ and labor, that is
\begin{equation}\label{eq:E-i-t}
    E_{i,t} = A_{i,t}   L_{i,t}.
\end{equation}
Here, each TFP grows at annual rate $g_i\ge0$ with initial condition $A_{i,\tzr} > 0$, thus, with $t-\tzr$ measured in years,
\begin{equation}\label{eq:A-i-t}
    A_{i, t} = A_{i,\tzr} (1 + g_{i})^{t - \tzr}.
\end{equation}

\subsection{Climate Damage Framework}\label{subs:climate-damage-framework}
To capture climate damages, we consider a damaged output $\tY_{t}$, expressed as
\begin{equation}\label{eq:damaged-output}
    \tY_{t} = \Omega_{t}   G_{t},
\end{equation}
where $\Omega_t$ is linked to the carbon stock in the atmosphere $\cS_t$ through a damage coefficient $\gamma_t \geq 0$, namely
\begin{equation}\label{eq:Omega-t}
    \Omega_t = \Omega(\gamma_t, \cS_t)= e^{-\gamma_t(\cS_t-\Sb)}.
\end{equation}
We further assume that the carbon stock satisfies $\cS_t>\Sb$ for all $t > \Tb$, where $\Sb := {\cS}_{\Tb}$ is the pre-industrial carbon stock. In particular, $\Omega \in [0, 1]$, and thus $\tY_{t} \leq G_t$. The deep ocean sequesters emissions at a rate $0<\de<1$. All additional atmospheric carbon emissions arise from brown energy $E_{b,t}=A_{b,t} L_{b,t}$ (recalling~\eqref{eq:E-i-t}), and
\[
    \cS_{t+1} - \Sb  = (1-\de) (\cS_t-\Sb) + A_{b,t} L_{b,t}, \qquad t \geq \Tb.
\]
The capital evolves according to
\[
    K_{t+1} = \tY_t - C_t + (1 - \delta) K_t,
\]
where $C_t>0$ is consumption and $\delta \in [0,1]$ is the capital depreciation rate.
Throughout the sections up to Section~\ref{subs:numerical-method}, we work with the excess atmospheric carbon stock (relative to the pre-industrial baseline):
\begin{equation}\label{eq:excess-carbon-stock}
    S_t := \cS_t - \Sb, \qquad t \geq \Tb.
\end{equation}
Thus, $S_t>0$ for all $t> \Tb$.

For the closed-form results of Section~\ref{s:Stationary}, we follow~\textcite{golosov2014optimal} and set $\delta=1$ per period (full depreciation); the baseline numerical results use partial depreciation, at $5\%$ per year (Section~\ref{s:Calibration}). Whereas their baseline uses 10-year periods, we work with 5-year intervals to match the five-year steps of the working-age population projections used in Section~\ref{s:Calibration}. Under full depreciation, capital thus depreciates entirely every five years in calendar time, halving the effective service life relative to~\textcite{golosov2014optimal}, while preserving the same simplifying structure (full depreciation within each period).

\subsection{Social Planner Problem}\label{subs:social-planner-problem}
At any time $t \geq \tzr$ and given an initial state $(K_t, S_t)$, the social planner chooses the consumption $(C_u)_{u\geq t}$ and the labor allocation $\{(L_{i,u})_{u\geq t}\}_{i\in\{o,b,g\}}$ that maximize the {discounted utility}
\begin{equation}\label{eq:expected-utility}
    \sum_{ u\geq t} \beta^{u-t} \ln(C_u)
\end{equation}
subject to the dynamics
\begin{equation}\label{eq:dynamics-SP}
    \left\{\begin{aligned}
         & K_{u+1} = \tY_{u} - C_u + (1 - \delta) K_u\\
         & S_{u+1} = (1-\de) S_u + A_{b,u} L_{b,u}
    \end{aligned}\right.
\end{equation}
where $\beta\in(0,1)$ is a constant discount factor reflecting the social planner's preference for the present. We impose the following feasibility constraints:
\begin{equation}\label{eq:constraints-SP}
    \left\{\begin{aligned}
         & 0<C_u,                          \\
         & 0<L_{o,u} , L_{b,u} , L_{g,u},          \\
         & L_{o,u} + L_{b,u} + L_{g,u} \leq L_{u}, \\
         & S_{u+1} \leq S_u, \text{ i.e., } A_{b,u}L_{b,u} \leq  \de S_u, 
    \end{aligned}\right.
\end{equation}
for all $u \geq t$. 

Following \textcite{golosov2014optimal}, we adopt 
logarithmic utility to obtain closed-form solutions; 
alternative specifications require numerical methods. 
The positivity constraints in~\eqref{eq:constraints-SP} allow logarithmic transformations below. In the next-to-last constraint, $L_u$ denotes the total available labor, assumed to be an exogenous deterministic function. The last constraint enforces a nonincreasing carbon stock. It is interpreted as a hard environmental regulation---no net accumulation of atmospheric carbon is permitted from the pricing time onward---and it is the source of the stock threshold $\Sigma$ identified in Section~\ref{s:Stationary}; it is relaxed in the unconstrained benchmark of Subsection~\ref{subs:Unreg}.

\begin{remark}[Stock constraint versus carbon budget]\label{rem:budget-vs-stabilization}
The constraint $S_{u+1}\le S_u$ differs from a cumulative carbon budget $\sum_{u\ge t}A_{b,u}L_{b,u}\le \bar{\mathcal{E}}$, which is the formal analog of the finite fossil stock in~\textcite{hassler2021directed,hassler2022finite} and in the oil regime of~\textcite[Section~3]{golosov2014optimal}, and corresponds to the temperature cap of~\textcite{vanderploeg2021optimal}. The main differences are summarized below.
\begin{center}
\small
\begin{tabular}{p{0.24\textwidth}p{0.33\textwidth}p{0.33\textwidth}}
\hline
 & Finite stock / carbon budget & This paper \\
\hline
Constrained quantity & cumulative extraction or emissions & atmospheric carbon stock, decaying at rate $\de$ \\
Cap & fixed ($R_0$ or $\bar{\mathcal{E}}$) & current stock: $S_{u+1}\le S_u$ at every date \\
Reallocation over time & free under the cap & none \\
Shadow price & Hotelling rent, growing at the interest rate & state-dependent multiplier $\mu(S)$ \\
Source of scarcity & finite resource (physical or regulatory) & absorptive capacity $\de S$ of the atmosphere \\
\hline
\end{tabular}
\end{center}
A fixed ceiling $S_u\le\bar S$ on the excess stock reduces to a cumulative budget $\bar{\mathcal{E}}=\bar S-S_t$ only when atmospheric carbon does not decay ($\de=0$, i.e., a permanent share $\varphi_L=1$ in the carbon cycle of~\textcite{golosov2014optimal}). With decay, such a ceiling allows long-run emissions $\de\bar S$ per period, which is precisely the regime reached under our constraint once it binds, with $\bar S$ equal to the current stock. Replacing $S_{u+1}\le S_u$ by a cumulative budget would add a Hotelling rent to the Pigouvian component of the carbon price; whether a closed form survives in the presence of the CES brown-green composite is left for future research.
\end{remark}

Mathematically, we write the problem as
\begin{equation}\label{eq:supremum-problem}
    \sup\limits_{ \{C_u,   L_{o,u},   L_{b,u},   L_{g,u};~\eqref{eq:dynamics-SP},~\eqref{eq:constraints-SP}\}_{u\geq t}} 
    \bigg[\sum_{ u\geq t} \beta^{u-t} \ln(C_u)\bigg].
\end{equation}
Denoting by $V_t(K_t, S_t)$ the value of~\eqref{eq:supremum-problem}, 
our objective is to establish its existence and closed-form expression, and thereby to characterize the following quantities.

\begin{definition}[Tax and social cost of carbon]\label{def:emission-price}
{\rm (i)} Write $  \tY_{L_i,t}:=\partial\tY_t/\partial L_{i,t}$, evaluated at the optimal allocation. The imputed wage and the tax are
\begin{equation}\label{eq:def-emission-price}
    w_t:=\tY_{L_o,t},
    \qquad
\tax_t:=\frac{\tY_{L_b,t}-w_t}{A_{b,t}}.
\end{equation}
{\rm (ii)} Let $(C_u,L_{o,u},L_{b,u},L_{g,u},K_{u+1})_{u\ge t}$ be the optimal path from $(K_t,S_t)$. For $\epsilon\ge0$, let $\tY^\epsilon_u$ denote the output at date $u$ with carbon stock $S_u+\epsilon(1-\de)^{u-t}$ and the same labor and capital, and let $C^\epsilon_u:=\tY^\epsilon_u+(1-\delta)K_u-K_{u+1}$. The social cost of carbon at time $t$ is
\begin{equation}\label{eq:def-scc}
    \mathrm{SCC}_t:=-C_t\,\frac{d}{d\epsilon}\Big|_{\epsilon=0}\sum_{u\ge t}\beta^{u-t}\ln(C^\epsilon_u)
    =C_t\sum_{u\ge t}\beta^{u-t}(1-\de)^{u-t}\,\frac{\gamma_u\tY_u}{C_u},
\end{equation}
that is, the loss of discounted utility, in consumption units at~$t$, caused by an extra unit of carbon at~$t$ that decays at rate~$\de$, the planner's choices being held fixed.
\end{definition}

The Bellman equation corresponding to~\eqref{eq:supremum-problem} is written
\begin{equation}\label{eq:BE-t}
    V_t(K_t,S_t)=\sup\big\{\ln(C_t)+\beta\,V_{t+1}(K_{t+1},S_{t+1})\big\},
\end{equation}
where the supremum is over $(C_t,L_{o,t},L_{b,t},L_{g,t})$ subject to~\eqref{eq:dynamics-SP}--\eqref{eq:constraints-SP} at $u=t$.

The following result introduces the carbon-stock cost $\chi$ and relates it to the tax $\tax$.
\begin{prop}\label{prop:emission-price-kkt}
At an optimum of the Bellman equation~\eqref{eq:BE-t} with zero Karush-Kuhn-Tucker (KKT) multipliers on all inequality constraints other than the labor constraint and the mandate, suppose $V_{t+1}$ is differentiable in $S$ at $(K_{t+1},S_{t+1})$. Let $\lambda_t$ and $\mu_t$ be the multipliers, in current utility units, of the labor constraint and of the mandate $S_{t+1}\le S_t$. Then
\begin{equation}\label{eq:emission-price-kkt}
    w_t=C_t\lambda_t,
    \qquad
    \tax_t=\beta\,\frac{C_t}{C_{t+1}}\chi_{t+1}+C_t\mu_t,
\end{equation}
where $\mu_t\ge0$, $\mu_t(S_{t+1}-S_t)=0$ and, for every date $s$ at which $V_s$ is differentiable in $S$, the carbon-stock cost $\chi_s$ is the marginal cost, in consumption units, of the atmospheric carbon stock, i.e.,
\begin{equation}\label{eq:def-carbon-price}
\chi_s := -C_s\, \partial_S V_s(K_s, S_s),
\end{equation}
where $1/C_s$ is the marginal utility of consumption, so that $-\partial_S V_s$ is the same cost in utility units.
\end{prop}
\begin{proof}
Take $K_{t+1}$ and the labor inputs as controls, so that $C_t=\tY_t+(1-\delta)K_t-K_{t+1}$ and a unit of output is worth $1/C_t$ in utility. With zero multipliers on the other constraints and $S_{t+1}=(1-\de)S_t+A_{b,t}L_{b,t}$, the first-order conditions of the Bellman equation~\eqref{eq:BE-t}  in $L_{o,t}$ and $L_{b,t}$ read
\begin{equation}\label{eq:foc-Lb-emission}
    \frac{\tY_{L_o,t}}{C_t}-\lambda_t=0,
    \qquad
    \frac{\tY_{L_b,t}}{C_t}-\beta A_{b,t}\,\frac{\chi_{t+1}}{C_{t+1}}-\lambda_t-\mu_t A_{b,t}=0,
\end{equation}
where~\eqref{eq:def-carbon-price} was used in the second.
The first gives $w_t=C_t\lambda_t$. Subtracting it from the second and multiplying by $C_t/A_{b,t}$ gives $\tax_t=C_t(\beta\frac{\chi_{t+1}}{C_{t+1}}+\mu_t)$.
\end{proof}

We emphasize that the carbon-stock cost itself is not the price of an emission: an emission at~$t$ enters $S_{t+1}$, so it causes damages only from $t+1$ on, and a higher $S_t$ also relaxes the cap $S_{t+1}\le S_t$.

\begin{remark}[Carbon-stock cost and social cost of carbon]\label{rem:tau-scc}
Under the assumptions of Appendix~\ref{subs:tau-scc}, the carbon-stock cost $\chi$ and the social cost of carbon differ by the value of the emissions allowed by a higher stock:
\begin{equation}\label{eq:tau-scc}
    \chi_t=\mathrm{SCC}_t-\de\, C_t\sum_{u\ge t}\beta^{u-t}(1-\de)^{u-t}\mu_u,
\end{equation}
where $\mu_u\ge 0$ is the Lagrange multiplier associated with the constraint $S_{u+1}\le S_u$.
One more unit of carbon in $S_t$ causes damages, measured by $\mathrm{SCC}_t$, but it also raises the cap $\de S_t$, and hence the emissions allowed at $t$ and, as the unit decays at rate $\de$, at all later dates.
When the constraint binds, these extra emissions have value, which lowers $\chi_t$ and can make it negative.
Without the constraint, $\mu\equiv 0$ and $\chi_t=\mathrm{SCC}_t$.
The full derivation is given in the same appendix.
\end{remark}

\begin{remark}[Carbon-stock cost versus tax]\label{rem:stock-vs-emission-price}
By Definition~\ref{def:emission-price}(i), $\tY_{L_b,t}=w_t+A_{b,t}\,\tax_t$, while, under the hypotheses of Proposition~\ref{prop:emission-price-kkt}, the first-order condition in $L_{g,t}$ gives $\tY_{L_g,t}=w_t$. Thus $\tax_t$ is the value, in consumption units, of one more unit emitted at the planner's labor allocation: it combines the discounted cost $\beta C_t\frac{\chi_{t+1}}{C_{t+1}}$ of the next-period stock and the scarcity value $C_t\mu_t$ of the cap. If $V_t$ is also differentiable in $S$, the envelope condition in $S_t$, with $\partial_S\tY_t=-\gamma_t\tY_t$, gives instead
\[
    \chi_t= \gamma_t\tY_t +\beta(1-\de)\,\frac{C_t}{C_{t+1}}\chi_{t+1}-\de\,\mu_t \, C_t,
\]
so that $ \chi_t\neq \tax_t$ in general. If $\mu_t=0$ and $\chi_{t+1}/C_{t+1}=\chi_t/C_{t}$, as above $\Sigma$ in the stationary regime (Corollary~\ref{cor:carbon-price}), then $\tax_t=\beta\, \chi_t$.
\end{remark}

\section{Stationary Regime}\label{s:Stationary}
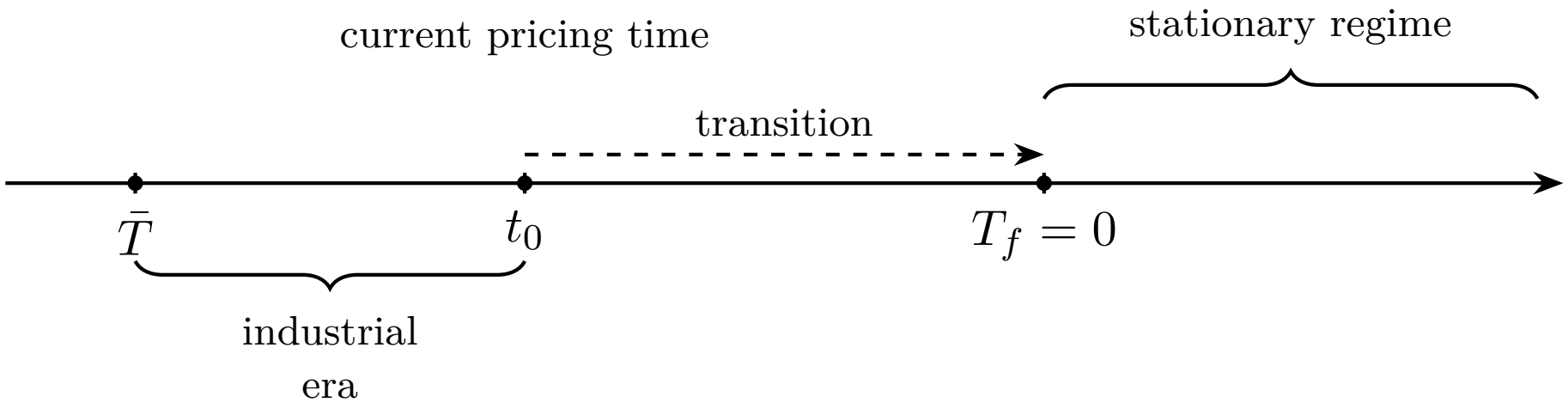
\begin{figure}[!hbtp]
\centering
\begin{tikzpicture}[>=Stealth, line width=0.8pt]

  \draw[->] (-5.5,0) -- (6.5,0);

  \def\tA{-4.5}
  \def\tzero{-1.5}
  \def\tf{2.5}

  \draw (\tA,0.08) -- (\tA,-0.08);
  \draw (\tzero,0.08) -- (\tzero,-0.08);
  \draw (\tf,0.08) -- (\tf,-0.08);

  \node[below=2pt] at (\tA,0) {$\Tb$};
  \node[below=2pt] at (\tzero,0) {$t_0$};
  \node[below=2pt] at (\tf,0) {$T_f = 0$};

  \draw[decorate, decoration={brace, amplitude=6pt, mirror}] (\tA,-0.6) -- (\tzero,-0.6)
    node[midway, below=8pt, align=center] {\footnotesize industrial\\[-2pt]\footnotesize era};

  \node[above=24pt] at (\tzero,0) {\footnotesize current pricing time};

  \draw[decorate, decoration={brace, amplitude=6pt}] (\tf,0.65) -- (6.3,0.65)
    node[midway, above=8pt] {\footnotesize stationary regime};

  \draw[->, dashed] (\tzero,0.22) -- (\tf,0.22);
  \node[above] at ({(\tzero+\tf)/2},0.22) {\footnotesize transition};

  \filldraw (\tzero,0) circle (1.3pt);
  \filldraw (\tf,0) circle (1.3pt);
  \filldraw (\tA,0) circle (1.3pt);

\end{tikzpicture}
\caption{Timeline}
\label{fig:timeline}
\end{figure}

We assume that the economy enters a stationary regime at a future time $\Tf$, conventionally set to 0 (assuming $\tzr\le0$ in the above, see Figure~\ref{fig:timeline}). This regime is characterized by the stabilization of key variables: the total available labor $L_t$ ceases to grow and remains constant at $\Lf:=L_{\Tf}$; the climate damage coefficient $\gamma_t$ attains a steady value $\gammaf := \gamma_{\Tf}$; and the total factor productivities (TFPs) stabilize at $A_{i}$, for each $i \in \left\{b,g\right\}$. 

To guarantee the mathematical well-posedness of the social planner's problem in the stationary regime, we will restrict ourselves to the controls ensuring, for all $u \geq t$, on top of~\eqref{eq:constraints-SP} as before:
        \begin{equation}\label{eq:min-savings-rate}
            K_{u+1} \geq s \tY_u \text{, i.e., } C_u \leq  (1-s)\tY_u,
        \end{equation}
        and
            \begin{align}
            L_{o,u} &\geq \uLo, \label{eq:Lo-bounded-below}
            \\
            L_{b,u} &\geq \min\left\{b\,S_u,
            \uLb \right\}, \label{eq:Lb-bounded-below}
            \\
            L_{g,u} &\geq \min\left\{\theta\,S_u^{\frac{\rho}{\rho-1}}, \uLg \right\}, \label{eq:Lg-bounded-below}
    \end{align}
where the constants $s,\uLo,\uLb,\uLg,b,\theta$ satisfy the following assumption, together with restrictions on the model primitives.

\begin{assumption}\label{assum:stationary-regime}
The model primitives satisfy
\[
    \rho<0,\qquad 0<\kappab<1,\quad 0<\kappag<1\quad(\kappab+\kappag=1),\qquad \gammaf>0.
\]
Moreover:
\begin{enumerate}[label=(\roman*)]
    \item $s$ is a constant in $(0,\ab]$;
    \item $\uLo,\uLb,\uLg$, $b, \theta$ are positive constants such that
        \begin{align}
          &\uLb\le \elb,\quad
          \uLg\le \mg,\quad
           \uLo\le \mo,\quad
          \nonumber
          \\
          &\uLo+\uLb+\uLg<\Lf,\nonumber
           \\
          &
          b< \frac{\de}{\Abf}, \nonumber
          \\
          &
          \theta\le
          \frac{1}{2}\Bigg(\frac{\nu\,\Lf\,\kappag\,\Agf^{\rho}}{(1-\alpha-\nu)\,\kappab\,\de^{\rho}}\Bigg)^{\!\frac{1}{1-\rho}}, \nonumber
        \end{align}
        where $(\elb,\elg) \in (0,+\infty)^2$ is the unique solution to the system defined in~\eqref{eq:system-lb-lg-general} with $c = \frac{\beta \gammaf \Abf}{(1-\ab)(1-\beta(1-\de))}$, while $\mg$ and $\mo$ are the constants defined in~\eqref{eq:def-mg} and~\eqref{eq:def-mo}.
\end{enumerate}
\end{assumption}

\begin{remark}[Restrictions on the primitives]\label{rem:standing-hypotheses}
The condition $\rho<0$ is used in Lemmas~\ref{lem:fixed-pt-lambda-general} (uniqueness), \ref{lem:fixed-pt-lg}, \ref{lem:limits-Lg-S}, \ref{lem:mu-decreasing-rho-neg}, \ref{lem:Lo-decreasing}, \ref{lem:lim-tE-0}, \ref{lem:lim-Vans-0} and~\ref{lem:convexity}. The weights $\kappab,\kappag$ must be positive because the closed-form expressions divide by them, and $\gammaf>0$ ensures $c>0$ in Lemma~\ref{lem:system-lb-lg-general}. For $\gammaf=0$, the system~\eqref{eq:system-lb-lg-general} with $c=0$ still has, for any $\rho<1$, $\rho\neq0$, the unique solution
\[
    \elg=\frac{\nu\Lf}{(1-\alpha)(1+R)},\qquad \elb=R\,\elg,
    \qquad R:=\left(\frac{\kappab}{\kappag}\right)^{\frac{1}{1-\rho}}\left(\frac{\Abf}{\Agf}\right)^{\frac{\rho}{1-\rho}},
\]
so that $\Sigma=\Abf\elb/\de$ remains well defined.
\end{remark}

\begin{remark}\label{rem:assumptions}
The condition \eqref{eq:min-savings-rate} ensures that a minimum fraction of output is reinvested in capital, preventing the latter from collapsing to zero. Mathematically, it rules out degenerate stationary solutions; economically, it reflects the maintenance investment needed to sustain a long-run equilibrium. The conditions~\eqref{eq:Lo-bounded-below}--\eqref{eq:Lg-bounded-below} ensure that the energy $E_t$ never collapses to zero (so that the output~$\tY_t$ remains well-defined) and that all labor inputs $(L_{o,u},L_{b,u},L_{g,u})$ remain positive for each $S_u>0$.
\end{remark}

\begin{remark}\label{rem:constants-order}
The constants in Assumption~\ref{assum:stationary-regime}(ii) are constructed in the following (non-circular) order, each depending only on the model primitives $(\alpha,\beta,\nu,\rho,\kappab,\kappag,\Aof,\Abf,\Agf,\gammaf,\de,\Lf)$ and the constants introduced before it. First, $(\elb,\elg)$, hence $\Sigma=\Abf\elb/\de$, are obtained from Lemma~\ref{lem:system-lb-lg-general}. Second, Lemma~\ref{lem:limits-Lg-S} provides a threshold $\varepsilon_0>0$, depending only on the model primitives, for which the lower bound~\eqref{eq:lower-g-small-S} holds on $(0,\varepsilon_0]$. We set $\varepsilon:=\min\{\varepsilon_0,\Sigma/2\}$, so that $0<\varepsilon<\Sigma$ and the same lower bound holds on $(0,\varepsilon]$. The constants $\mg$ and $\mo$ in~\eqref{eq:def-mg} and~\eqref{eq:def-mo} are then defined from $\Lgstar$ on $[\varepsilon,\Sigma]$ and from $\Lof$ on $(0,\infty)$, respectively. The bounds $(\uLo,\uLb,\uLg,b,\theta)$ are chosen last, subject to the inequalities stated in the assumption.
\end{remark}

At time $\Tf=0$, the problem~\eqref{eq:supremum-problem}, endowed with the constraints~\eqref{eq:min-savings-rate} and~\eqref{eq:Lo-bounded-below}--\eqref{eq:Lg-bounded-below}, is rewritten as 
    \begin{equation}\label{eq:SP}
        \sup_{\substack{
       \{ C_u,L_{o,u},L_{b,u},L_{g,u}>0,~\eqref{eq:dynamics-SP},~\eqref{eq:constraints-SP},~\eqref{eq:min-savings-rate},~\eqref{eq:Lo-bounded-below}\text{--}\eqref{eq:Lg-bounded-below}}
        \}_{u\ge0}
      } \sum_{u=0}^\infty \beta^u\ln(C_u).
    \end{equation}

\noindent In the stationary regime, given a state $(K_u, S_u)$ reached by the model~\eqref{eq:dynamics-SP} at time $u\ge0$, \textit{admissible} controls at time 
$u$ are given by $(C_u,L_{o,u},L_{b,u},L_{g,u})$ subject to~\eqref{eq:dynamics-SP}-\eqref{eq:constraints-SP} and~\eqref{eq:min-savings-rate}--\eqref{eq:Lg-bounded-below}. The corresponding states $(K_{u+1}, S_{u+1})$ resulting from such controls are called \textit{attainable}.

\subsection{Stationary Bellman Equation}\label{subs:Bellman-Equation-Stat}
Let $\cV$ denote the space of real-valued continuous functions on $(0,+\infty)^2$. We define the operator $T$ acting on any function $V\in \cV$ by
\begin{equation}\label{eq:operator-T}
     (TV) (K,S):= \sup\limits_{\{ C, \Lof, \Lbf, \Lgf;~\eqref{eq:constraints-simple-notations}\}} \left\{ \ln(C) + \beta V(\Kp,\Sp)\right\},\qquad K,S>0,
\end{equation}
where (cf.~\eqref{eq:dynamics-SP} and~\eqref{eq:cobb-douglas}-\eqref{eq:energy-composite}-\eqref{eq:damaged-output})
    \begin{equation}\label{eq:dynamics-simple-notations}
        \begin{aligned}
            & \Kp = \tY - C,   \text{ with }  \tY = e^{-\gammaf S} \Aof K^\alpha \Lof^{1-\alpha-\nu} \Big(\kappab ({\Abf} \Lbf)^\rho + \kappag ({\Agf}  \Lgf)^\rho\Big)^\frac{\nu}{\rho}, \\
            & \Sp = (1-\de)S + \Abf \Lbf ,
        \end{aligned}
    \end{equation}

\noindent subject to the inequality constraints (cf.~\eqref{eq:constraints-SP} and~\eqref{eq:min-savings-rate}--\eqref{eq:Lg-bounded-below})
\begin{equation}\label{eq:constraints-simple-notations}
    \left\{\begin{aligned}
         & 0< C \\
         & 0<\Lof,\Lbf , \Lgf,                 \\
         & \Lof +\Lbf + \Lgf \leq \Lf        \\
         & \Sp \leq S                        \\
         & s\tY(K, S, \Lof,\Lbf,\Lgf) \leq \Kp \quad (\text{hence } C<\tY)   \\
         &  \uLo \leq \Lof                   \\ 
         & \min\left\{b\,S, \uLb \right\} \leq \Lbf    \\
         &  \min\left\{\theta \, S^{\frac{\rho}{\rho-1}}, \uLg \right\} \leq \Lgf
    \end{aligned}\right.
\end{equation}
Here and below $\tY(K, S, \Lof, \Lbf, \Lgf)$ refers to the output in~\eqref{eq:dynamics-simple-notations} as an explicit function of all its arguments, $\tY(K, S)$ to the same expression for fixed $\Lof, \Lbf, \Lgf$, and $\tY(\Lof, \Lbf, \Lgf)$ to the output as a function of the 
labor allocations $\Lof$, $\Lbf$, and $\Lgf$ for a given 
state $(K, S)$. Note that the constraints $\Sp\le S$ and $s\tY(K, S,\Lof, \Lbf, \Lgf) \le \Kp$ can be reformulated explicitly in terms of the controls $(C, \Lof, \Lbf, \Lgf)$ as $\Abf\Lbf \le d S$ and $C\le (1-s)\tY(\Lof, \Lbf, \Lgf)$. However, the formulation~\eqref{eq:constraints-simple-notations} will be more tractable mathematically.

We consider the following Bellman equation on~$\cV$:
\begin{equation}\label{eq:BE}
    \begin{aligned}[b]
        V(K,S) = (TV)(K, S),\; K, S>0,
    \end{aligned}
\end{equation}
where $T$ is the operator given by~\eqref{eq:operator-T}.
For any state $(K, S) \in (0,+\infty)^2$, let
\begin{equation}\label{eq:space-A}
    \begin{aligned}
        \cA(K,S)
        := \{(\Kp,\Sp)\in (0,+\infty)^2:\;
        & \Kp \text{ and } \Sp \text{ satisfy~} \eqref{eq:dynamics-simple-notations} \\
        & \text{for some } C,L_o,L_b,L_g \text{ satisfying~} \eqref{eq:constraints-simple-notations} \}.
    \end{aligned}
\end{equation}
For any initial state $(K_0, S_0)\in(0,+\infty)^2$, let
\begin{equation}\label{eq:space-Pi}
    \Pi((K_0, S_0)) := \left\{ ((K_t, S_t))_{t\geq0} \text{ s.t.~} (K_{t+1}, S_{t+1})\in \cA(K_t, S_t), \quad t=0,1,\ldots\right\}
\end{equation}
denote the set of paths attainable from $(K_0, S_0).$

\subsection{Closed-form Solution to the Stationary Problem~\texorpdfstring{$\eqref{eq:SP}$}{Problem (SP)}}
\label{subs:solving-SP}

\begin{figure}[!hbtp]
    \centering
    \includegraphics[width=\textwidth]{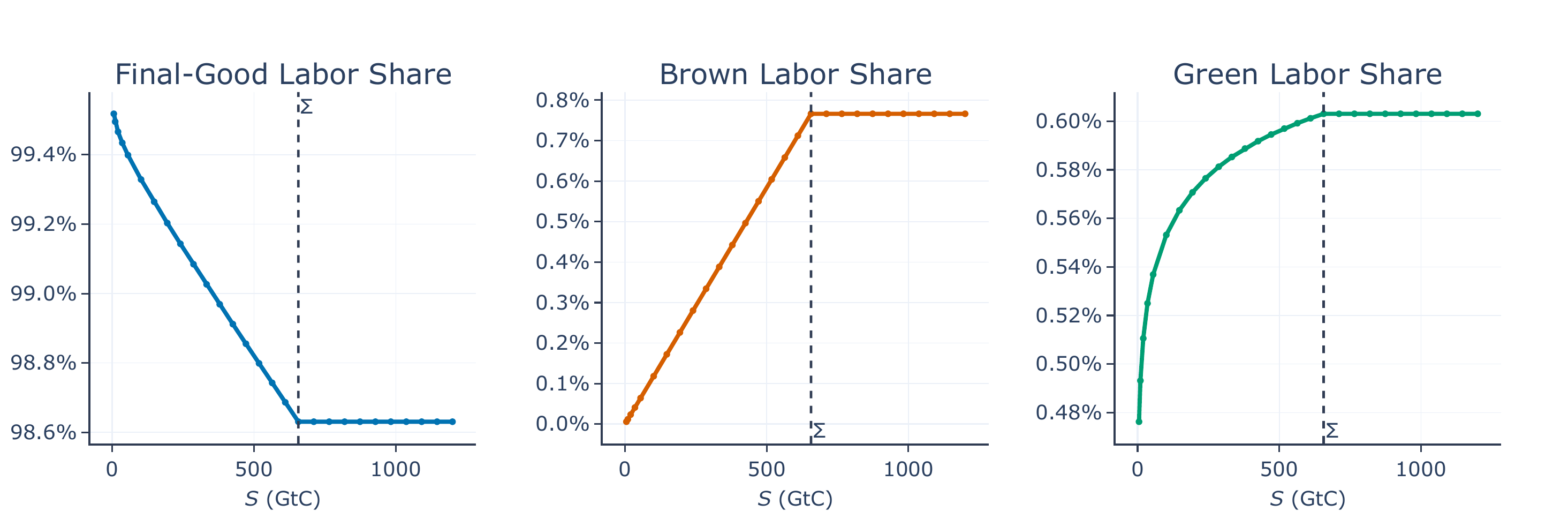}
    \caption{Labor allocation functions $\Lof(S)$ (left), $\Lbf(S)$ (middle) and $\Lgf(S)$ (right), normalized by total labor, as functions of the excess carbon stock $S$ (GtC), constant beyond $S=\Sigma$, as summarized in Table~\ref{tab:optimal-controls}; SSP2, full depreciation.}
    \label{fig:optimal-controls}
\end{figure}

\begin{figure}[!hbtp]
    \centering
    \includegraphics[width=.5\textwidth]{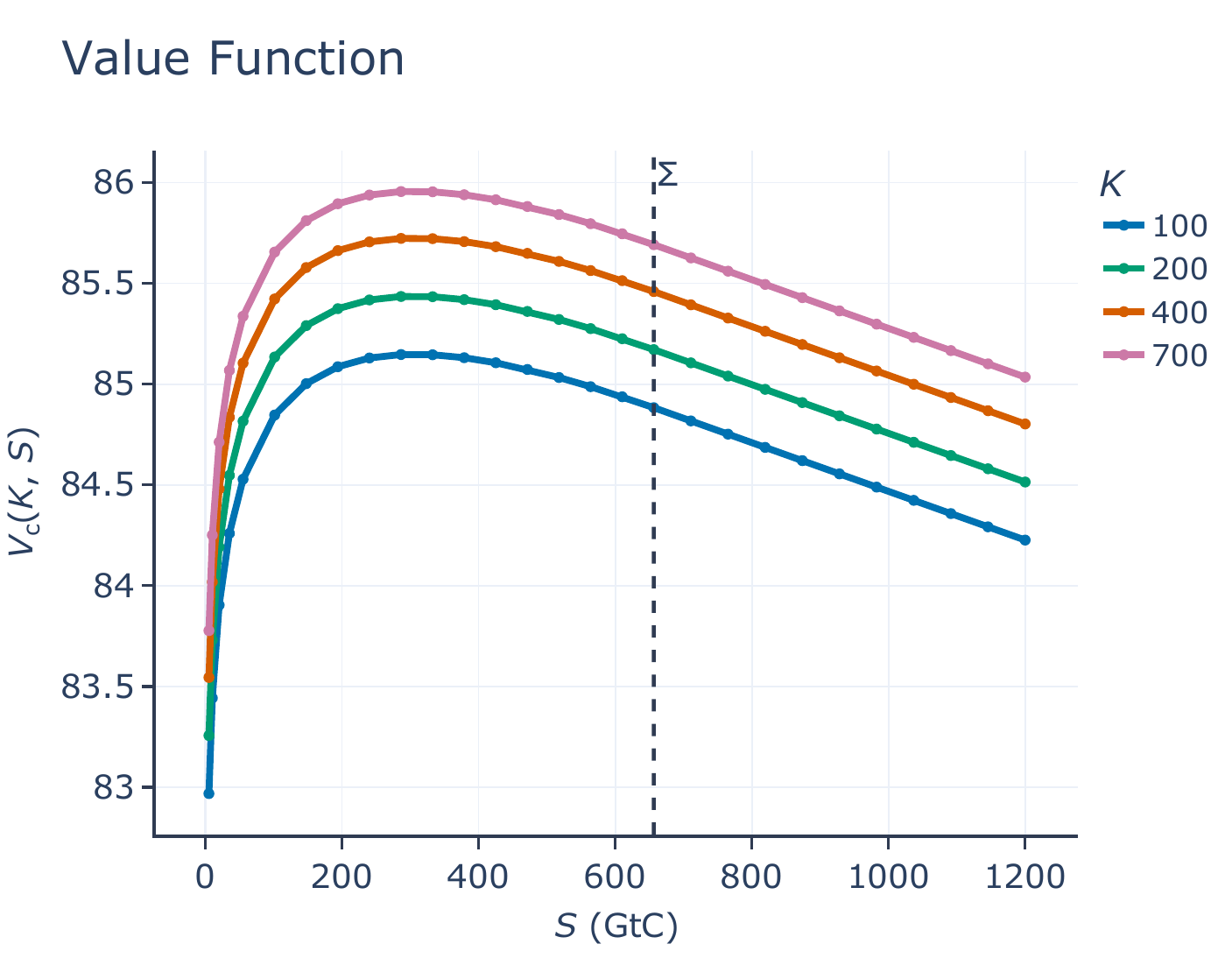}
    \caption{Function $\Vans$ given by~\eqref{eq:Vans}, as a function of the excess carbon stock $S$ (GtC), for several values of $K$ (trillion dollars); SSP2, full depreciation.}
    \label{fig:Vans}
\end{figure}

The value function in optimal growth models with logarithmic utility functions is typically logarithmic in the capital (see Chapter~2, Section~2.1 of~\textcite{stokey1989vrecursive}). To capture the additional dependence on the carbon stock, we introduce the ansatz function
\begin{equation}\label{eq:Vans}
    \Vans(K, S) = \frac{\alpha}{1-\ab}\ln(K) + \f(S), \; K>0, S>0,
\end{equation}
where
\begin{multline}\label{eq:f}
     \f(S) = \frac{1}{{(1-\ab)(1-\beta)}} \Big[ \ln((\ab)^{\ab}(1-\ab)^{1-\ab})
     +\ln(\Aof \Lof(S)^{1-\alpha-\nu} E(S)^{\nu})
     \\
     -\frac{\beta\,\gammaf\,\Abf\,\Lbf(S)+(1-\beta)\gammaf\,S}{1-\beta(1-\de)}\Big]
\end{multline}
with (cf.~\eqref{eq:energy-composite}-\eqref{eq:E-i-t})
\begin{equation}\label{eq:Ef}
    E(S) = \Big(\kappab \Abf^\rho \Lbf^{\rho}(S) + \kappag \Agf^{\rho} \Lgf^{\rho}(S) \Big)^{\frac{1}{\rho}},
\end{equation}
for labor allocation functions $(L_i(S))_{i\in\{o,b,g\}}: (0, \infty) \to (0, \infty)$ defined by, for $S>0$,
\[
    \Lbf(S) = 
    \begin{cases}
      \frac{\de\,S}{\Abf} & \text{if } 0 < S < \Sigma\\
      \elb & \text{if } \Sigma \leq S
    \end{cases}
    , \ 
    \Lgf(S) = 
    \begin{cases}
      \Lgstar(S) & \text{if } 0 < S < \Sigma\\
      \elg & \text{if } \Sigma \leq S
    \end{cases}
    , \
    \Lof(S) =  \Lf -\Lbf(S)-\Lgf(S),
\]
where the pair $(\elb,\elg)$ is given by the unique solution to the system~\eqref{eq:system-lb-lg-general} with $c=\frac{\beta\gammaf\Abf}{(1-\ab)(1-\beta(1-\de))}$, the function $\Lgstar$ is defined in Lemma~\ref{lem:fixed-pt-lg}, and
\begin{equation}\label{eq:Sigma}
    \Sigma := \frac{\Abf\,\elb}{\de}.
\end{equation}
\noindent The resulting labor allocation functions are summarized in Table~\ref{tab:optimal-controls} (which also includes the consumption function), and illustrated in Figure~\ref{fig:optimal-controls}, for the SSP2 full-depreciation calibration of Section~\ref{s:Calibration} and normalized with respect to the total labor. Figure~\ref{fig:Vans} shows $\Vans$ for several values of $K$, which only shift the curve vertically. For small $S$, $\Vans$ increases with $S$, since a higher stock loosens the cap $\de S$: the carbon-stock cost $\chi$ is then negative. $\Vans$ decreases for larger $S$, as damages dominate, and is affine beyond $\Sigma$. In both figures, the vertical dashed line marks the stock threshold $\Sigma$ beyond which $\Lbf(S)=\elb$ and $\Lgf(S)=\elg$.
\medskip\noindent

\begin{table}[!hbtp]
    \centering
    \begin{adjustbox}{max width=\textwidth,center}
        \begin{tabular}{|c|c|c|c|c|}
            \Xhline{1pt}
            $S$ & $\Cf$ &  $\Lbf(S)$ & $\Lgf(S)$ & $\Lof(S)$  \\ 
            \Xhline{1pt}
            $0 < S < \Sigma$
             & \multirow{2}{*}{$(1-\ab)\tY$} 
             & $\tfrac{\de\,S}{\Abf}$
             & $\Lgstar(S)$
             & \multirow{2}{*}{$\Lf - \Lbf(S) - \Lgf(S)$} \\ \cline{1-1}\cline{3-4}
            $\Sigma \leq S$ 
             &  
             & $\elb$
             & $\elg$
             & \\ \hline
        \end{tabular}
    \end{adjustbox}
    \caption{Consumption $\Cf$ and labor allocation functions $\Lbf(S)$, $\Lgf(S)$, $\Lof(S)$.}
    \label{tab:optimal-controls}
\end{table}


The results below are derived under the assumption $\rho<0$, i.e., low substitutability between brown and green energy. This reflects structural features of energy systems that limit how easily green energy can replace brown energy in practice: intermittency and storage limitations for renewables discussed by~\textcite{mattauch2015avoiding}, geographic constraints on where clean capacity can be sited, and the continued reliance on fossil fuels to meet peak demand. It also matches the baseline elasticity of substitution $1/(1-\rho)\approx0.95$ adopted by~\textcite{golosov2014optimal}. 
\begin{remark} When $0<\rho<1$, the fixed-point equation~\eqref{eq:fp-lbd-general} still has a solution and, for $S\geq\Sigma$, the controls of Table~\ref{tab:optimal-controls} still satisfy the first-order conditions. Uniqueness, the positivity of $\mu$ below $\Sigma$, the convexity argument of Lemma~\ref{lem:convexity} and the transversality condition are, however, only proven for $\rho<0$.
\end{remark}

We first verify that, for any fixed $(K,S)$, the candidate controls in Table~\ref{tab:optimal-controls} solve the one-period maximization problem of~\eqref{eq:operator-T}. 
\begin{lemma}\label{lem:kkt-solution-Vans}
    Let $K>0$ and $S>0$. Then $\Cf, \Lof(S), \Lbf(S), \Lgf(S)$ in Table~\ref{tab:optimal-controls} satisfy 
    \begin{equation}\label{eq:argmax-BE}
        \bigl(\Cf, \Lof(S), \Lbf(S), \Lgf(S)\bigr) \in \argmax_{\{C, \Lof, \Lbf,  \Lgf;~\eqref{eq:constraints-simple-notations}\}} \ln(C) + \beta  \Vans (\Kp,\Sp),
    \end{equation}
\noindent with $(\Kp, \Sp)$ as per~\eqref{eq:dynamics-simple-notations} therein.
\end{lemma}
\begin{proof}
Using the KKT conditions, see Section~\ref{subs:kkt}.
\end{proof}

Next, we establish that $\Vans$ is a fixed point of the operator $T$ in~\eqref{eq:operator-T}, i.e., a solution to the Bellman equation~\eqref{eq:BE}.
\begin{prop}\label{prop:V-ans-solves-BE}
    The function $\Vans$ defined by~\eqref{eq:Vans} is a solution to the stationary Bellman equation~\eqref{eq:BE}-\eqref{eq:operator-T}, for maximizers in~\eqref{eq:BE}~(depending on $K$ and $S$) given by Table~\ref{tab:optimal-controls}.
\end{prop}
\begin{proof}

See Section~\ref{subs:Bellman-verif}.
\end{proof}

Finally, we connect the Bellman equation to the original infinite-horizon problem~\eqref{eq:SP}, establishing that $\Vans$ is its value function.

\begin{theorem}\label{theo:V-ans-solves-SP}
    Under Assumption~\ref{assum:stationary-regime}, for any initial state $K_0>0$, $S_0>0$, we have
    \begin{equation}\label{eq:v-ans-eq-v-sup}
        \Vans(K_0, S_0) = \max\limits_{ \{C_u, L_{o,u},L_{b,u}, L_{g,u} \in \eR;~\eqref{eq:dynamics-SP},~\eqref{eq:constraints-SP},~\eqref{eq:min-savings-rate},~\eqref{eq:Lo-bounded-below}-\eqref{eq:Lg-bounded-below}\}_{u\geq 0}} \sum_{ u\geq 0} \beta^{u} \ln(C_u),
    \end{equation}
    with maximizers given by the functions of Table~\ref{tab:optimal-controls}, evaluated at $(K_u,S_u)$ for each $u\ge0$.
\end{theorem}
\begin{proof}

We give a direct verification argument. By Proposition~\ref{prop:V-ans-solves-BE}, $\Vans$ solves the Bellman equation, and the candidate feedback controls attain the one-period maximum. For any admissible policy and its associated state path, we therefore have, for every $u\ge0$,
\[
 \ln(C_u)+\beta\Vans(K_{u+1},S_{u+1})\le\Vans(K_u,S_u).
\]
Multiplying by $\beta^u$ and summing from $u=0$ to $N$ gives
\[
 \sum_{u=0}^{N}\beta^u\ln(C_u)
 \le\Vans(K_0,S_0)-\beta^{N+1}\Vans(K_{N+1},S_{N+1}).
\]
The discounted utility sum has a limit in the extended real line by Lemma~\ref{lem:lim-sum-inf-exists}, and the terminal term tends to zero by Lemma~\ref{lem:lim-Vans-0}. Hence every admissible policy satisfies
\[
 \sum_{u=0}^{\infty}\beta^u\ln(C_u)\le\Vans(K_0,S_0).
\]
The feedback controls of Table~\ref{tab:optimal-controls} are admissible at every state by Lemma~\ref{lem:kkt-solution-Vans}. Under this policy, the one-period Bellman inequalities and their finite sums are equalities. Applying the same transversality limit yields
\[
 \sum_{u=0}^{\infty}\beta^u\ln(C_u^*)=\Vans(K_0,S_0).
\]
Thus the supremum is attained by the stated feedback policy and equals $\Vans(K_0,S_0)$.
\end{proof}

\begin{remark}
For $S$ below $\Sigma$, $L_b(S)=\frac{d S}{\Abf}$ implies $\Sp=S$: the carbon stock remains constant, and the corresponding multiplier satisfies $\mu(S)\ge0$ (Lemma~\ref{lem:mu-decreasing-rho-neg}). Over this region, output labor $L_o(S)$ is decreasing in $S$ (Lemma~\ref{lem:Lo-decreasing}). For $S>\Sigma$, brown and green labor are fixed at $(\ell_b,\ell_g)$, so that $\Sp=A_b\ell_b+(1-d)S<S$: the constraint $\Sp\le S$ is then slack, with $\mu(S)=0$.
\end{remark}

\begin{figure}[htbp]
    \centering
    \includegraphics[width=\linewidth]{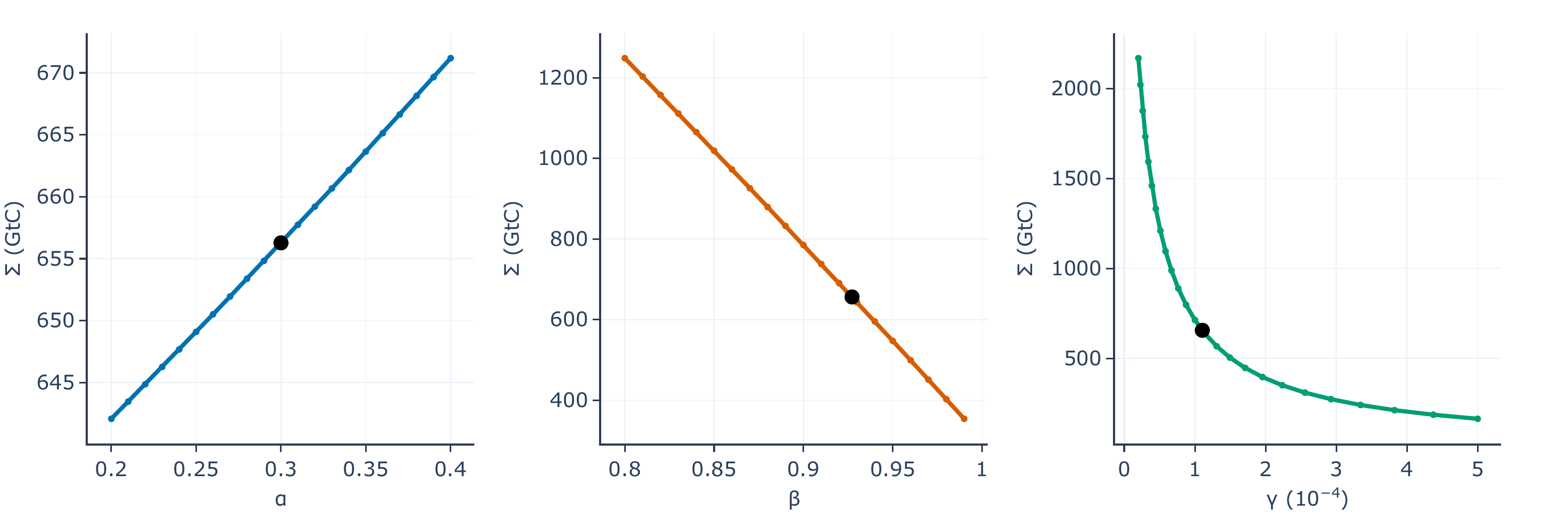}
    \caption{Stock threshold $\Sigma$ (GtC of excess carbon) as a function of the elasticity of output with respect to capital $\alpha$ (left), the discount factor $\beta$ (middle) and the damage coefficient $\gammaf$ (right) in the stationary regime; SSP2, full depreciation. Black dots mark the calibrated values.}
    \label{fig:sensis-Sigma}
\end{figure}

Figure~\ref{fig:sensis-Sigma} shows the sensitivity of $\Sigma$ to $\alpha$, $\beta$ and $\gammaf$, the other parameters being held at their SSP2 full-depreciation values. The threshold increases moderately with $\alpha$, since a lower labor share in final-good production leaves more labor for energy. It decreases almost linearly with $\beta$, and decreases with $\gammaf$ at a diminishing rate: a more patient planner, or stronger damages, reduces the optimal use of brown energy and hence $\Sigma=\Abf\elb/\de$.

\begin{corollary}\label{cor:carbon-price}
Under Assumption~\ref{assum:stationary-regime}, for any $S_0>0$, the carbon-stock cost $\chi_0$ at the initial date of the stationary regime (normalized to $0$) is
    \begin{equation}\label{eq:carbon-price-monetary}
        \chi_0
        =-C_0\,\fp(S_0),
    \end{equation}
where $C_0=(1-\ab)\tY_0$ is the optimal consumption of Table~\ref{tab:optimal-controls}.
For $S_0\geq\Sigma$, it is $\chi_0=C_0 \xi=\frac{\gammaf\,\tY_0}{1-\beta(1-\de)}$, where
    \begin{equation}\label{eq:carbon-price-cst}
        \xi:=\frac{\gammaf}{(1-\ab)(1-\beta(1-\de))}
    \end{equation}
is a constant, directly proportional to the damage coefficient~$\gammaf$. The tax is given in Proposition~\ref{prop:emission-price-stationary}.
\end{corollary}
\begin{proof}

By Theorem~\ref{theo:V-ans-solves-SP} and Lemma~\ref{lem:f-is-diff-Sigma}, $\Vans$ is the value function and $\partial_S\Vans=\fp$ on $(0,\infty)$, which, multiplying by $-C_0$, yields~\eqref{eq:carbon-price-monetary}.

By Table~\ref{tab:optimal-controls}, the labor allocation functions $L_i(S)$ are constant on $[\Sigma, \infty)$ for $i\in\{o,b,g\}$, and the stock remains in $[\Sigma,\infty)$ from any $S_0\ge\Sigma$ by~\eqref{eq:Sp-ge-Sigma} in Appendix~\ref{subs:kkt}, implying that the value function is affine in $S$ on this set. Direct differentiation of the closed-form expression~\eqref{eq:Vans} yields~\eqref{eq:carbon-price-cst}.
\end{proof}
\begin{prop}[Carbon tax]\label{prop:emission-price-stationary}
Under Assumption~\ref{assum:stationary-regime}, set $a:=1-\ab$ and $B:=1-\beta(1-\de)$, and let $\mu(S)$ be the multiplier of $\Sp\le S$, given by~\eqref{eq:L-mult-Sp-eq-S} for $0<S<\Sigma$ and $\mu(S)=0$ for $S\ge\Sigma$. Along the optimal path, the tax~\eqref{eq:def-emission-price} is $\tax_t=\tax(K_t,S_t)$, where
\begin{equation}\label{eq:emission-price-stationary}
    \tax(K,S):=\Cf\big(-\beta\fp(\Sp(S))+\mu(S)\big).
\end{equation}
Moreover:
{\rm\hfill\break (i)} if $0<S<\Sigma$, then
    \begin{equation}\label{eq:prices-below-Sigma}
        -\fp(S)=\xi-\frac{\de}{B}\,\mu(S),
        \qquad
        \frac{\tax(K,S)}{\Cf}=\beta\xi+\frac{1-\beta}{B}\,\mu(S);
    \end{equation}
{\rm\hfill\break (ii)} if $S\ge\Sigma$, then $-\fp(S)=\xi$ and
    \begin{equation}\label{eq:prices-above-Sigma}
        \frac{\tax(K,S)}{\Cf}=\beta\xi,
        \qquad\text{i.e.,}\qquad
        \tax(K,S)=\frac{\beta\gammaf\,\tY(K,S)}{1-\beta(1-\de)}.
    \end{equation} 
\end{prop}
\begin{proof}
Multiplied by $\Abf$, the first equation of~\eqref{eq:system} is the first-order condition in $L_{b,t}$ of~\eqref{eq:foc-Lb-emission}, with $\chi_{t+1}=-C_{t+1} \fp(S_{t+1})$ by Theorem~\ref{theo:V-ans-solves-SP} and the other multipliers equal to zero (Steps~4--7 of Section~\ref{subs:kkt}); hence $\tax_t=\tax(K_t,S_t)$ by Proposition~\ref{prop:emission-price-kkt}. 
{\rm\hfill\break (i)} For $0<S<\Sigma$, the first identity in~\eqref{eq:prices-below-Sigma} is~\eqref{eq:mu-fprime-identity}, since $\xi=\gammaf/(aB)$. As $\Sp(S)=S$, inserting it into~\eqref{eq:emission-price-stationary} gives $\tax(K,S)/\Cf=\beta\xi+\big(1-\frac{\beta\de}{B}\big)\mu(S)$, and $B-\beta\de=1-\beta$.
{\rm\hfill\break (ii)} For $S\ge\Sigma$, $\mu(S)=0$ and $\Sp(S)\ge\Sigma$ by~\eqref{eq:Sp-ge-Sigma}, so $\fp(\Sp(S))=-\xi$ by Corollary~\ref{cor:carbon-price}; finally $\Cf=a\tY$.
\end{proof}

Below $\Sigma$, a unit of carbon already in the atmosphere, the allocation being held fixed, raises the allowance of each date $j$ by $\de(1-\de)^j$. Valued at $\mu(S)$ and discounted, these allowances lower the carbon-stock cost from $\xi\Cf$ to $\chi=\big(\xi-\frac{\de}{B}\mu(S)\big)\Cf$, by~\eqref{eq:prices-below-Sigma}, which makes it negative when $\mu(S)>\gammaf/(a\de)$. The tax, in contrast, exceeds $\beta\xi\Cf$ by the scarcity component $(1-\beta)\mu(S)\Cf/B$, which vanishes as $S\uparrow\Sigma$ since $\mu$ decreases to $\mu(\Sigma)=0$ (Lemma~\ref{lem:mu-decreasing-rho-neg}). Above $\Sigma$, $\tax$ and $\chi$ differ only by the factor $\beta$, the one-period delay between an emission and its first damage. On both sides of $\Sigma$, $\beta\xi\Cf=\beta\gammaf\tY(K,S)/B$ is the timing-adjusted tax of Corollary~\ref{cor:golosov-recovery} below, evaluated at the constrained allocation.

\begin{corollary}[Recovery of the tax of \textcite{golosov2014optimal}]
\label{cor:golosov-recovery}
For $S_0 \geq \Sigma$, the tax $\tax_0$ of Proposition~\ref{prop:emission-price-stationary}(ii) coincides with the optimal tax derived in~\textcite{golosov2014optimal} under constant damage and geometric decay, once their timing is adapted to ours. Their marginal externality damage $\Lambda^s_0$~\parencite[Eqs.~(9)--(10), p.~53]{golosov2014optimal} sums the discounted damages of an emission from the date it enters the carbon stock: the emission date in their model~\parencite[Eq.~(5)]{golosov2014optimal}, with weights $1-d_j$, whereas here an emission at date~$0$ enters $S_1$, with weight $(1-\de)^{j-1}$ at date $j\ge1$. This sum evaluates to
\begin{equation}\label{eq:golosov-recovery}
    \sum_{j=1}^{\infty} \beta^j C_0 \frac{\tY_j}{C_j}\,\gammaf\,(1-\de)^{j-1}
    = \beta C_0 \sum_{k=0}^{\infty} \beta^k \frac{\gammaf}{1-\ab}(1-\de)^k
    = \frac{\beta\gammaf\,C_0}{(1-\ab)(1-\beta(1-\de))},
\end{equation}
so that $\tax_0=\beta \chi_0$. Started at $j=0$ with weights $(1-\de)^j$, as in their model, the same sum equals $\chi_0$.
\end{corollary}
\begin{proof}
Under the optimal policy, the stock remains at or above $\Sigma$ by~\eqref{eq:Sp-ge-Sigma} (Lemma~\ref{lem:kkt-solution-Vans}) and $\tY_j/C_j = 1/(1-\ab)$ for all $j \geq 0$ (from Table~\ref{tab:optimal-controls} and the capital dynamics with $\delta=1$). Substituting into the sum and summing
the geometric series yields~\eqref{eq:golosov-recovery}, and~\eqref{eq:prices-above-Sigma} identifies it with $\tax_0$.
\end{proof}

\subsection{Unconstrained regime}\label{subs:Unreg}
In this benchmark, the planner continues to internalize climate damages, but the constraint $S_{u+1}\le S_u$ is dropped, so the carbon stock need not be nonincreasing. The state-dependent lower bounds on brown and green labor are also replaced by the constant bounds $\uLb$ and $\uLg$, respectively, as specified below. These technical bounds admit the candidate allocation with zero multipliers. No regime distinction at $\Sigma$ occurs. Formally, the planner solves
\begin{equation}\label{eq:optim-unreg}
    \sup\limits_{ \{C_u, L_{o,u}, L_{b,u},L_{g,u} \in \eR;~
    \eqref{eq:dynamics-SP},~\eqref{eq:constraints-unreg}\}_{u\geq 0}} 
    \sum_{ u\geq 0} \beta^{u} \ln(C_u),
\end{equation}
subject to the constraints that, for each $u\geq 0$,
\begin{equation}\label{eq:constraints-unreg}
    \left\{\begin{aligned}
         & 0 < C_u            \\
         & 0< L_{o,u} , L_{b,u} , L_{g,u} \\
         & L_{o,u} + L_{b,u} + L_{g,u} \leq L_u \\
         & s \tY_u \leq K_{u+1} \\
         &\uLo \leq L_{o,u} \\
         & \uLb \leq L_{b,u} \\
         & \uLg \leq L_{g,u}.
    \end{aligned}\right.
\end{equation}

The unconstrained stationary Bellman equation mirrors~\eqref{eq:BE}, with~\eqref{eq:constraints-simple-notations} replaced by:
\begin{equation}\label{eq:constraints-lf-simple-notations}
    \left\{\begin{aligned}
         & 0 < C   \\
         & 0< \Lof , \Lbf , \Lgf  \\
         & \Lof +  \Lbf + \Lgf\leq \Lf  \\
         & s \tY(\Lof, \Lbf, \Lgf) \leq \Kp  \\
         & \uLo \leq \Lof   \\
         & \uLb \leq \Lbf  \\
         & \uLg \leq \Lgf. 
    \end{aligned}\right.
\end{equation}
The unconstrained value function takes the same separable form as $\Vans$:
\begin{equation}\label{eq:V-lf}
    \Vbau(K, S) = \frac{\alpha\ln(K)}{1-\ab} + \flf(S), 
    \qquad K>0,\; S>0,
\end{equation}
where, for $(\elb, \elg)$ defined as in Subsection~\ref{subs:solving-SP},
\[
    \ello = \Lf - \elb - \elg, \quad \Elf = (\kappab (\Abf \elb)^\rho + \kappag (\Agf \elg)^{\rho})^{1/\rho},
\]
and
\begin{equation}\label{eq:flf}
    \flf(S) = \frac{\ln\!\big((\ab)^{\ab}(1-\ab)^{1-\ab}
    \Aof {\ello}^{1-\alpha-\nu}\big)+\nu\ln({\Elf})
    - \tfrac{\beta\gammaf\Abf \elb}{1-\beta(1-\de)}}
    {(1-\ab)(1-\beta)}
    -\frac{\gammaf S}{(1-\ab)(1-\beta(1-\de))}.
\end{equation}

Proposition~\ref{prop:Vlf} below characterizes the resulting value function and optimal controls.
\begin{prop}\label{prop:Vlf}
For any $K_0 > 0$, $S_0 > 0$, $\Vbau(K_0, S_0)$ is the value of the planner's problem~\eqref{eq:optim-unreg}, attained by the controls $\Clf(K_0,S_0) = (1-\ab)\,\tY(K_0,S_0,\ello,\elb,\elg)$ and 
$(\ello, \elb, \elg)$.
\end{prop}
\begin{proof}
See Section~\ref{subs:proof-unreg}.
\end{proof}

\begin{remark}\label{rem:bau-Sigma}
Since the controls in the unconstrained regime are the constants $(\elo,\elb,\elg)$, the carbon stock satisfies $S_{u+1}-\Sigma=(1-\de)(S_u-\Sigma)$, recalling $\Sigma=\Abf\elb/\de$ from~\eqref{eq:Sigma}: the unconstrained stock converges monotonically to the regulated threshold $\Sigma$. In particular, for $S\ge\Sigma$ both policies coincide (Table~\ref{tab:optimal-controls}), whereas for $S<\Sigma$ the regulated planner caps brown labor at the replacement level $\de S/\Abf<\elb$, keeping the stock constant, while the unconstrained stock increases toward~$\Sigma$. Since $\flf$ is affine~\eqref{eq:flf}, the unconstrained carbon-stock cost is $\chi=\xi\Clf$ for all $S>0$ and, without the mandate, the tax is $\beta\xi\Clf$${}=\beta\chi$, as in the regulated case above $\Sigma$.
\end{remark}

\section{Model Calibration}\label{s:Calibration}
We consider 5-year periods from $\tzr=2025$, with the economy entering
the stationary regime at $\Tf=2100$. Initial values are set on observed 2025 data;
time-varying inputs follow the five SSP baseline scenarios, with emissions, CO$_2$ concentration and temperature paths from the SSP Database~\parencite{Riahi2017SSP}, accessed through~\textcite{owid2022ssp}. Labor $L_t$ is the
working-age population (ages 20--64) of the Wittgenstein Centre Human Capital Data Explorer Version 3.0~\parencite{wic2023},
normalized to $L_{\tzr}=1$.

\subsection{Production parameters} 
Following~\textcite{golosov2014optimal}, we set $\alpha=0.3$, $\nu=0.04$ and $\rho=-0.058$. The weight $\kappab$ is identified from the ratio of brown to green energy bills (total expenditure, i.e., price times quantity) in
2025. The brown bill uses the 2025 average prices of oil, coal and gas~\parencite{worldbank2026pink} and their consumption \parencite{ei2026}, with fuel carbon contents from~\textcite{epa2024factors}; the green bill
uses the levelized cost of electricity (LCOE) of each renewable source \parencite{irena2026}, weighted by its electricity generation~\parencite{ember2026}.
Since the LCOE is per kWh of electricity,
the green bill is computed from electricity generated rather than primary energy.
\begin{remark} Ember reports solar generation as a single category that includes both photovoltaic and solar thermal (concentrated solar power, CSP) generation~\parencite{embermethod}; we apply the photovoltaic LCOE to all solar generation. With 8.4~GW installed in 2025 \parencite{irena2026}, CSP accounts for less than 1\% of solar generation, and pricing it at its own LCOE would raise the average green price by about 0.2\%.
\end{remark}
\noindent
We obtain $\kappab=0.898$, and the two bills together represent $4.2\%$ of world GDP in 2025~\parencite[Table~A1, p.~119]{imf2026weo}, consistent with $\nu=0.04$.

\subsection{Energy TFPs}
Green energy is expressed in gigatons of carbon (GtC) of fossil equivalent: green consumption in EJ~\parencite{ei2026} is multiplied by the carbon content per EJ of fossil energy in 2025, based on fossil emissions of 38.1~GtCO$_2$~\parencite{friedlingstein2026budget}. Following~\textcite{golosov2014optimal}, the energy TFPs are obtained from wage equalization across sectors: $A_{i,\tzr}$ is the ratio of the wage to the price per GtC of energy $i\in\{b,g\}$, where the wage is implied by the labor share of final-good production and the prices are those of the energy bills above, rescaled so that energy expenditure equals $\nu Y_{\tzr}$. Per five-year period, we obtain $A_{b,\tzr}=1003.67$ and $A_{g,\tzr}=769.27$. The final-good TFP $\Aof=92.68$ is then set so that the model reproduces world GDP in 2025. All initial values are computed from 2025 data and are therefore common to the five SSPs. TFP growth rates are set to $g_b=2\%$ and $g_g=3\%$.

\subsection{Carbon cycle and damages}
The annual decay rate of atmospheric carbon is estimated by least squares so that the carbon dynamics of the model reproduce the concentration paths of the five SSP baselines over 2020--2100, given their emissions; we obtain $0.0119$ per year, that is, $\de=0.0581$ per five-year period. The initial stock is $\cS_{\tzr}=883.2$~GtC, corresponding to the 2025 global mean CO$_2$ concentration of 425.62~ppm~\parencite{noaa2026aggi}.

Damages enter output through $\Omega_t=e^{-\gamma_t(\cS_t-\Sb)}$, with $\Sb=581$~GtC~\parencite{golosov2014optimal}. Unlike in~\textcite{golosov2014optimal}, $\gamma_t$ is not constant: along each SSP, it is set so that the damage factor matches the damage function of~\textcite{howard2017meta} at the scenario's temperature,
\begin{equation}\label{eq:gamma-calib}
    \gamma_t = -\frac{\ln\bigl(1-D(T_t)\bigr)}{\cS^{\mathrm{SSP}}_t-\Sb},
    \qquad D(T)=\psi\,T^2,
\end{equation}
where $T_t$ and $\cS^{\mathrm{SSP}}_t$ are the temperature and CO$_2$ concentration projected by the SSP, shifted to their observed 2025 levels ($1.44^{\circ}$C above 1850--1900 for temperature~\parencite{wmo2026temperature}), and $\psi=1.25\times0.595\%$, the base case of~\textcite{howard2017meta}, which implies a loss of $6.7\%$ of GDP at $3^{\circ}$C, within the $3.2$--$9.2\%$ range of non-catastrophic damages reported by~\textcite[p.~3289]{howard2025methodology}.

The path $\gamma_t$ is an exogenous damage-intensity scenario: it carries the convexity of damages in temperature, while $\cS_t$ remains the planner's state variable. Beyond 2100, $\gamma_t$ is held at $\gammaf:=\gamma_{2100}$. Across SSPs, $\gamma_{2025}=5.14\times10^{-5}$, and $\gamma_{2100}$ ranges from $1.09\times10^{-4}$ (SSP1) to $1.27\times10^{-4}$ (SSP4); since $\gamma_t$ is a damage per GtC, it does not follow the ranking of 2100 temperatures (from $3.1^{\circ}$C in SSP1 to $5.1^{\circ}$C in SSP5).

\subsection{Discounting and capital}
Following~\textcite{golosov2014optimal}, the annual discount factor is $\beta_a=0.985$, so that $\beta=0.985^5\approx0.927$ per five-year period. The initial capital stock is set by equating the gross return to one unit of capital over one model period to $(1+r)^h$, where $r=5\%$ is the annual net return to capital. Since the gross return equals the marginal product of capital $\alpha\tilde{Y}_{t_0}/K_{t_0}$ plus undepreciated capital $1-\Delta_h$, this gives
\[
    K_{t_0} = \frac{\alpha\,\tilde{Y}_{t_0}}{(1+r)^h - 1 + \Delta_h},
\]
where $h=5$ is the number of years per model period, $\Delta_h=1-(1-\delta)^h$ is the depreciation rate over one period with an annual rate $\delta=5\%$, and $\tilde{Y}_{t_0}$ is world output over the first period, five times 2025 world GDP~\parencite[Table~A1, p.~119]{imf2026weo}. We obtain $K_{t_0}=\$352.8$~trillion, about three times annual GDP.     
In the full-depreciation variant ($\delta=1$), for which the stationary value function is known in closed form, $K_{\tzr}$ and $\Aof$ are recalibrated in the same way, to $\$138.9$~trillion and $122.58$, respectively.

All flows in the model (output, energy, emissions) are per five-year period, consistent with $\de$. All baseline parameters are summarized in Table~\ref{tab:parameters}.

\begin{table}[!htbp]
    \centering
    \begin{tabular}{|c|c|c|c|c|c|c|c|}
        \hline
        $\alpha$ & $\nu$ & $\rho$ & $\kappab$ & $\Aof$ & $A_{b,\tzr}$ & $A_{g,\tzr}$ & $\beta$ \\
        \hline\hline
        0.3 & 0.04 & -0.058 & 0.898 & 92.68 & 1003.67 & 769.27 & $0.985^5$ \\
        \hline
        $g_b$ & $g_g$ & $\de$ & $\delta$ & $\gamma_{2025}$ & $\gammaf$ & $\Sb$ & $\cS_{\tzr}$ \\
        \hline\hline
        2\% & 3\% & 0.0581 & 5\% & $5.14\times10^{-5}$ & $1.09$--$1.27\times10^{-4}$ & 581 & 883.2 \\
        \hline
    \end{tabular}
    \caption{Baseline parameters, per five-year period ($g_b$, $g_g$, $\delta$ annual); $\cS_{\tzr}$ is the 2025 carbon stock in GtC.}
    \label{tab:parameters}
\end{table}

\section{Numerical Methods}\label{subs:numerical-method}
For $t<\Tf$, we solve the Bellman equation~\eqref{eq:BE-t} in two cases: the \emph{constrained} problem, which imposes the mandate $\Sp\le S$ at every date, and the \emph{unconstrained} problem, in which the planner only internalizes climate damages. Both are solved by a backward-forward algorithm, initialized at the corresponding stationary-regime value function. In the numerical computations, the grid, the transitions and the figures of Section~\ref{subs:numerics-results} are expressed in total carbon stock $\cS=\Sb+S$, as in~\eqref{eq:excess-carbon-stock}.

\subsection{Stationary regime} At $\Tf$, the value function $V(\Tf,\cdot,\cdot)$ solves the stationary Bellman equation, with parameters held at their 2100 values,
\begin{equation}\label{eq:BE-partial-dep}
    V(K,S) = \sup_{\{C,\Lof,\Lbf,\Lgf\}}\Big\{
        \ln(C) + \beta \,V(\Kp,\Sp)
    \Big\},
\end{equation}
subject to
\begin{equation}\label{eq:transitions-partial-dep}
    \Kp = (1-\Delta_h)\,K + \tY(K,S,\Lof,\Lbf,\Lgf) - C, \qquad
    \Sp = (1-\de)S + \Abf\,\Lbf,
\end{equation}
and the constraints~\eqref{eq:constraints-simple-notations}.

With partial depreciation ($\delta<1$), this equation does not admit a closed-form solution. We compute it by value iteration of~\eqref{eq:BE-partial-dep}, starting from $\Vans$ or from a previously computed solution, until the maximum change over the grid falls below $10^{-4}$. Without the stock constraint, the same iteration is run without $\Sp\le S$, starting from the constrained solution. With full depreciation ($\delta=1$), the stationary value function is known in closed form, $\Vans$, which provides a benchmark for the numerical method: with $K_{\tzr}$ and $\Aof$ recalibrated as described in Section~\ref{s:Calibration}, value iteration recovers $\Vans$ with a maximum relative error of $1.5\times10^{-5}$ on the grid.

\subsection{Backward pass} Let $\{t_0<t_1<\cdots<t_n=\Tf\}$ be the time grid with step $h=5$ years. Starting from $V_{t_n}$, we walk backward: for $k=n-1,\ldots,0$,
\begin{equation}\label{eq:bellman-backward}
    V_{t_k}(K,S) = \sup_{\{C,\Lof,\Lbf,\Lgf\}}\Big\{
        \ln(C) + \beta\, V_{t_{k+1}}(\Kp,\Sp)
    \Big\},
\end{equation}
subject to the dynamics~\eqref{eq:dynamics-SP} with $\delta$ replaced by $\Delta_h$ and constraints~\eqref{eq:constraints-simple-notations}, the constraint $\Sp\le S$ being dropped in the unconstrained case. The value function is computed on a $60\times60$ grid with $K\in[0.8K_{\tzr},5K_{\tzr}]$ and $\cS\in[1.25\,\Sb,4\,\Sb]$. At each grid point, the supremum is computed by sequential least squares programming (SLSQP), as implemented in SciPy~\parencite{virtanen2020scipy}, with analytical gradients, over labor allocations and next-period capital, consumption following from the resource constraint. Since $(\Kp,\Sp)$ need not lie on the grid, $V_{t_{k+1}}$ is evaluated off-grid by bicubic spline interpolation. In both the stationary iteration and the backward pass, the constraints~\eqref{eq:constraints-simple-notations} are imposed numerically as $\Lof,\Lbf,\Lgf\ge10^{-8}$, $\Lof+\Lbf+\Lgf\le L_t$, $C\ge0$, $\Kp$ within the grid and, in the constrained case, $\Sp\le S$; the savings floor $s\tY\le\Kp$ and the lower bounds on labor are not imposed. When SLSQP does not report convergence, which happens at 12--17\% of grid points in the final stationary iterations, the best feasible candidate is kept. These are line-search messages rather than failures: the tolerance on the objective ($10^{-12}$) is close to machine precision, and loosening it to $10^{-8}$ removes all of them but changes the value function by up to $1.1\times10^{-3}$.

\subsection{Forward step} Starting from $(K_{\tzr},\cS_{\tzr})$, the optimal path is obtained by evaluating at each date $t_k$ the policy functions of $t_k$ at the current state,
\[
    L^*_{i,t_k} = L_i(t_k, K_{t_k}, S_{t_k}), \quad
    K^*_{t_{k+1}} = K'(t_k, K_{t_k}, S_{t_k}),
\]
with consumption and the carbon stock following from the dynamics~\eqref{eq:dynamics-SP} with $\delta$ replaced by $\Delta_h$.

\subsection{Prices} Along the optimal path, we report three quantities in \$/tCO$_2$. The tax $\tax_t$ of~\eqref{eq:def-emission-price} is computed from the marginal products of labor at the optimal allocation, and requires no derivative of the value function. The social cost of carbon is computed by perturbation: $0.1$~GtC is added to the stock at $t_k$ and decays at rate $\de$, the planner's choices are held fixed, and the resulting loss of discounted utility is converted into consumption at $t_k$; beyond $\Tf$, the path is extended with the stationary policies over 300 years (1000 years for the discount-factor sensitivity). Finally, the carbon-stock cost $\chi_t$ of~\eqref{eq:def-carbon-price} is obtained from the derivative of the spline interpolant of $V_t$. Values are converted from consumption units per GtC into \$/tCO$_2$ by the factor $1000\times\frac{3}{11}\times\frac{2.075}{2.124}\approx266.4$, which also converts model to physical GtC.

\section{Numerical Application}\label{subs:numerics-results}
\begin{figure}[!htbp]
  \centering
  \begin{subfigure}[t]{0.48\textwidth}
    \centering
    \includegraphics[width=\linewidth]{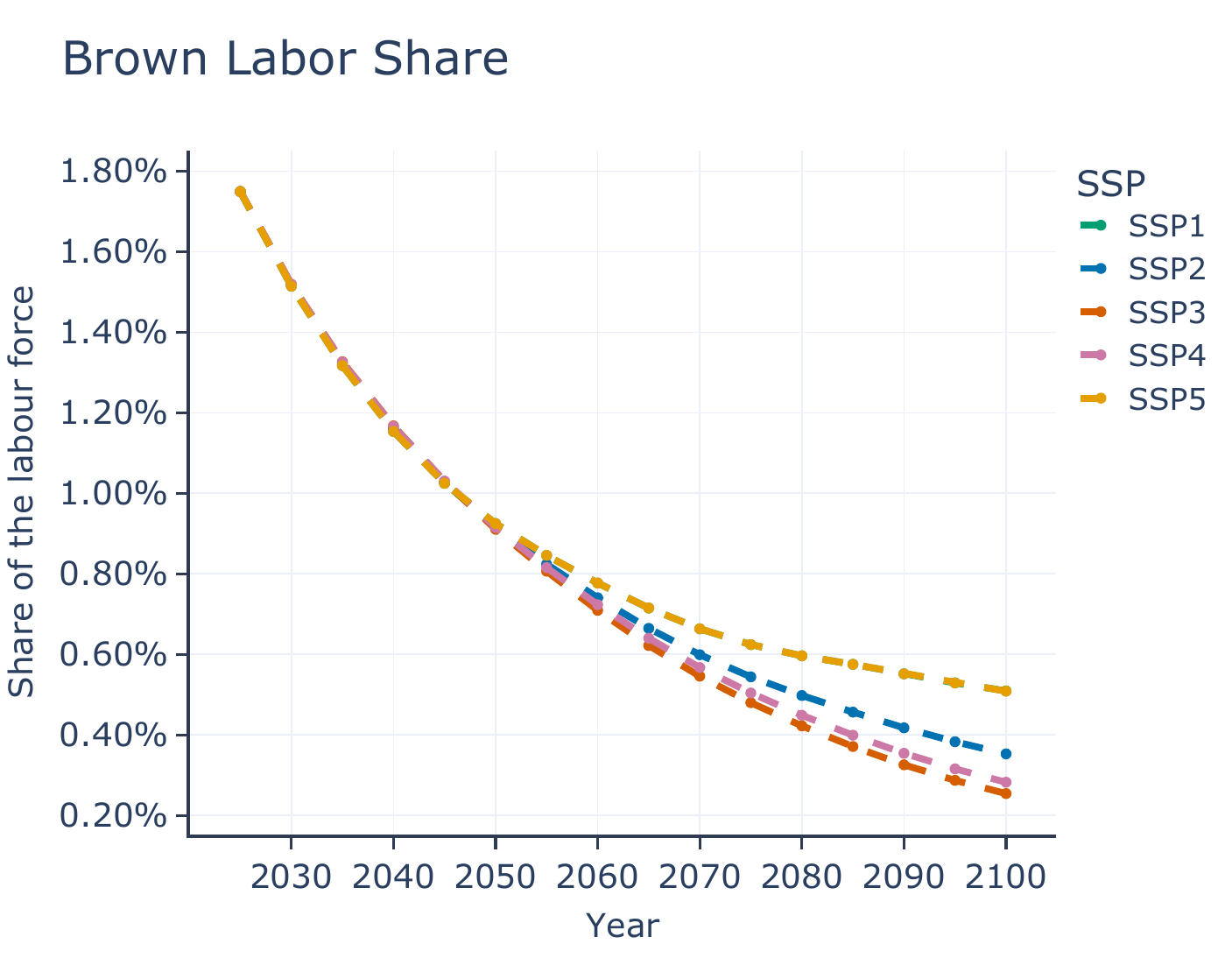}
    \caption{Brown energy labor share $L_{b,t}/L_t$ over time.}
    \label{fig:lb}
  \end{subfigure}\hfill
  \begin{subfigure}[t]{0.48\textwidth}
    \centering
    \includegraphics[width=\linewidth]{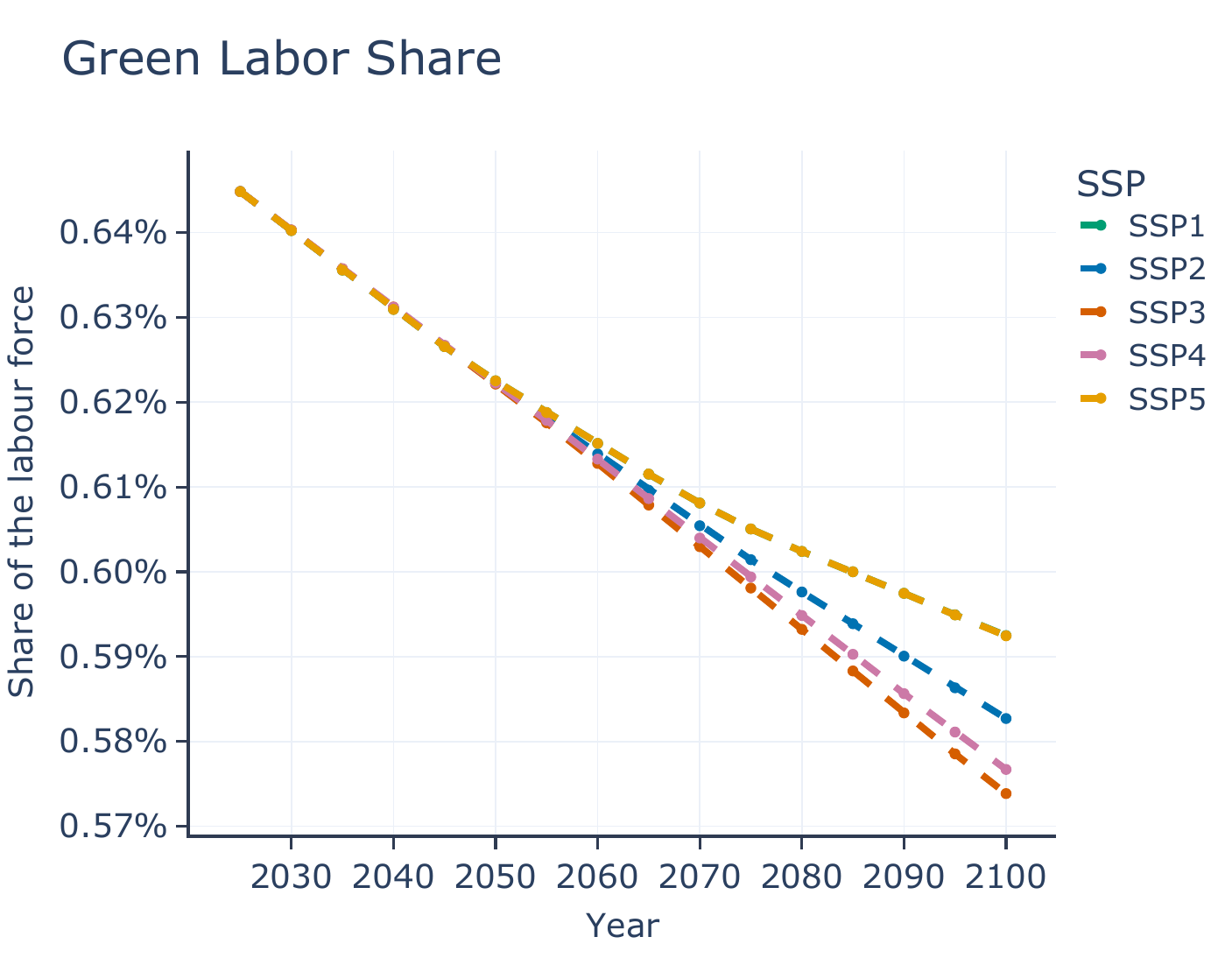}
    \caption{Green energy labor share $L_{g,t}/L_t$ over time.}
    \label{fig:lg}
  \end{subfigure}
  \caption{Share of the labor force in (a) brown and (b) green energy production, constrained problem, SSP1--SSP5.}
  \label{fig:optimal-Lb-Lg-baseline}
\end{figure}

\begin{figure}[!hbtp]
    \centering
    \begin{minipage}{.48\textwidth}
        \centering
        \includegraphics[width=\linewidth]{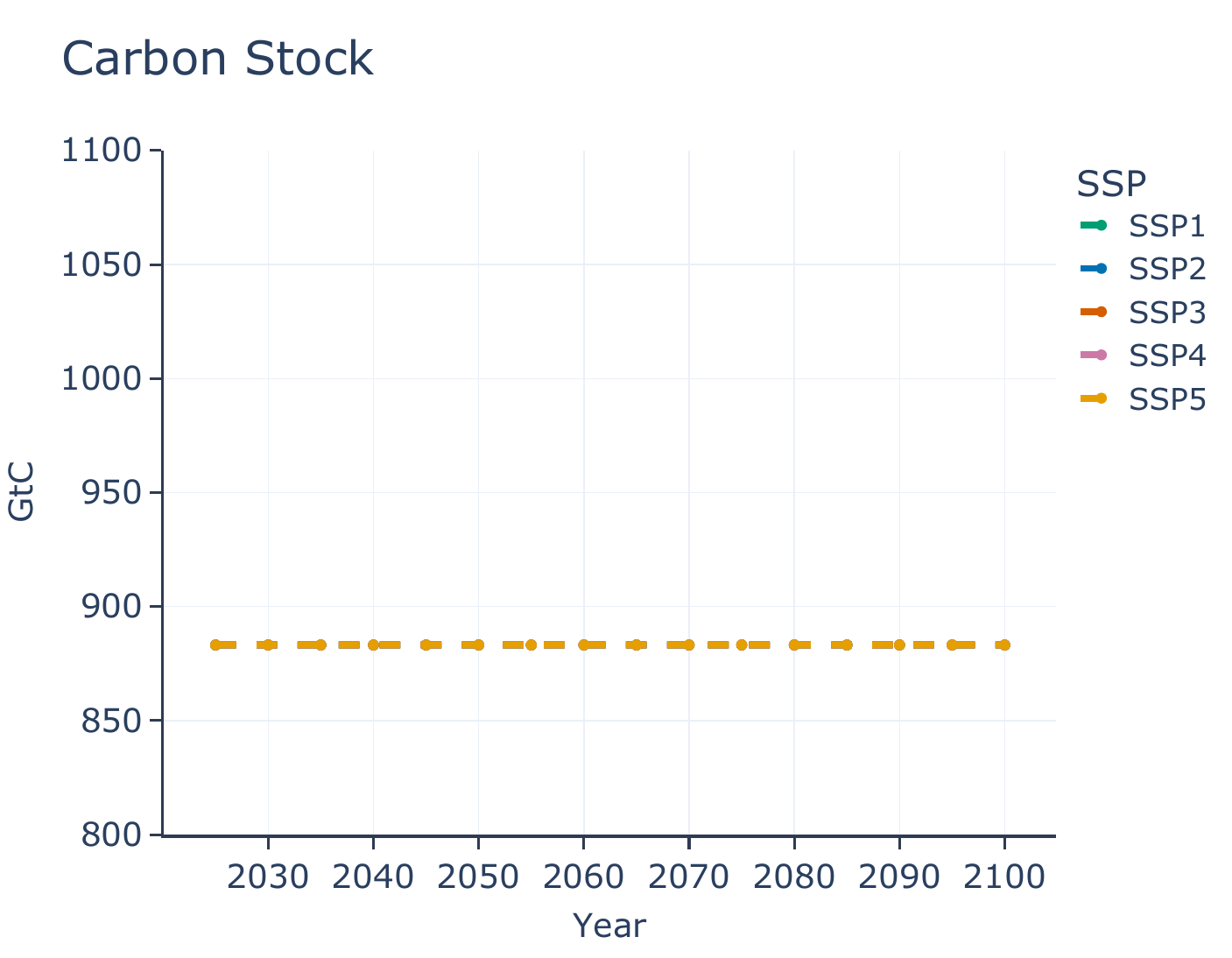}
        \caption{Carbon stock $\cS_t$ (GtC), constrained problem, SSP1--SSP5.}
        \label{fig:carbon-stock}
    \end{minipage}%
    \hspace{0.02\textwidth}
    \begin{minipage}{.48\textwidth}
        \centering
        \includegraphics[width=\linewidth]{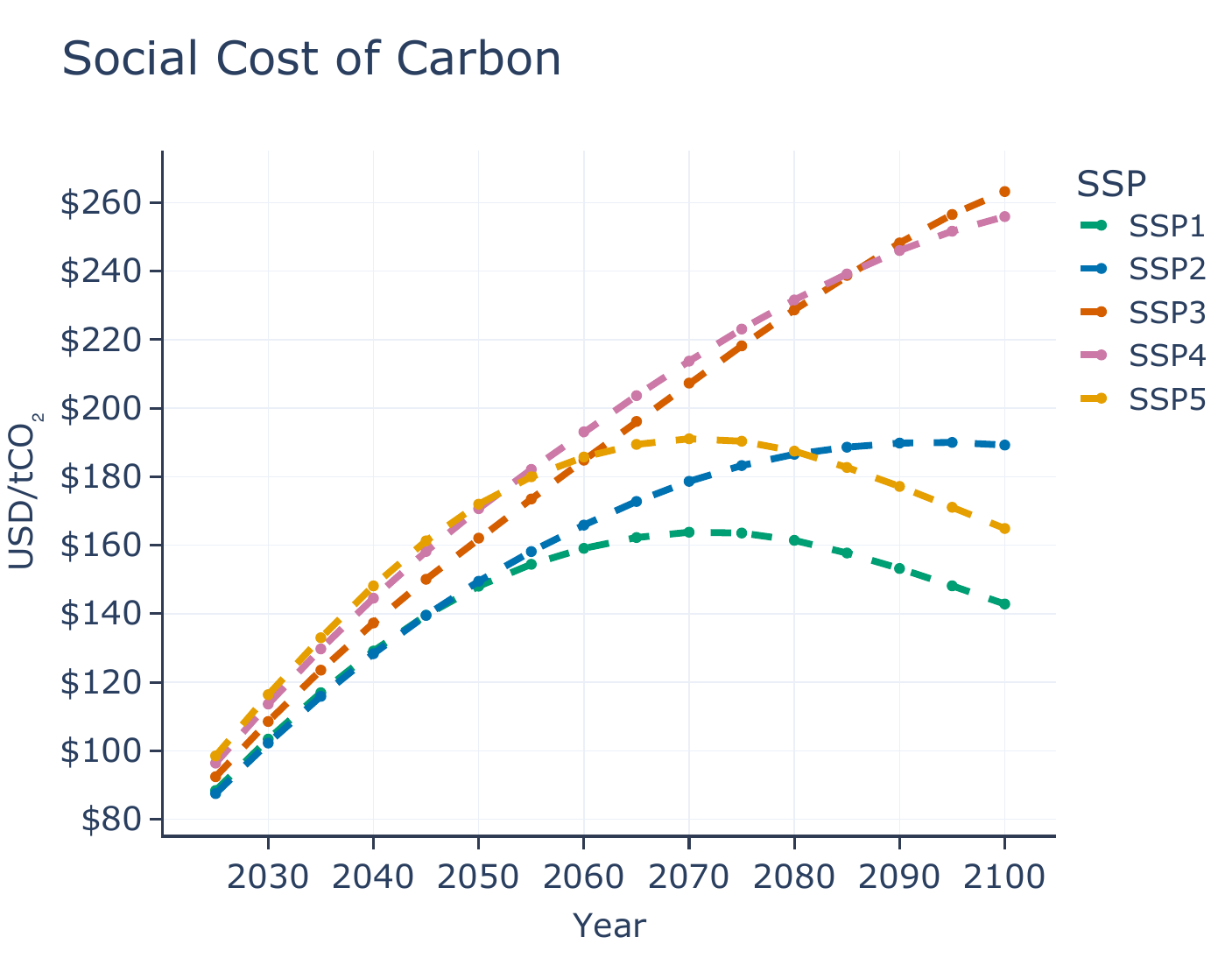}
        \caption{Social cost of carbon $\mathrm{SCC}_t$ (\$/tCO$_2$), constrained problem, SSP1--SSP5.}
        \label{fig:carbon-scc}
    \end{minipage}
\end{figure}

\begin{figure}[!hbtp]
    \centering
    \begin{minipage}[t]{.48\textwidth}  
        \vspace{0pt}                     
        \centering
        \includegraphics[width=\linewidth]{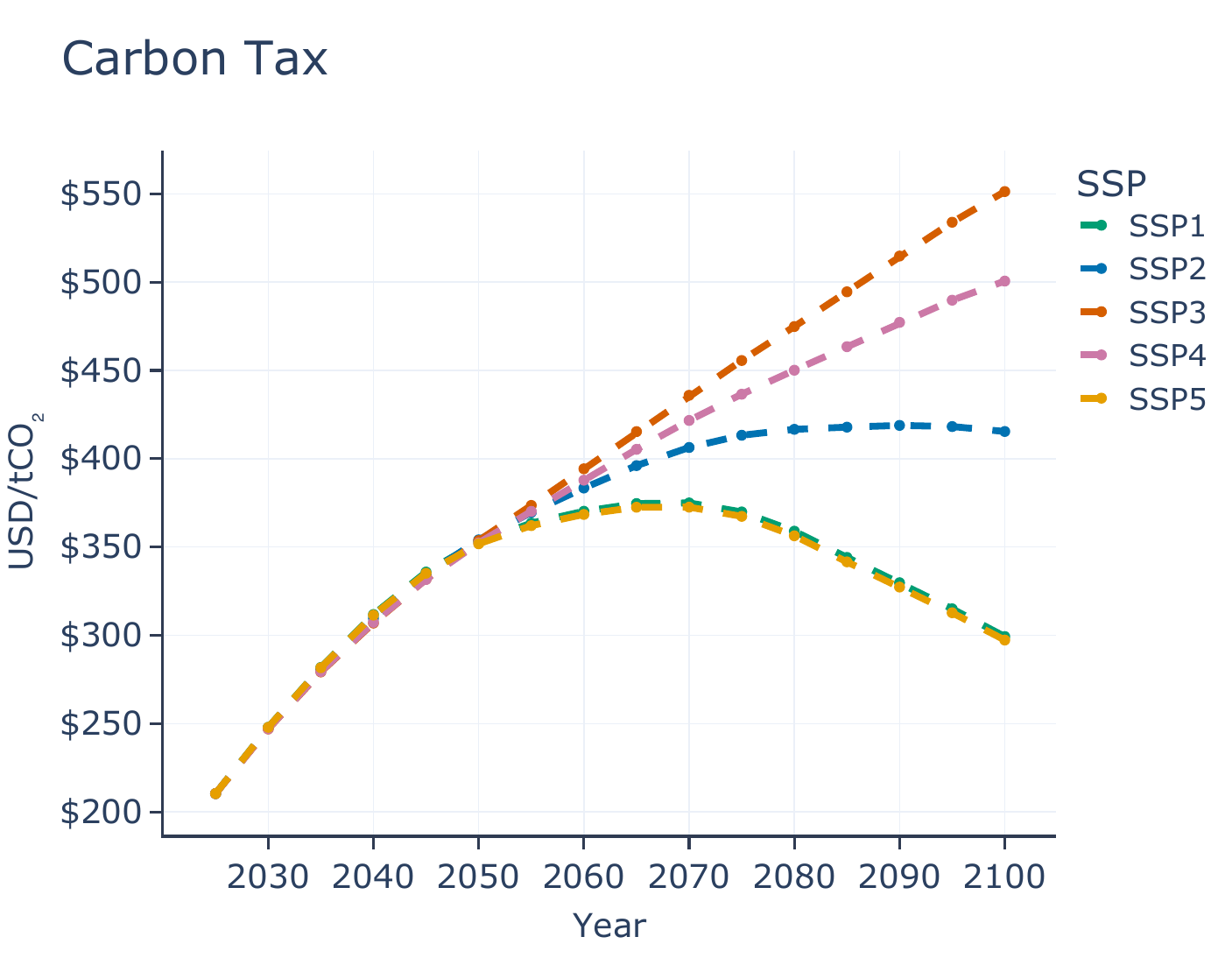}
        \caption{Carbon tax $\tax_t$ (\$/tCO$_2$), constrained problem, SSP1--SSP5.}
        \label{fig:emission-price}
    \end{minipage}%
    \hspace{0.02\textwidth}
    \begin{minipage}[t]{.48\textwidth}  
        \vspace{0pt}                     
        \centering
        \includegraphics[width=\linewidth]{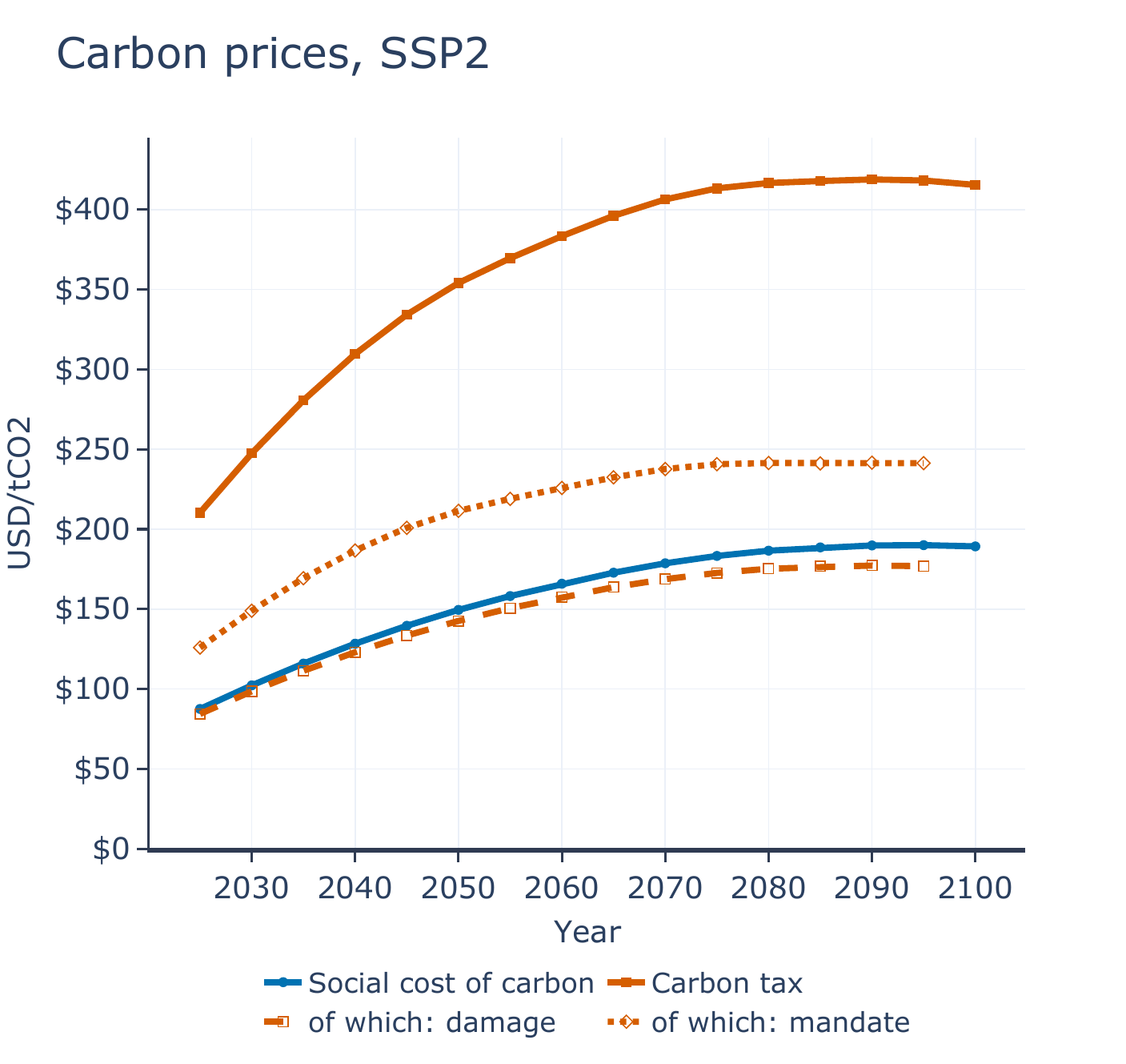}
        \caption{Social cost of carbon $\mathrm{SCC}_t$, carbon tax $\tax_t$, discounted next-period social cost of carbon $\beta\frac{C_t}{C_{t+1}}\mathrm{SCC}_{t+1}$ (damage) and mandate component $\tax_t-\beta\frac{C_t}{C_{t+1}}\mathrm{SCC}_{t+1}$ (mandate) (\$/tCO$_2$), constrained problem, SSP2.}
        \label{fig:price-decomposition}
    \end{minipage}
\end{figure}

Figures~\ref{fig:optimal-Lb-Lg-baseline}--\ref{fig:price-decomposition} display the key quantities along the optimal path of the constrained problem. The five SSPs, introduced by 
\textcite{oneill2017roads} and used as the basis for the Intergovernmental Panel on Climate Change (IPCC) Sixth Assessment Report~\parencite{ipcc2021ar6}, describe alternative trajectories of global socioeconomic development through 2100. They span a two-dimensional space of challenges to climate mitigation and adaptation. {SSP1} (Sustainability) features low challenges on both 
dimensions: rapid technological progress, reduced inequality, and a shift toward low-carbon energy, resulting in the lowest emissions and temperature trajectories. {SSP2} (Middle of the Road) 
represents a continuation of current trends, with moderate mitigation and adaptation challenges and a balanced energy mix. {SSP3} (Regional Rivalry) combines high challenges on both 
dimensions: nationalism, slow growth, and heavy reliance on fossil fuels produce the highest population growth and among the highest 
emissions. {SSP4} (Inequality) features low mitigation challenges due to rapid technological development in high-income economies, but high adaptation challenges driven by persistent inequality and limited investment in human capital in lower-income countries. {SSP5} (Fossil-fueled Development) is characterized by rapid economic growth and high energy demand met predominantly by fossil fuels, producing high emissions alongside 
low adaptation challenges. In our model, the SSPs enter only through working-age labor and the damage-intensity path $\gamma_t$ (Section~\ref{s:Calibration}); all initial values are common to the five scenarios.

\subsection{Labor allocation}
Figure~\ref{fig:optimal-Lb-Lg-baseline} shows the shares of the labor force in brown and green energy. In every SSP, the stock constraint binds from 2025: brown energy is set to the amount absorbed by carbon decay, $A_{b,t}L_{b,t}=\de(\cS_{\tzr}-\Sb)$, which requires $1.75\%$ of the labor force in 2025, about a third of its calibrated 2025 level. Brown labor then falls in inverse proportion to brown productivity and is the same in all SSPs; its share differs across scenarios only through the size of the labor force, from $0.25\%$ in SSP3 to $0.51\%$ in SSP1 and SSP5 in 2100. Green labor, by contrast, stays close to its calibrated level, from $0.64\%$ of the labor force in 2025 to between $0.57\%$ (SSP3) and $0.59\%$ (SSP1, SSP5) in 2100: the reduction in brown energy is not offset by a reallocation of labor to green energy, whose production grows through productivity.

\subsection{Social cost of carbon}
Figure~\ref{fig:carbon-scc} plots the social cost of carbon. In 2025, it ranges from $\$87.5$/tCO$_2$ (SSP2) to $\$98.5$/tCO$_2$ (SSP5). It then rises in every scenario, driven by the increase in the damage intensity $\gamma_t$ along each SSP, but the scenarios diverge after 2050. In SSP3 and SSP4, it keeps rising until 2100, to $\$263$ and $\$256$/tCO$_2$. In SSP2, it levels off at about $\$190$/tCO$_2$ from 2090. In SSP1 and SSP5, it peaks in 2070, at $\$164$ and $\$191$/tCO$_2$, and declines afterwards, to $\$143$ and $\$165$/tCO$_2$ in 2100: the labor force shrinks in these two scenarios, and since productivity is common to all SSPs, so does output, and with it the damage caused by one more ton of carbon.

\subsection{Carbon tax}
The tax is $\$210.4$/tCO$_2$ in 2025 in every SSP (Figure~\ref{fig:emission-price}): all initial values are common to the five scenarios, and the binding constraint sets essentially the same labor allocation in 2025. It is between $2.1$ and $2.4$ times the social cost of carbon. It peaks in 2070 in SSP1 and SSP5, at $\$375$ and $\$373$/tCO$_2$, and in 2090 in SSP2, at $\$419$/tCO$_2$, and keeps rising in SSP3 and SSP4; in 2100, it is $\$297$ (SSP5), $\$299$ (SSP1), $\$416$ (SSP2), $\$501$ (SSP4) and $\$551$/tCO$_2$ (SSP3), that is, $1.8$ to $2.2$ times the social cost of carbon. Figure~\ref{fig:price-decomposition} decomposes the tax into the discounted social cost of carbon of the next period, which reflects damages, and the mandate component. The mandate component is defined as the residual $\tax_t-\beta\frac{C_t}{C_{t+1}}\,\mathrm{SCC}_{t+1}$. When the constraint binds, it differs from $C_t\mu_t$ in Proposition~\ref{prop:emission-price-kkt} by~\eqref{eq:tau-scc}. For SSP2 in 2025, the discounted social cost of carbon accounts for $\$84.4$ and the mandate component for $\$125.9$/tCO$_2$, that is, $60\%$ of the tax.

\subsection{Impact of the mandate}\label{subs:unreg-num}
We now solve the unconstrained problem, in which the planner internalizes climate damages but the constraint $\Sp\le S$ is imposed at no date, including in the stationary regime.

\subsubsection{Carbon stock} Without the constraint, the carbon stock rises in every SSP, from $883.2$~GtC in 2025 to between $1\,021$~GtC (SSP5) and $1\,064$~GtC (SSP2) in 2100, whereas with the mandate it stays at its 2025 level: the stock constraint binds at every date (Figure~\ref{fig:stock-cap-nocap}).

\subsubsection{Prices} 
\begin{figure}[!hbtp]
    \centering
    \begin{minipage}{.48\textwidth}
        \centering
        \includegraphics[width=\linewidth]{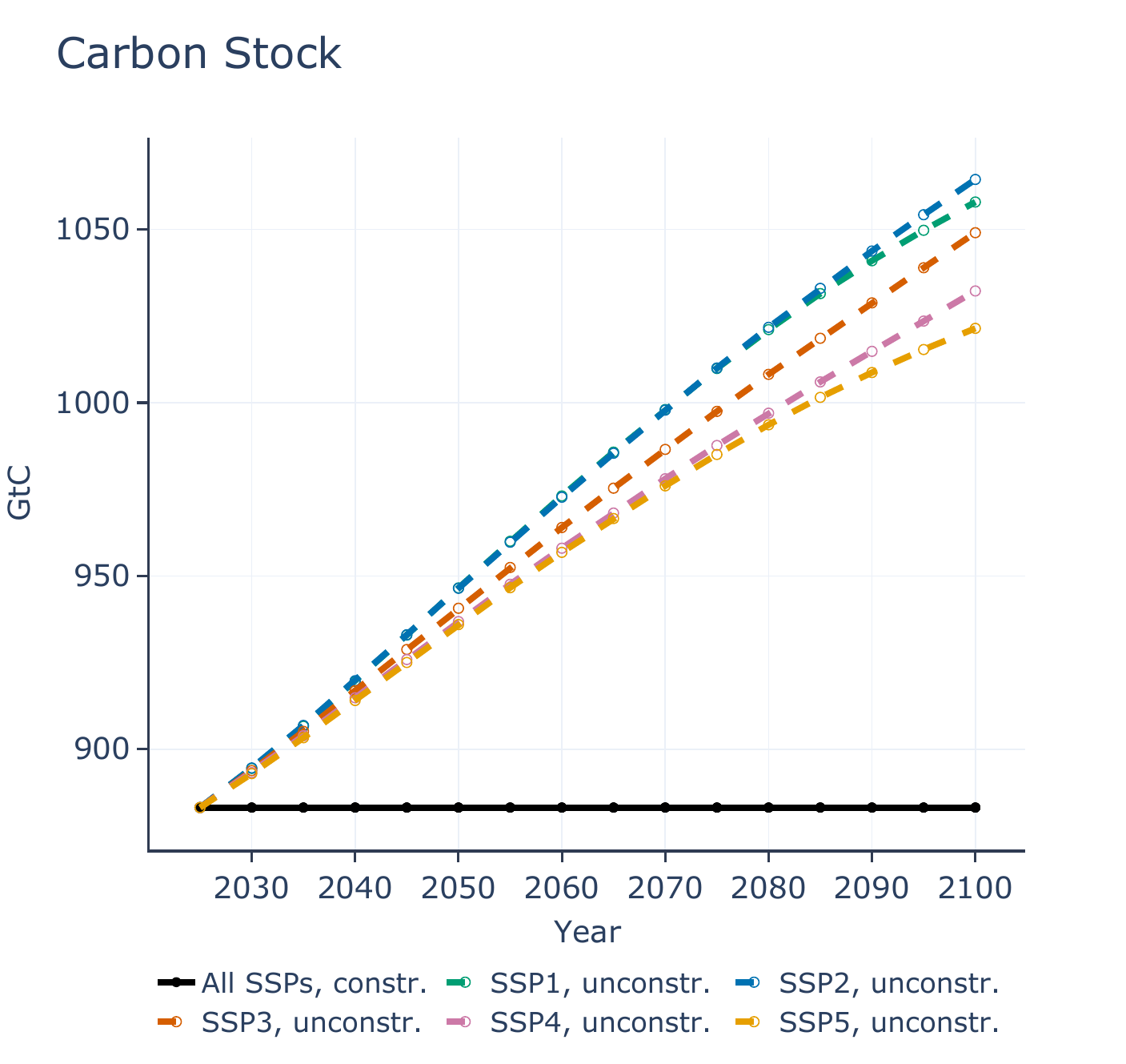}
        \caption{Carbon stock $\cS_t$ (GtC) in the constrained and unconstrained problems, SSP1--SSP5.}
        \label{fig:stock-cap-nocap}
    \end{minipage}%
    \hspace{0.02\textwidth}
    \begin{minipage}{.48\textwidth}
        \centering
        \includegraphics[width=\linewidth]{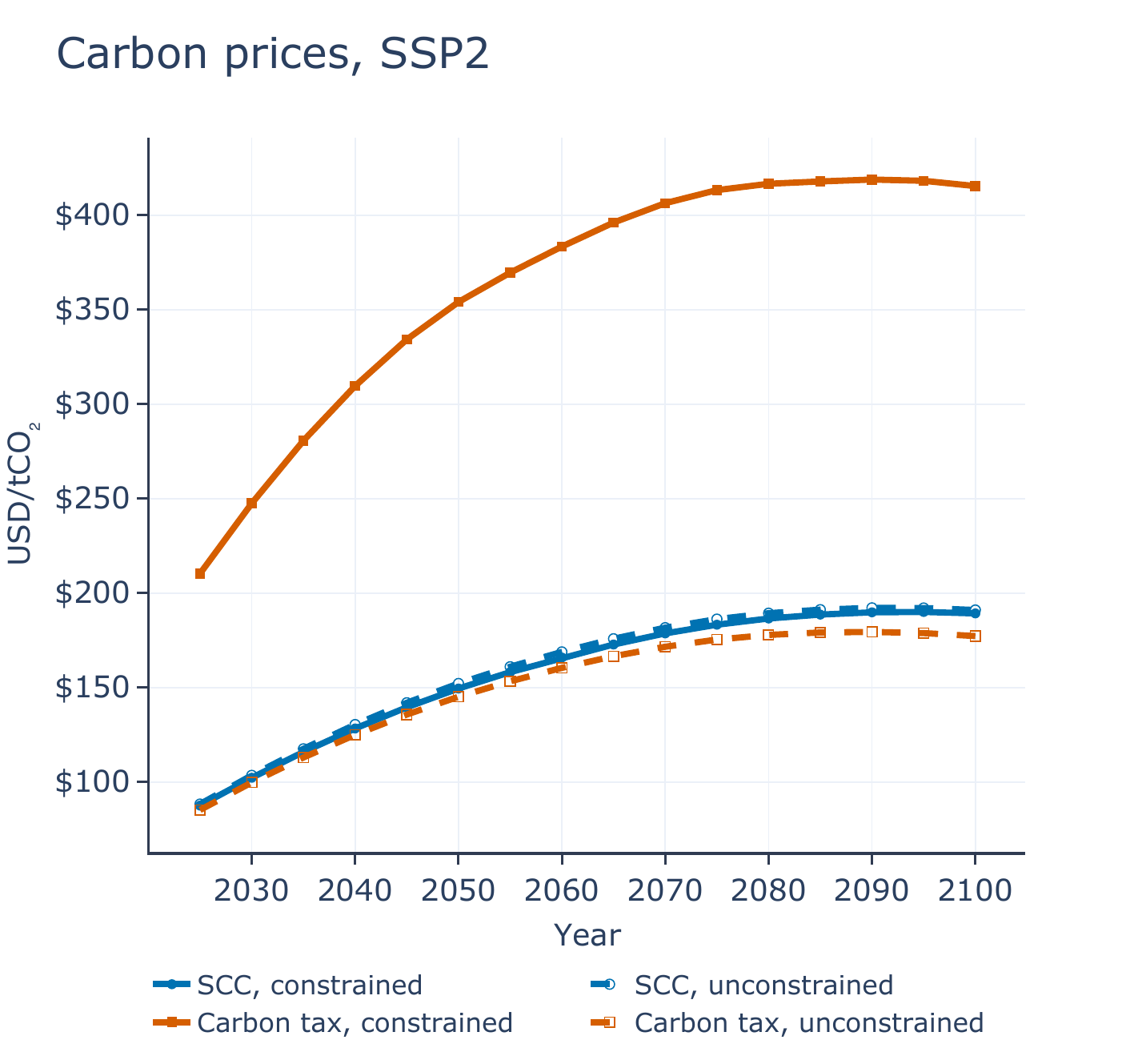}
        \caption{Social cost of carbon $\mathrm{SCC}_t$ and carbon tax $\tax_t$ (\$/tCO$_2$) in the constrained and unconstrained problems, SSP2.}
        \label{fig:prices-cap-nocap}
    \end{minipage}
\end{figure}

The social cost of carbon is almost unaffected by the mandate: in 2025, it is about $1\%$ higher without it (Table~\ref{tab:cap-nocap}). The tax, in contrast, falls to the discounted social cost of carbon, since the mandate component vanishes: in SSP2, it is $\$85.2$/tCO$_2$ without the mandate, against $\$210.4$ with it (Figure~\ref{fig:prices-cap-nocap}). Consistently, without the mandate, $\chi_t$ approximately equals the social cost of carbon at every date and $C_t\mu_t$ is below $10^{-3}$ through 2095, in all five SSPs. With the mandate, the carbon-stock cost $\chi_t$ is negative in 2025 in every SSP, from $-\$31.6$ (SSP2) to $-\$4.2$/tCO$_2$ (SSP5), because the value of loosening the cap exceeds the damages from a higher stock (Remark~\ref{rem:tau-scc}); it turns positive by 2100 in every SSP except SSP2.

\subsubsection{Welfare cost} We measure the welfare cost of the constraint as the permanent fraction $\lambda$ of consumption that equates welfare with and without it: $\ln(1-\lambda)/(1-\beta)$ equals the difference between the values of the constrained and unconstrained problems in 2025. It ranges from $0.63\%$ (SSP5) to $0.92\%$ (SSP2) of consumption (Table~\ref{tab:cap-nocap}), and follows the ordering of the carbon stock reached without the constraint in 2100: the further the unconstrained path would have taken the stock, the more costly it is to hold it at its 2025 level. For SSP3, value iteration in the unconstrained stationary regime stops at the iteration limit, with an oscillation of order $10^{-3}$ at the upper corner of the grid, far from the optimal path.

\begin{table}[!htbp]
  \centering
  \begin{tabular}{lccccc}
    \hline
     & SCC & $\tax$ & Mandate & $\cS_{2100}$ & Welfare \\
     & with / without & with / without & share & without (GtC) & cost \\
    \hline
    SSP1 & 88.4 / 89.2 & 210.4 / 86.2 & 59\% & 1\,058 & 0.86\% \\
    SSP2 & 87.5 / 88.3 & 210.4 / 85.2 & 60\% & 1\,064 & 0.92\% \\
    SSP3 & 92.4 / 93.3 & 210.4 / 90.5 & 57\% & 1\,049 & 0.83\% \\
    SSP4 & 96.4 / 97.2 & 210.4 / 94.7 & 55\% & 1\,032 & 0.72\% \\
    SSP5 & 98.5 / 99.3 & 210.4 / 96.9 & 54\% & 1\,021 & 0.63\% \\
    \hline
  \end{tabular}
  \caption{With and without the mandate: social cost of carbon $\mathrm{SCC}$ and carbon tax $\tax$ in 2025 (\$/tCO$_2$), carbon stock $\cS_{2100}$ (GtC) and welfare cost; the mandate share is that of the mandate component of $\tax$ (Figure~\ref{fig:price-decomposition}).}
  \label{tab:cap-nocap}
\end{table}

\subsection{Sensitivity to the discount factor}\label{subs:partial-dep}
\begin{figure}[!hbtp]
    \centering
    \begin{minipage}{.48\textwidth}
        \centering
        \includegraphics[width=\linewidth]{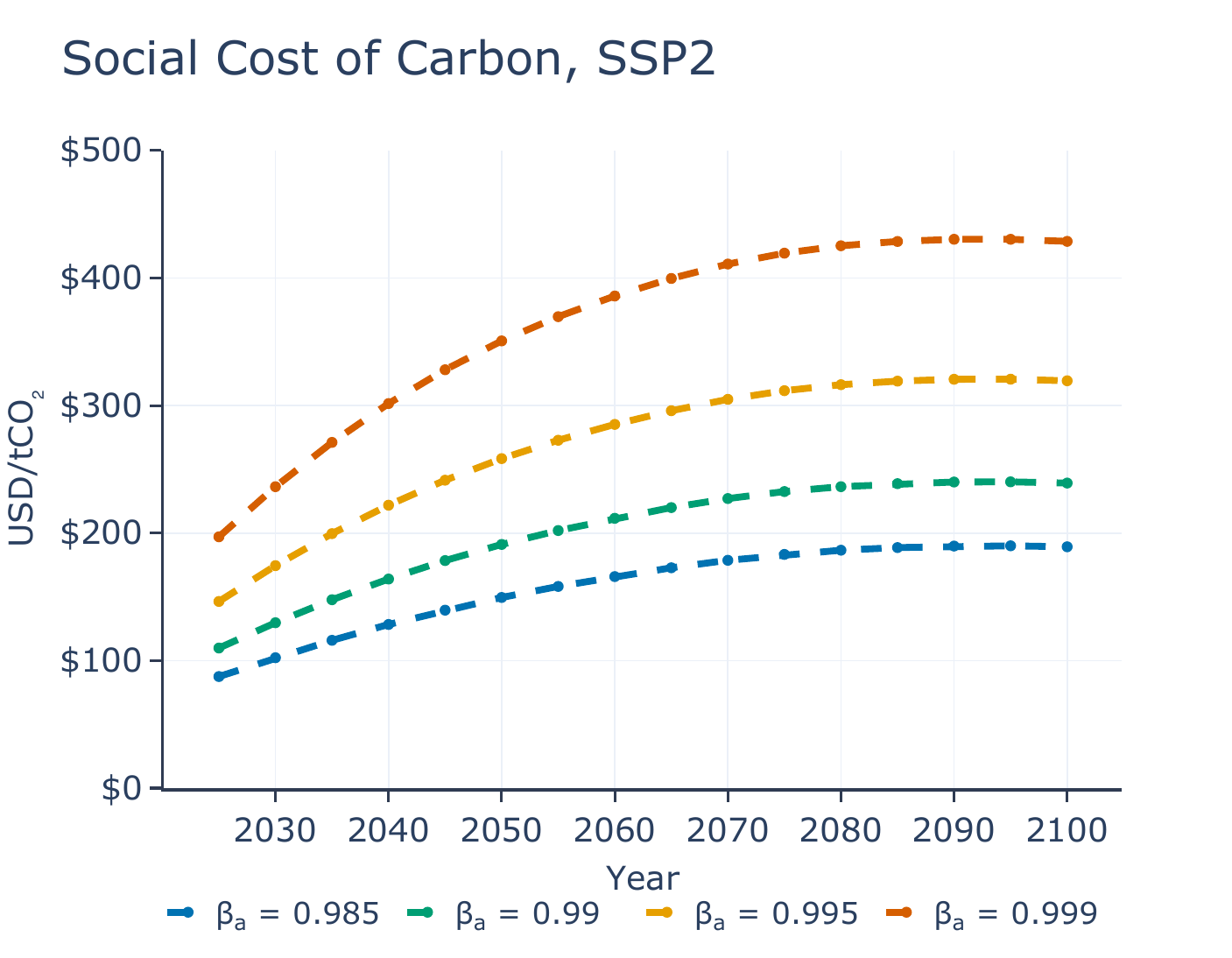}
        \caption{Social cost of carbon $\mathrm{SCC}_t$ (\$/tCO$_2$) by annual discount factor $\beta_a$, $\delta=5\%$, SSP2.}
        \label{fig:scc-beta-ssp2}
    \end{minipage}%
    \hspace{0.02\textwidth}
    \begin{minipage}{.48\textwidth}
        \centering
        \includegraphics[width=\linewidth]{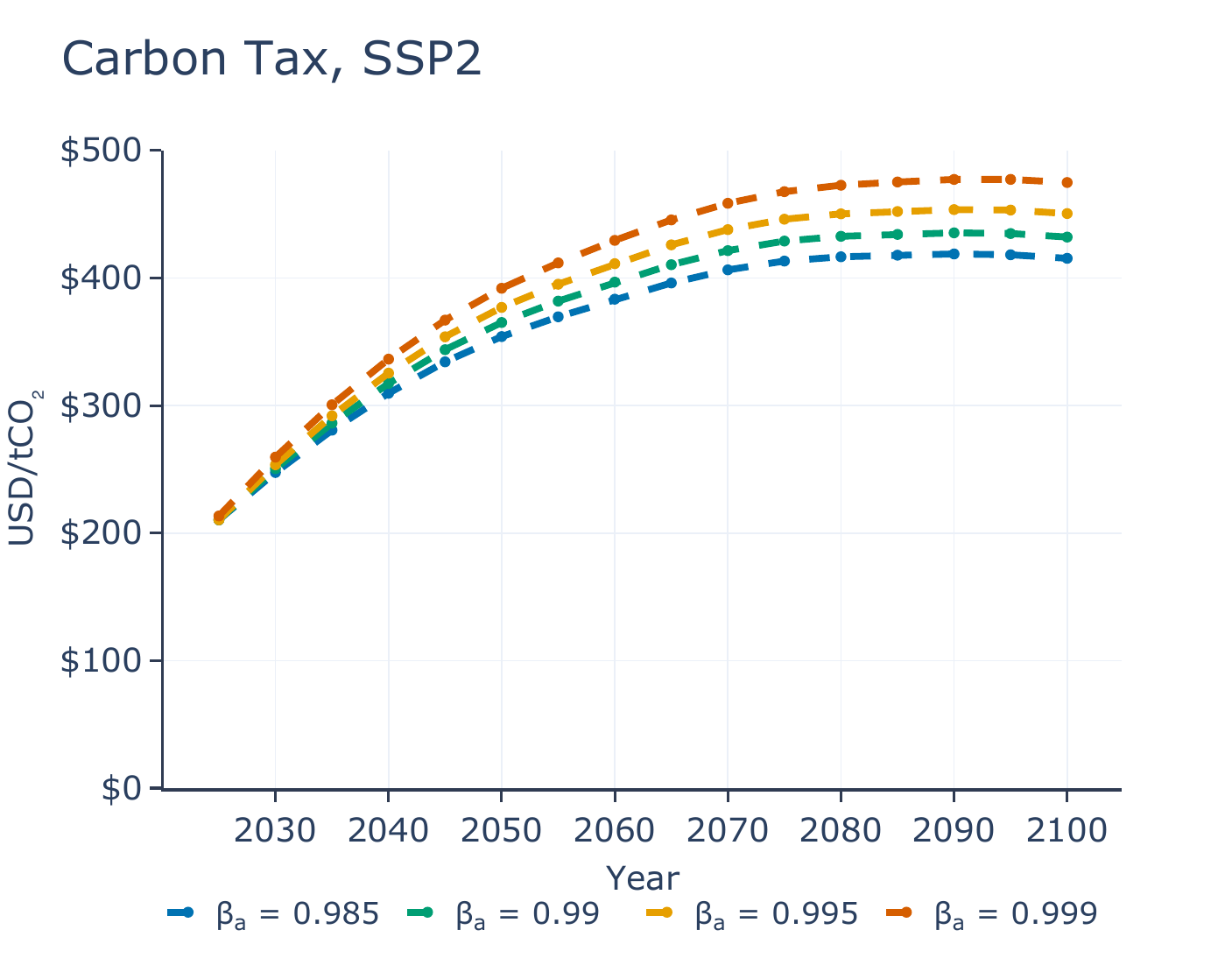}
        \caption{Carbon tax $\tax_t$ (\$/tCO$_2$) by annual discount factor $\beta_a$, $\delta=5\%$, SSP2.}
        \label{fig:price-beta-ssp2}
    \end{minipage}
\end{figure}

We vary the annual discount factor $\beta_a$ from $0.985$, the baseline value, to $0.99$, $0.995$ and $0.999$, that is, a pure rate of time preference from $1.5\%$ to $1\%$, $0.5\%$ and $0.1\%$, the last in the spirit of~\textcite{stern2007}; the discount factor per five-year period is $\beta_a^5$. Figures~\ref{fig:scc-beta-ssp2} and~\ref{fig:price-beta-ssp2} show, for SSP2, that the two prices respond differently. The social cost of carbon rises steeply with $\beta_a$, from $\$87.5$ to $\$109.8$, $\$146.4$ and $\$197.0$/tCO$_2$ in 2025, and from $\$189$ to $\$429$ in 2100; across SSPs, it rises by a factor of $1.66$ to $1.70$ in 2025 from $\beta_a=0.985$ to $0.995$. The tax, in contrast, is $\$210.4$/tCO$_2$ in 2025 for $\beta_a\le0.995$ in every SSP, and in 2100 it rises only from $\$416$ to $\$475$ between $\beta_a=0.985$ and $0.999$. In 2025, the binding constraint pins down the allocation, so that the tax does not depend on $\beta_a$: a higher discount factor raises its damage component and lowers its mandate component by the same amount. Under the constraint, the tax is thus much less sensitive to the discount rate than the social cost of carbon, and the gap between the two narrows as $\beta_a$ rises: at $\beta_a=0.999$, the social cost of carbon is close to the tax. For comparison, DICE-2023 gives a social cost of carbon for 2020 of $\$50$/tCO$_2$ on its cost-benefit optimal path, and $\$87$ and $\$176$/tCO$_2$ with constant discount rates of $3\%$ and $2\%$, in 2019 dollars~\parencite[Table~2]{barrage2024policies}; our values are for 2025, in 2025 dollars.

As $\beta_a$ approaches one, value iteration in the stationary regime converges more slowly, since the contraction factor of the exact Bellman operator is $\beta_a^5$. With the tolerance of $10^{-4}$, it converges in about $200$ and $400$ iterations for $\beta_a=0.99$ and $0.995$. For $\beta_a=0.999$, we report SSP2 only: the carbon grid starts at $862$~GtC instead of $726$~GtC, since the lowest rows, below the 2025 stock and never reached along the optimal path, prevent convergence (at $\beta_a=0.995$, removing them changes the social cost of carbon and the tax by less than $0.03\%$), and we add to the value function, at each iteration, a constant chosen from the bounds on the fixed point implied by the contraction~\parencite{macqueen1966modified,porteus1971bounds}. At $\beta_a=0.999$, the stock above which the planner would reduce it without the constraint falls to about $900$~GtC, just above the 2025 stock: the constraint still binds along the path. Near this threshold the policy functions have a kink, and their interpolation makes the stock drift down by $0.3\%$ by 2100 and raises the 2025 tax by $1.4\%$, to $\$213.4$/tCO$_2$.

\section{Conclusion}\label{s:Conclusion}
We have derived the social planner's value function in closed form in the stationary regime with full depreciation for a two-sector climate-economy model building on~\textcite{golosov2014optimal}, under an additional regulatory mandate that the atmospheric carbon stock be nonincreasing. The key result is a threshold $\Sigma$ on the excess carbon stock above which the carbon-stock cost is $\chi=C \xi$, where $\xi$ is a constant determined entirely by the damage coefficient, the capital share, the carbon decay rate and the discount factor; up to a one-period timing difference, the implied tax recovers that of~\textcite{golosov2014optimal} (Corollary~\ref{cor:golosov-recovery}). An unconstrained benchmark, derived in parallel in Subsection~\ref{subs:Unreg}, shows that the unconstrained carbon stock converges monotonically to the same threshold $\Sigma$ (Remark~\ref{rem:bau-Sigma}): absent the carbon constraint, the planner emits above the replacement level whenever $S<\Sigma$, while the regulated and unconstrained policies coincide above $\Sigma$. The social cost of carbon varies across scenarios and over time (Figure~\ref{fig:carbon-scc}): by 2100, it ranges from $\$143$/tCO$_2$ for SSP1 to $\$263$/tCO$_2$ for SSP3, and it declines after 2070 in SSP1 and SSP5. Raising the annual discount factor from $0.985$ to $0.995$ multiplies the 2025 social cost of carbon by $1.66$ to $1.70$ across SSPs, and by $2.25$ in SSP2 at $\beta_a=0.999$, while the 2025 tax is unchanged for $\beta_a\le0.995$. Extending this framework to stochastic climate damage modeled as a two-state Markov chain, yielding regime-contingent carbon prices in closed form with explicit dependence on transition probabilities and damage persistence, is studied in~\textcite{essaket2026}.

\mathtoolsset{showonlyrefs=false}
\appendix 

\section{Preliminary Results}
\begin{lemma}\label{lem:fixed-pt-lambda-general}
Assume $\rho<0$ and let $c>0$. The following fixed-point equation (in the unknown $\lambda$)
\begin{equation}
\label{eq:fp-lbd-general}
    1-\alpha-\nu +  \nu\frac{1+\left(\frac{\kappab}{\kappag}\right)^{\frac{1}{1-\rho}}\left(\frac{\Abf}{\Agf}\right)^{\frac{\rho}{1-\rho}} \left( \frac{\lambda}{\lambda+ c}\right)^{\frac{1}{1-\rho}} }{ 1 +  \left(\frac{\kappab}{\kappag}\right)^{\frac{1}{1-\rho}} \left(\frac{\Abf}{ \Agf}\right)^{\frac{\rho}{1-\rho}} \left( \frac{\lambda}{\lambda+ c}\right)^{\frac{\rho}{1-\rho}} } =  (1-\ab) \Lf\lambda 
\end{equation}
admits a unique positive solution.
\end{lemma}
\begin{proof}

Rewrite~\eqref{eq:fp-lbd-general} as 
\begin{align*}
      -\nu +\nu\frac{1+\left(\frac{\kappab}{\kappag}\right)^{\frac{1}{1-\rho}}\left(\frac{\Abf}{\Agf}\right)^{\frac{\rho}{1-\rho}} \left( \frac{\lambda}{\lambda+ c}\right)^{\frac{1}{1-\rho}} }{ 1 +  \left(\frac{\kappab}{\kappag}\right)^{\frac{1}{1-\rho}} \left(\frac{\Abf}{ \Agf}\right)^{\frac{\rho}{1-\rho}} \left( \frac{\lambda}{\lambda+ c}\right)^{\frac{\rho}{1-\rho}} } &= (1-\ab) \Lf\lambda -  (1-\alpha ) \\
      &= (1-\ab)\left( \Lf\lambda -  \frac{1-\alpha}{1-\ab}\right).
\end{align*}
Define the auxiliary function \( h: (0,\infty) \to \mathbb{R} \) by:
    \begin{multline*} 
        h(x) := \left(\Lf x-\frac{1-\alpha}{1-\ab}\right)\left(\left(\frac{\kappag}{\kappab}\right)^{\frac{1}{1-\rho}}\left(\frac{\Agf}{\Abf}\right)^{\frac{\rho}{1-\rho}}\left( x+c\right)^{\frac{1}{1-\rho}}+ x^{\frac{1}{1-\rho}}\right)+c x^{\frac{\rho}{1-\rho}}\left(\Lf  x-\frac{1-\alpha-\nu}{1-\ab}\right).
     \end{multline*}  
The function $h$ satisfies the following properties:
\begin{itemize}
    \item $h$ is continuous on $(0, \infty)$;
    \item for any $x\in  (0,\frac{1-\alpha-\nu}{(1-\ab)\Lf}]$, $h\left(x\right) < 0$ and for any $x\in [\frac{1-\alpha}{(1-\ab)\Lf }, \infty)$, $h\left(x\right) > 0$.
\end{itemize}
Therefore, there exists a solution \( x \in \left(\frac{1-\alpha-\nu}{(1-\ab)\Lf}, \frac{1-\alpha}{(1-\ab)\Lf}\right) \) such that \( h(x) = 0 \).

Define
$$
    h_1(x) := 1-\alpha-\nu + \nu\frac{1+\left(\frac{\kappab}{\kappag}\right)^{\frac{1}{1-\rho}}\left(\frac{\Abf}{\Agf}\right)^{\frac{\rho}{1-\rho}}\left( \frac{x}{x+c}\right)^{\frac{1}{1-\rho}}}{1+\left(\frac{\kappab}{\kappag}\right)^{\frac{1}{1-\rho}}\left(\frac{\Abf}{\Agf}\right)^{\frac{\rho}{1-\rho}}\left( \frac{x}{x+c}\right)^{\frac{\rho}{1-\rho}}},
$$
and
$$
    h_2(x) := (1-\ab)\Lf x.
$$
To prove uniqueness in the regime $\rho<0$, set
$$
 R:=\left(\frac{\kappab}{\kappag}\right)^{\frac1{1-\rho}}
     \left(\frac{\Abf}{\Agf}\right)^{\frac\rho{1-\rho}}>0,
 \qquad q:=\frac{-\rho}{1-\rho}\in(0,1),
 \qquad z(x):=\frac{x}{x+c}\in(0,1).
$$
Then $h_1(x)=1-\alpha-\nu+\nu F(z(x))$, where
$$
 F(z):=z+(1-z)w(z),\qquad w(z):=\frac{z^q}{z^q+R}.
$$
For $0<z<1$, direct differentiation gives
$$
 w'(z)=\frac{qRz^{q-1}}{(z^q+R)^2}>0,
 \qquad
 w''(z)=\frac{qRz^{q-2}\bigl[(q-1)R-(q+1)z^q\bigr]}
 {(z^q+R)^3}<0.
$$
Since $0<w(z)<1$, it follows that
$$
 F'(z)=1-w(z)+(1-z)w'(z)>0,
 \qquad F''(z)=-2w'(z)+(1-z)w''(z)<0.
$$
We have $z'(x)=c/(x+c)^2>0$ and $z''(x)=-2c/(x+c)^3<0$.
Consequently,
$$
 h_1''(x)=\nu\left[F''(z(x))z'(x)^2+F'(z(x))z''(x)\right]<0,
 \qquad h_1(0+)=1-\alpha-\nu>0.
$$
The tangent inequality for the concave function $h_1$ yields, for $y>0$,
$h_1(y)\le h_1(x)+h_1'(x)(y-x)$. Letting $y\downarrow0$ gives
$$
 h_1(x)-xh_1'(x)\ge1-\alpha-\nu>0,
 \qquad
 \frac{d}{dx}\left(\frac{h_1(x)}x\right)
 =\frac{xh_1'(x)-h_1(x)}{x^2}<0.
$$
Thus $h_1(x)/x$ is strictly decreasing on $(0,\infty)$, and the equation
$h_1(x)/x=(1-\ab)\Lf$ has at most one solution. Together with the existence already established in
$$
 \left(\frac{1-\alpha-\nu}{(1-\ab)\Lf},
       \frac{1-\alpha}{(1-\ab)\Lf}\right),
$$
this proves uniqueness of the solution to~\eqref{eq:fp-lbd-general} for $\rho<0$.
\end{proof}

\medskip \noindent
We now state and prove existence and uniqueness for the system defining $(\elb,\elg)$.

\begin{lemma}\label{lem:system-lb-lg-general}
Assume $\rho<0$ and let $c>0$. The system
\begin{equation}\label{eq:system-lb-lg-general}
\left\{\begin{aligned}
    &\frac{\nu\bigl(\kappab \Abf^{\rho}x^{\rho-1}
           - \kappag \Agf^{\rho} y^{\rho-1}\bigr)}
          {\kappab \Abf^{\rho} x^\rho+\kappag \Agf^{\rho}y^\rho}
    = (1-\ab)\,c,\\[4pt]
    &\frac{(1-\alpha-\nu)(\kappab\Abf^{\rho}x^\rho
           + \kappag\Agf^{\rho}y^\rho)}
          {\nu \kappag \Agf^{\rho} y^{\rho-1}}
    + x + y = \Lf,
\end{aligned}\right.
\end{equation}
admits a unique solution $(x,y)\in(0,\infty)^2$ with $x,y<\Lf$.
\end{lemma}
\begin{proof}
Let $\lambda$ be defined by
    \begin{equation}\label{eq:cdv-lambda-general}
        \lambda:= \frac{\nu \kappag \Agf^{\rho} y^{\rho-1}}{(1-\ab)(\kappab \Abf^{\rho} x^\rho + \kappag \Agf^{\rho} y^\rho)}.
    \end{equation} 
We can equivalently rewrite~\eqref{eq:system-lb-lg-general} as
    \begin{equation}\label{eq:system-lb-lg-general-bis}
    \left\{\begin{aligned}
            &\frac{\nu \kappab \Abf^{\rho}x^{\rho-1}}{ \kappab \Abf^{\rho} x^\rho+\kappag \Agf^{\rho}y^\rho}
            =(1-\ab)(\lambda+ c)
            \\
            & \frac{(1-\alpha-\nu) (\kappab\Abf^{\rho}x^\rho + \kappag\Agf^{\rho}y^\rho)}{\nu \kappag \Agf^{\rho} y^{\rho-1}}=\Lf-(x+y).
            \\
        \end{aligned}\right.
    \end{equation}
Dividing the first equation of~\eqref{eq:system-lb-lg-general-bis} by~\eqref{eq:cdv-lambda-general}, we obtain
\begin{equation}\label{eq:res-interm-x}
    \frac{(1-\ab) \kappab \Abf^{\rho}x^{\rho-1}}{\kappag \Agf^{\rho}y^{\rho-1}} = \frac{(1-\ab)(\lambda+c)}{\lambda},
\end{equation}
which leads to the following expression for $x$ in terms of $\lambda$ and $y$
\begin{equation*}
    x =  \left( \frac{\lambda}{\lambda+ c}\right)^{\frac{1}{1-\rho}}\left(\frac{\kappab} {\kappag}\right)^{\frac{1}{1-\rho}}\left(\frac{\Abf}{ \Agf}\right)^{\frac{\rho}{1-\rho}} y.
\end{equation*}
Consequently, we have
\begin{align*}
     \kappab \Abf^{\rho} x^\rho + \kappag \Agf^{\rho} y^\rho
   =  \kappag \Agf^{\rho} y^\rho \left( 1 +  \left(\frac{\kappab}{\kappag}\right)^{\frac{1}{1-\rho}} \left(\frac{\Abf}{ \Agf}\right)^{\frac{\rho}{1-\rho}} \left( \frac{\lambda}{\lambda+ c}\right)^{\frac{\rho}{1-\rho}}  \right).
\end{align*}
Substituting this into~\eqref{eq:cdv-lambda-general} yields
\[
    \frac{\nu}{1 +  \left(\frac{\kappab}{\kappag}\right)^{\frac{1}{1-\rho}} \left(\frac{\Abf}{ \Agf}\right)^{\frac{\rho}{1-\rho}} \left( \frac{\lambda}{\lambda+ c}\right)^{\frac{\rho}{1-\rho}} } =(1-\ab)\lambda y,
\]
which yields explicit expressions for $y$ and $x$ in terms of $\lambda$:
\begin{equation}\label{eq:y-fct-lbd-general}
    y = \frac{\nu}{\lambda(1-\ab)\left(1 +  \left(\frac{\kappab}{\kappag}\right)^{\frac{1}{1-\rho}} \left(\frac{\Abf}{ \Agf}\right)^{\frac{\rho}{1-\rho}} \left( \frac{\lambda}{\lambda+ c}\right)^{\frac{\rho}{1-\rho}} \right)},
\end{equation}
and 
\begin{equation}\label{eq:x-fct-lbd-general}
     x =   \frac{\nu\left(\frac{\kappab}{\kappag}\right)^{\frac{1}{1-\rho}}\left(\frac{ \Abf}{ \Agf}\right)^{\frac{\rho}{1-\rho}}\left( \frac{\lambda}{\lambda+ c}\right)^{\frac{1}{1-\rho}}}{\lambda(1-\ab)\left(1 +  \left(\frac{\kappab}{\kappag}\right)^{\frac{1}{1-\rho}} \left(\frac{\Abf}{ \Agf}\right)^{\frac{\rho}{1-\rho}} \left( \frac{\lambda}{\lambda+ c}\right)^{\frac{\rho}{1-\rho}} \right)}.
\end{equation}
We then substitute~\eqref{eq:y-fct-lbd-general} and~\eqref{eq:x-fct-lbd-general} into the second equation of~\eqref{eq:system-lb-lg-general} to obtain
\[
    \frac{(1-\alpha-\nu)}{(1-\ab)\lambda} + \frac{\nu\left(1+\left(\frac{\kappab}{\kappag }\right)^{\frac{1}{1-\rho}} \left(\frac{\Abf}{\Agf}\right)^{\frac{\rho}{1-\rho}} \left( \frac{\lambda}{\lambda+ c}\right)^{\frac{1}{1-\rho}} \right)}{\lambda(1-\ab)\left(1 +  \left(\frac{\kappab}{\kappag}\right)^{\frac{1}{1-\rho}} \left(\frac{\Abf}{ \Agf}\right)^{\frac{\rho}{1-\rho}} \left( \frac{\lambda}{\lambda+ c}\right)^{\frac{\rho}{1-\rho}} \right)}  = \Lf,
\]

\noindent which can be rewritten equivalently as
\[
    (1-\alpha-\nu)+ \nu\frac{1+\left(\frac{\kappab}{\kappag }\right)^{\frac{1}{1-\rho}} \left(\frac{\Abf}{\Agf}\right)^{\frac{\rho}{1-\rho}} \left( \frac{\lambda}{\lambda+ c}\right)^{\frac{1}{1-\rho}} }{1 +  \left(\frac{\kappab}{\kappag}\right)^{\frac{1}{1-\rho}} \left(\frac{\Abf}{ \Agf}\right)^{\frac{\rho}{1-\rho}} \left( \frac{\lambda}{\lambda+ c}\right)^{\frac{\rho}{1-\rho}} }  = (1-\ab)\lambda\Lf.
\]
By Lemma~\ref{lem:fixed-pt-lambda-general}, $\lambda$ is the unique solution to the fixed-point equation~\eqref{eq:fp-lbd-general}. This establishes the existence and uniqueness of the pair $(x,y)$ given by~\eqref{eq:y-fct-lbd-general} and~\eqref{eq:x-fct-lbd-general}.
Since $\lambda>0$, it follows that $x,y>0$, and additionally, we have $x,y< \Lf$.
\end{proof}

In particular, we denote the unique solution to~\eqref{eq:system-lb-lg-general} with $c=\frac{\beta\gammaf\Abf}{(1-\ab)(1-\beta(1-\de))}$ as $(\elb,\elg)$, i.e.,
\begin{equation}\label{eq:system-lb-lg}
\left\{\begin{aligned}
        &\frac{\nu (\kappab \Abf^{\rho}\elb^{\rho-1}- \kappag \Agf^{\rho} \elg^{\rho-1})}{ E^{\rho}}= \frac{\beta\gammaf\Abf}{1-\beta(1-\de)}\\
        & \frac{(1-\alpha-\nu)(\kappab\Abf^{\rho} \elb^{\rho} + \kappag \Agf^{\rho} \elg^{\rho})}{\nu \kappag \Agf^{\rho} \elg^{\rho-1}}+\elb+\elg=\Lf.
    \end{aligned}\right.
\end{equation}

\begin{lemma}\label{lem:fixed-pt-lg}
Assume $\rho<0$ and let $0<S<\frac{\Abf\Lf}{\de}$. Then, the equation \begin{equation}\label{eq:fixed-pt-lg}
    \frac{\nu \kappag \Agf^{\rho} x^{\rho-1}}{\kappab (\de\,S)^{\rho} + \kappag \Agf^{\rho} x^{\rho}} =\frac{1-\alpha-\nu}{\Lf - \frac{\de\,S}{\Abf}-x}
\end{equation}
admits a unique solution $x \in (0, \infty)$, denoted by~$\Lgstar(S)$.
\end{lemma}
\begin{proof}
Fix $0<S<\frac{\Abf\Lf}{\de}$ and define the function $\phi: (0, \infty) \to \eR$ by
        \[
            \phi(x) := \frac{\nu \kappag \Agf^{\rho}}{x^{1-\rho}}\left(\Lf - \frac{\de \, S}{\Abf}\right)  - (1-\alpha) \kappag \Agf^{\rho} x^{\rho} - (1-\alpha-\nu)\kappab(\de \, S)^{\rho}.
        \]
Since the left-hand side of~\eqref{eq:fixed-pt-lg} is positive, any solution lies in $\left(0, \Lf - \frac{\de\,S}{\Abf}\right)$. On this interval,~\eqref{eq:fixed-pt-lg} is equivalent to $\phi(x)=0$.

The function $\phi$ satisfies the following properties:
\begin{itemize}
    \item $\phi$ is continuous on $(0,+\infty)$;
    \item $\phi(x)\isEquivTo{x\to0^+}
    \frac{\nu\kappag\Agf^{\rho}
    \left(\Lf-\frac{\de\,S}{\Abf}\right)}{x^{1-\rho}}$,
    implying $\Lim_{x\to0^+}\phi(x)=+\infty$, since 
    $\Lf-\frac{\de\,S}{\Abf}>0$ and $1-\rho>0$;
    \item $\phi\!\left(\Lf-\frac{\de\,S}{\Abf}\right) 
    = -(1-\alpha-\nu)\kappag\Agf^{\rho}
    \left(\Lf-\frac{\de\,S}{\Abf}\right)^{\!\rho}
    -(1-\alpha-\nu)\kappab(\de\,S)^{\rho} < 0$,
    since both terms are strictly negative.
\end{itemize}
Therefore, by the intermediate value theorem, there exists 
at least one $x_S\in\left(0,\Lf-\frac{\de\,S}{\Abf}\right)$ 
such that $\phi(x_S)=0$.

Next, we address the uniqueness of $x_S$. We compute the derivative:
\[
    \phi^\prime(x) = -\frac{(1-\rho)\nu \kappag \Agf^{\rho}\left(\Lf - \frac{\de \, S}{\Abf}\right)}{x^{2-\rho}} - \rho(1-\alpha)\kappag \Agf^{\rho} x^{\rho-1}.
\]
Since $\rho < 0$, we have
    \begin{align*}
        \phi^\prime(x) \geq 0 
        &\Longleftrightarrow -\frac{(1-\rho)\nu \kappag \Agf^{\rho}\left(\Lf - \frac{\de \, S}{\Abf}\right)}{x^{2-\rho}} - \rho(1-\alpha)\kappag \Agf^{\rho} x^{\rho-1} \geq 0,
        \\
        &\Longleftrightarrow   -\rho(1-\alpha) x \geq (1-\rho)\nu \left(\Lf - \frac{\de \, S}{\Abf}\right),
        \\
        &\Longleftrightarrow x \geq 
        x^*:=\frac{(1-\rho)\nu \left(\Lf - \frac{\de \, S}{\Abf}\right)}{-\rho(1-\alpha)}.
    \end{align*}

A direct computation shows $\phi(x^*) < -(1-\alpha-\nu)\kappab(\de\,S)^{\rho} < 0$. 
For $\rho<0$, $\Lim_{x\to+\infty}\phi(x) = 
-(1-\alpha-\nu)\kappab(\de\,S)^{\rho}<0$. Therefore 
$\phi$ decreases from $+\infty$ to $\phi(x^*)<0$ and 
then increases to $-(1-\alpha-\nu)\kappab(\de\,S)^{\rho}
<0$ at $+\infty$. Hence $\phi$ has a unique zero in 
$(0,+\infty)$, which lies in 
$\left(0,\Lf-\frac{\de\,S}{\Abf}\right)$ and is therefore 
the unique solution of~\eqref{eq:fixed-pt-lg}. We define 
$\Lgstar:(0,\frac{\Abf\Lf}{\de})\to(0,+\infty)$ 
as $\Lgstar(S)=x_S$.
\end{proof}

\begin{lemma}\label{lem:Lg-prime-S-exists}
    The function $\Lgstar(\cdot)$ is continuously differentiable on $(0, \frac{\Abf\Lf}{\de})$ and satisfies 
    \begin{equation}\label{eq:Lg-prime}
        \Lgsp(S) =- \Lgstar(S) \frac{\frac{\de \nu \kappag \Agf^\rho \Lgstar(S)^{\rho-1}}{\Abf}   +\rho (1-\alpha-\nu) \kappab \de^\rho S^{\rho-1}}{(1-\alpha)\kappag \Agf^\rho \Lgstar(S)^{\rho}+(1-\rho)(1-\alpha-\nu) \kappab (\de\,S)^{\rho}}.
    \end{equation}
    In particular, 
    \begin{equation*}
            {{\Lgstar}^{\prime}}(\Sigma) =-\elg \frac{\frac{\de \nu \kappag \Agf^\rho \elg^{\rho-1}}{\Abf}   +\rho\kappab(1-\alpha-\nu) \de^\rho {\Sigma}^{\rho-1}}{(1-\alpha)\kappag \Agf^\rho \elg^{\rho}+(1-\rho)(1-\alpha-\nu) \kappab (\de \,\Sigma)^{\rho}}.
    \end{equation*}
\end{lemma}
\begin{proof}

Define $\eF:\left(0, \frac{\Abf\Lf}{\de} \right)\times \bRpluss  \rightarrow \eR$ by
\begin{equation}\label{eq:def-eF}
    \eF(u,v) = \nu \kappag \Agf^{\rho} v^{\rho-1}\left(\Lf - \frac{\de u}{\Abf}\right)-\kappag \Agf^{\rho}(1-\alpha)v^{\rho}-\kappab(1-\alpha-\nu)(\de u)^{\rho}. 
\end{equation}
By Lemma~\ref{lem:fixed-pt-lg}, for each $u=S\in\left(0, \frac{\Abf\Lf}{\de}\right)$, there exists a unique $v=\Lgstar(S)>0$ such that $\eF(u,v)= 0$.
Differentiating $\eF$ with respect to $v$ yields
\begin{equation}\label{eq:dF-v}
    \partial_v \eF(S, \Lgstar(S)) =  \nu \kappag \Agf^{\rho}(\rho-1)\Lgstar(S)^{\rho-2} \left(\Lf - \frac{\de\,S}{\Abf}\right)  -  \kappag \Agf^{\rho}\rho(1-\alpha)\Lgstar(S)^{\rho-1}.
\end{equation}
Using the defining relation~\eqref{eq:fixed-pt-lg} for $\Lgstar(u)$, we obtain
\[
    \nu \kappag \Agf^{\rho} \Lgstar(S)^{\rho} \left( \Lf - \frac{\de \, S}{\Abf}\right) = (1-\alpha-\nu)\Lgstar(S) \kappab (\de \, S)^{\rho} + (1-\alpha) \kappag \Agf^{\rho} \Lgstar(S)^{\rho+1}.
\]
We deduce that
\begin{equation*}
    \partial_v \eF(S, \Lgstar(S)) =  -\frac{(1-\rho)(1-\alpha-\nu) \kappab (\de \, S)^{\rho}+(1-\alpha)\kappag \Agf^{\rho}\Lgstar(S)^{\rho}}{\Lgstar(S)} < 0.  
\end{equation*}
Hence, by the implicit function theorem (see, e.g., Theorem 1.3.1 of~\textcite{krantz2002implicit}), $\Lgstar$ is continuously differentiable, and satisfies for any $0<S<\frac{\Abf\Lf}{\de}$,
\[
    \Lgsp(S) 
        =- \frac{\partial_u \eF(S,\Lgstar(S))}{\partial_v \eF(S,\Lgstar(S))}.
\]
It remains to compute $\partial_u \eF$. Differentiating with respect to $u$ yields
\begin{equation*}
    \partial_u \eF(u,v) = -\frac{\de \nu \kappag \Agf^{\rho}}{\Abf\,v^{1-\rho}} - \rho\kappab(1-\alpha-\nu)\de^{\rho}u^{\rho-1}.
\end{equation*}
Substituting $v = \Lgstar(u)$ yields the desired expression~\eqref{eq:Lg-prime}.
\end{proof}

\begin{lemma}\label{lem:limits-Lg-S}
    Assume $\rho<0$. Then $\lim\limits_{S \to 0+}\Lgstar(S) = 0$.
    Moreover,
    \begin{equation}\label{eq:approx-Lg-S-0}
        \Lgstar(S) \mathop{\sim}\limits_{S \to 0+} \left( \frac{\kappag \Agf^{\rho} \nu \Lf}{(1 - \alpha - \nu)\kappab\,\de^\rho}\right)^{\frac{1}{1-\rho}}S^{\frac{\rho}{\rho-1}}.
    \end{equation}
    In particular, there exists $\varepsilon_0\in(0,\Abf\Lf/\de)$, depending only on the model primitives, such that
    \begin{equation}\label{eq:lower-g-small-S}
        \Lgstar(S)\geq \frac{1}{2}
        \left(\frac{\nu\kappag\Agf^{\rho}\Lf}
        {(1-\alpha-\nu)\kappab\de^{\rho}}\right)^{\frac{1}{1-\rho}}
        S^{\frac{\rho}{\rho-1}},
        \qquad 0<S\leq\varepsilon_0.
    \end{equation}

\end{lemma}
\begin{proof}

Recall that, for each $S>0$, $\Lgstar(S)$ is the unique positive solution $x$ of the fixed-point equation~\eqref{eq:fixed-pt-lg}, which we rewrite as
\begin{equation}\label{eq:fixed-pt-lg-rep} 
    \frac{\nu \kappag \Agf^{\rho}}{x^{1-\rho}}\left(\Lf - \frac{\de\,S}{\Abf}\right)  - (1-\alpha) \kappag \Agf^{\rho} x^{\rho} - (1-\alpha-\nu)\kappab(\de\,S)^{\rho} = 0. 
\end{equation}

\noindent For any $\epsilon>0$, choose $M>0$ large enough so that $\eF(S,M)<0$ for all $0<S\le\epsilon$; since $\lim_{x\downarrow 0}\eF(S,x)=+\infty$, the unique root satisfies $\Lgstar(S)<M$ on $(0,\epsilon]$. Any sequence $S_n\downarrow 0$ thus has a convergent subsequence $\Lgstar(S_n)\to\ell\ge0$. If $\ell>0$, then in~\eqref{eq:fixed-pt-lg-rep} the last term diverges to $-\infty$ as $S\downarrow0$ (since $\rho<0$) while the first two terms remain bounded along the subsequence, a contradiction. Hence $\ell=0$.

We rewrite the fixed-point equation~\eqref{eq:fixed-pt-lg} as
\begin{equation}\label{eq:fixed-pt-lg-bis}
    \kappag \Agf^{\rho} \left[ \frac{\nu}{x^{1 - \rho}} \left(\Lf - \frac{\de\,S}{\Abf}\right) - (1 - \alpha)x^{\rho} \right] = (1 - \alpha - \nu)\kappab(\de\,S)^{\rho}.
\end{equation}
In particular, 
\[
    \frac{1}{\Lgstar(S)^{1 - \rho}} \to +\infty, \quad \Lgstar(S)^{\rho} \to +\infty.
\]
Since $\rho<0<1-\rho$, the first term on the left-hand side of~\eqref{eq:fixed-pt-lg-bis} dominates. Thus, as $S\to0+$, we have
\[
  \frac{\nu \kappag \Agf^{\rho}  \Lf}{\Lgstar(S)^{1 - \rho}} \sim  (1 - \alpha - \nu)\kappab(\de\,S)^{\rho},
\]
which yields
\[
    \Lgstar(S)\sim \left(\frac{ \nu \kappag \Agf^{\rho} \Lf }{(1-\alpha-\nu)\kappab\de^\rho}\right)^{\frac{1}{1-\rho}}S^{\frac{\rho}{\rho-1}}.
\]
By the asymptotic equivalence~\eqref{eq:approx-Lg-S-0}, there exists $\varepsilon_0\in(0,\Abf\Lf/\de)$, depending only on the model primitives, such that~\eqref{eq:lower-g-small-S} holds for all $S\in(0,\varepsilon_0]$. With $\varepsilon:=\min\{\varepsilon_0,\Sigma/2\}$ as in Remark~\ref{rem:constants-order}, it follows that, for all $S\in(0,\varepsilon]$,
\[
    \Lgstar(S)\geq \frac{1}{2}
    \left(\frac{\nu\kappag\Agf^{\rho}\Lf}{(1-\alpha-\nu)\kappab\de^{\rho}}
    \right)^{\frac{1}{1-\rho}}S^{\frac{\rho}{\rho-1}}
    \geq \theta\,S^{\frac{\rho}{\rho-1}},
\]
where the last inequality follows from Assumption~\ref{assum:stationary-regime}(ii). On $[\varepsilon,\Sigma]$, the continuity and positivity of $\Lgstar$ yield
\begin{equation}\label{eq:def-mg}
    \Lgstar(S) \geq \mg :=\ \min_{S\in[\varepsilon,\Sigma]}\Lgstar(S)\ >\ 0.
    \qedhere
\end{equation}
\end{proof}

\begin{lemma}\label{lem:continuity-Li}
    The functions $(L_i(S))_{i\in\{o,b,g\}}$, defined in Table~\ref{tab:optimal-controls}, are continuous on $(0,\infty)$.
\end{lemma}
\begin{proof}

For $S=\Sigma$, by Lemma~\ref{lem:fixed-pt-lg}, Eqn.~\eqref{eq:fixed-pt-lg} admits a unique solution $\Lgstar(\Sigma)$ satisfying
\[
    \frac{\nu \kappag \Agf^{\rho} \Lgstar(\Sigma)^{\rho-1}}{\kappab (\de \Sigma)^{\rho} + \kappag \Agf^{\rho} \Lgstar(\Sigma)^{\rho}} =\frac{1-\alpha-\nu}{\Lf - \frac{\de \Sigma}{\Abf}- \Lgstar(\Sigma)}.
\]
From~\eqref{eq:system-lb-lg} and the identity $\de\Sigma=\Abf\,\elb$, we obtain
\[
    \frac{(1-\alpha-\nu)E(\Sigma)^{\rho}}{\nu \kappag \Agf^{\rho} \elg^{\rho-1}}=\Lf-\frac{\de\Sigma}{\Abf}-\elg.
\]
Hence $\Lgstar(S)$ extends continuously to $\Sigma$, with $\Lgstar(\Sigma)=\elg$. Thus $\Lgf(S)$ is continuous on $(0, \infty)$.
Similarly, $\Lbf(S)$ is continuous on $(0,\infty)$. Indeed, 
\[
    \lim_{\substack{S\to \Sigma\\S<\Sigma}}\Lbf(S)=\lim_{\substack{S\to \Sigma\\S<\Sigma}}\frac{\de\,S}{\Abf}=\frac{\de\Sigma}{\Abf}=\elb.
\]
Consequently, $\Lof(S)=\Lf-(\Lbf(S)+\Lgf(S))$ is continuous at $\Sigma$ as well. Evaluating the expression for $\lambda$ at $S=\Sigma$ then gives
\[
    \lambda(\Sigma) = \frac{1-\alpha-\nu}{(1-\ab)(\Lf - \frac{\de \Sigma}{\Abf}- \elg)}. \qedhere
\]
\end{proof}
 
\begin{lemma}\label{lem:Lo-bounded}
There exists $m_o > 0$ such that $L_o(S) \geq m_o$ for all $S > 0$.
\end{lemma}
\begin{proof}

If $S\geq\Sigma$, then the function $\Lof(S)$ is constant and the result follows immediately.\\
If $0<S<\Sigma$, then by the continuity of $\Lof(S)$ established in Lemma~\ref{lem:continuity-Li}, we have $\lim\limits_{\substack{S\to \Sigma\\S<\Sigma}} \Lof(S) = \Lof(\Sigma)= \Lf -\elb -\elg$, and
\[
    \lim_{S \to 0+} \Lof(S) = 
        \begin{cases}
            \displaystyle \frac{(1 - \alpha - \nu)\Lf}{1 - \alpha} > 0 & \text{if } \rho > 0, \\
            \Lf > 0 & \text{if } \rho < 0.
        \end{cases}
\]
Since $\Lof$ is continuous and positive on $(0,\Sigma]$, with a positive limit as $S \to 0+$ and the constant positive value $\Lf-\elb-\elg$ on $[\Sigma,\infty)$, it follows that
\begin{equation}\label{eq:def-mo}
    \mo := \inf_{S>0} \Lof(S) > 0,
\end{equation}
so that $\ln(\Lof(S)) \geq \ln(\mo)$ for any $S>0$.
\end{proof}

\begin{lemma}\label{lem:fp-decreasing}
    $\fp$ is nonincreasing on $(0, \infty)$.
\end{lemma}
\begin{proof}

We have
\begin{equation}\label{eq:f-seconde}
    \fs(S) = \frac{(1-\alpha-\nu)\left(\frac{\Los(S)}{\Lof(S)}
    -\left(\frac{{\Lop}(S)}{\Lof(S)}\right)^2\right)
    +\nu\left(\frac{\Es(S)}{E(S)}-\left(\frac{{\Ep}(S)}{E(S)}\right)^2
    \right)}{(1-\ab)(1-\beta)}.
\end{equation}
We first consider \(0<S<\Sigma\). On this interval,
\[
    \Lbf(S)=\frac{\de S}{\Abf},
    \qquad
    \Lgf(S)=\Lgstar(S),
    \qquad
    \Los(S)=-\Lgss(S).
\]
Expanding
\[
    \nu\left(\frac{\Es(S)}{E(S)}-\left(\frac{\Ep(S)}{E(S)}\right)^2\right)
    =
    \nu\frac{d^2}{dS^2}\ln( E(S))
\]
by the chain rule gives
\begin{align*}
    (1-\ab)(1-\beta)\fs(S)
    &=
    -\frac{(1-\alpha-\nu)\Lgss(S)}{\Lof(S)}
    -\frac{(1-\alpha-\nu){\Lop(S)}^2}{\Lof(S)^2}
    +\frac{\nu\Es(S)}{E(S)}
    -\nu\left(\frac{\Ep(S)}{E(S)}\right)^2
    \\
    &=
    -\frac{\nu \kappag \Agf^{\rho} \Lgstar(S)^{\rho}}{E(S)^{\rho}}
    \frac{\Lgss(S)}{\Lgstar(S)}
    -\frac{(1-\alpha-\nu){\Lop(S)}^2}{\Lof(S)^2}
    -\frac{\nu(1-\rho)\kappab\Abf^\rho \Lbf(S)^\rho}{E(S)^{\rho}}
    \left(\frac{{\Lbp(S)}}{\Lbf(S)}\right)^2
    \\
    &\quad
    -\frac{\nu(1-\rho)\kappag \Agf^\rho{\Lgstar(S)}^{\rho}}{E(S)^{\rho}}
    \left(\frac{{\Lgsp(S)}}{\Lgstar(S)}\right)^2
    +\frac{\nu\kappag \Agf^\rho{\Lgstar(S)}^{\rho}}{E(S)^{\rho}}
    \frac{\Lgss(S)}{\Lgstar(S)}
    -\nu\rho\left(\frac{\Ep(S)}{E(S)}\right)^2.
\end{align*}
Here we used the first-order condition defining \(\Lgstar(S)\),
\[
    \frac{1-\alpha-\nu}{\Lof(S)}
    =
    \nu\frac{\kappag\Agf^\rho\Lgstar(S)^{\rho-1}}{E(S)^\rho},
\]
so that the two terms involving \(\Lgss(S)\), coming respectively from
\(\Los(S)/\Lof(S)\) and \(\Es(S)/E(S)\), cancel. Hence
\begin{align*}
    (1-\ab)(1-\beta)\fs(S)
    &=
    -\frac{(1-\alpha-\nu){\Lop(S)}^2}{\Lof(S)^2}
    -\frac{\nu(1-\rho)}{E(S)^{\rho}}
    \Big[
        \kappab\Abf^\rho \Lbf(S)^\rho
        \left(\frac{{\Lbp(S)}}{\Lbf(S)}\right)^2
       \\
       &+
        \kappag \Agf^\rho{\Lgstar(S)}^{\rho}
        \left(\frac{{\Lgsp(S)}}{\Lgstar(S)}\right)^2
    \Big]
    -\nu\rho\left(\frac{\Ep(S)}{E(S)}\right)^2.
\end{align*}
Moreover,
\[
    \frac{\Ep(S)}{E(S)}
    =
    \frac{\kappab\Abf^\rho \Lbf(S)^\rho}{E(S)^\rho}
    \frac{\Lbp(S)}{\Lbf(S)}
    +
    \frac{\kappag\Agf^\rho \Lgstar(S)^\rho}{E(S)^\rho}
    \frac{\Lgsp(S)}{\Lgstar(S)},
\]
and the elementary weighted-variance identity gives
\begin{align*}
&\frac{1}{E(S)^\rho}
    \left[
        \kappab\Abf^\rho \Lbf(S)^\rho
        \left(\frac{{\Lbp(S)}}{\Lbf(S)}\right)^2
        +
        \kappag \Agf^\rho{\Lgstar(S)}^{\rho}
        \left(\frac{{\Lgsp(S)}}{\Lgstar(S)}\right)^2
    \right]
\\
&\qquad =
    \left(\frac{\Ep(S)}{E(S)}\right)^2
    +
    \frac{
        \kappab\Abf^\rho \Lbf(S)^\rho
        \kappag\Agf^\rho \Lgstar(S)^\rho
    }{E(S)^{2\rho}}
    \left(
        \frac{\Lbp(S)}{\Lbf(S)}
        -
        \frac{\Lgsp(S)}{\Lgstar(S)}
    \right)^2.
\end{align*}
Therefore,
\begin{align*}
    (1-\ab)(1-\beta)\fs(S)
    &=
    -\frac{(1-\alpha-\nu){\Lop(S)}^2}{\Lof(S)^2}
    -\nu\left(\frac{\Ep(S)}{E(S)}\right)^2
    \\
    &\quad
    -\nu(1-\rho)
    \frac{
        \kappab\Abf^\rho \Lbf(S)^\rho
        \kappag\Agf^\rho \Lgstar(S)^\rho
    }{E(S)^{2\rho}}
    \left(
        \frac{\Lbp(S)}{\Lbf(S)}
        -
        \frac{\Lgsp(S)}{\Lgstar(S)}
    \right)^2.
\end{align*}
Since \(\rho<0\), we have \(1-\rho>0\). All terms on the right-hand side are
non-positive. Hence
\[
    \fs(S)\leq0,
    \qquad 0<S<\Sigma.
\]

For \(S>\Sigma\), the functions \(\Lbf,\Lgf,\Lof\) are constant, so \(\f\) is affine
in \(S\) and \(\fs(S)=0\). Together with the continuity of \(\fp\) at \(\Sigma\) (Lemma~\ref{lem:f-is-diff-Sigma} below), this proves that \(\fp\) is nonincreasing on \((0,\infty)\).
\end{proof}

\begin{lemma}\label{lem:f-is-diff-Sigma}
The function $\f$ defined by~\eqref{eq:f} is $\mathcal{C}^1$ and we have
    \begin{equation}\label{eq:fp-Sigma}
        \fp(\Sigma) = -\frac{\gammaf}{(1-\beta(1-\de))(1-\ab)}.
    \end{equation}
\end{lemma}

\begin{proof}

By Lemma~\ref{lem:continuity-Li}, the function $\f$ is continuous on $(0, \infty)$.\\
First, $\f$ is right-differentiable at $\Sigma$, and its right-hand derivative is 
\[
    u^{\prime}_{\mathrm{c},+}(\Sigma) = \frac{- \gammaf}{{(1-\ab)(1-\beta(1-\de))}}.
\]
We now compute the left-hand derivative of $\f$ at $\Sigma$: 
        \begin{equation*}
        \begin{aligned}
            (1-\ab)(1-\beta) u^{\prime}_{\mathrm{c},-}(\Sigma) &= (1-\ab)(1-\beta) \lim_{S\to\Sigma-} \frac{\f(S)-\f(\Sigma)}{S-\Sigma}
            \\
            &= \lim_{S\to\Sigma-} \frac{ (1-\alpha-\nu)(\ln(\Lof(S))-\ln(\Lof(\Sigma)))+\nu (\ln(E(S))-\ln(E(\Sigma)))}{S-\Sigma}-\gammaf.
        \end{aligned}
        \end{equation*}
        Thus
        \begin{multline}\label{eq:fprime-d-Sigma}
             (1-\ab)(1-\beta) u^{\prime}_{\mathrm{c},-}(\Sigma)  = -\gammaf  + (1-\alpha-\nu) \lim_{S\to\Sigma-} \frac{ \ln(\Lof(S))-\ln(\Lof(\Sigma))}{S-\Sigma}
             \\+ \nu \lim_{S\to\Sigma-} \frac{ \ln(E(S))-\ln(E(\Sigma))}{S-\Sigma}.
        \end{multline}
        Since $\Lof(S)=\Lf-\Lbf(S)-\Lgf(S)$, we observe:
        \[
            {\Lop}_{+}(\Sigma)=0, \qquad {\Lop}_{-}(\Sigma) = \lim_{S\to\Sigma-} \frac{\Lof(S)-\Lof(\Sigma)}{S-\Sigma}=-\frac{d}{\Abf}-{\Lgp}_{-}(\Sigma),
        \]
        where:
        \begin{itemize}
            \item For $S\geq\Sigma$, the functions $\Lbf(S)$ and $\Lgf(S)$ are constant, hence ${\Lbp}_+(\Sigma)={\Lgp}_+(\Sigma)=0$;
            \item Since for $S<\Sigma$ we have $\Lbf(S) = \frac{\de S}{\Abf}$, it follows that
            \begin{equation*}
                {\Lbp}_{-}(\Sigma)=\lim_{S\to\Sigma-} \frac{\Lbf(S)-\Lbf(\Sigma)}{S-\Sigma}=\lim_{S\to\Sigma-} \frac{\de(S-\Sigma)}{\Abf(S-\Sigma)}=\frac{\de}{\Abf}.
            \end{equation*}
            Moreover, by Lemma~\ref{lem:Lg-prime-S-exists},
            \[
                {\Lgp}_{-}(\Sigma) = \Lgstar^\prime(\Sigma).
            \]
        \end{itemize}        
        Thus
        \begin{equation*}
        \left\{\begin{aligned}
            \frac{{\Lop}_{-}(\Sigma)}{\Lof(\Sigma)} &= \frac{-\frac{\de}{\Abf} - \Lgstar^\prime(\Sigma)}{\Lf-\elb-\elg}=\frac{-\de -\Abf \Lgstar^\prime(\Sigma)}{\Abf(\Lf-\elb-\elg)}
            \\
            \frac{{E^\prime_{-}}(\Sigma)}{E(\Sigma)}
            &= \frac{\kappab \de \Abf^{\rho-1} \elb^{\rho-1} + \kappag \Agf^\rho \Lgstar^\prime(\Sigma)\elg^{\rho-1}}{E(\Sigma)^{\rho}}.
        \end{aligned}\right.
        \end{equation*}
        Recalling that $(\elb,\elg)$ satisfies the system~\eqref{eq:system-lb-lg}, we have
        \begin{equation}
        \label{eq:lb-lg-Sigma}
        \left\{\begin{aligned}
                &\frac{\nu \kappab \Abf^{\rho-1}\elb^{\rho-1}}{E(\Sigma)^{\rho}}= \frac{\beta 
                \gammaf}{1-\beta(1-\de)} +\frac{ \nu \kappag \Agf^{\rho} \elg^{\rho-1}}{\Abf E(\Sigma)^{\rho}}\\
                & \frac{(1-\alpha-\nu)E(\Sigma)^{\rho}}{\nu \kappag \Agf^{\rho} \elg^{\rho-1}}=\Lf-\elb-\elg\\
                & E(\Sigma)^{\rho} = \kappab\Abf^{\rho} \elb^{\rho} + \kappag \Agf^{\rho} \elg^{\rho}.
            \end{aligned}\right.
        \end{equation}
        Hence
        \begin{equation*}
        \left\{\begin{aligned}
            & \frac{(1-\alpha-\nu){\Lop}_{-}(\Sigma)}{\Lof(\Sigma)} =-\frac{\nu \kappag \Agf^{\rho} \elg^{\rho-1}(\frac{\de}{\Abf} + {\Lgp}_{-}(\Sigma))}{E(\Sigma)^{\rho}}
            \\
            &\frac{\nu {E^\prime}_{-}(\Sigma)}{E(\Sigma)} =\frac{\beta \de \gammaf}{1-\beta(1-\de)}+\frac{ \nu \kappag \Agf^{\rho} \elg^{\rho-1}(\frac{\de}{\Abf}+{\Lgp}_{-}(\Sigma))}{E(\Sigma)^{\rho}}.
        \end{aligned}\right.
        \end{equation*}
        Substituting these expressions into~\eqref{eq:fprime-d-Sigma} yields
        \begin{multline*}
            (1-\ab)(1-\beta) u^{\prime}_{\mathrm{c},-}(\Sigma) = -\gammaf  -\frac{\nu \kappag \Agf^{\rho} \elg^{\rho-1}(\frac{\de}{\Abf} + \Lgstar^\prime(\Sigma))}{E(\Sigma)^{\rho}} + \frac{\beta\de \gammaf}{1-\beta(1-\de)}+\frac{ \nu \kappag \Agf^{\rho} \elg^{\rho-1}(\frac{\de}{\Abf}+\Lgstar^\prime(\Sigma))}{E(\Sigma)^{\rho}}
            \\
            =-\frac{(1-\beta)\gammaf}{1-\beta(1-\de)}.
        \end{multline*}
        Thus we conclude that
        \[
            u^{\prime}_{\mathrm{c},-}(\Sigma) = -\frac{\gammaf}{(1-\beta(1-\de))(1-\ab)} =u^{\prime}_{\mathrm{c},+}(\Sigma),
        \]
        so $\f$ is continuously differentiable at $\Sigma$.
\end{proof}

\begin{lemma}\label{lem:Lo-decreasing}
    If $\rho < 0$, then $\Lof(S)$ is decreasing on $(0,\Sigma]$.
    More generally, the function 
    \(
        S \longmapsto -\frac{\de}{\Abf} - \Lgsp(S)
    \)
    is negative for all $0 < S < \frac{\Abf \Lf}{\de}$.
\end{lemma}
\begin{proof}

Suppose that $\rho < 0$. For any $0<S\leq\Sigma$, we have 
\[
    \Lop(S)= -\frac{\de}{\Abf} - \Lgsp(S).
\]
Substituting the expression for $\Lgsp(S)$ from~\eqref{eq:Lg-prime}, we obtain
\begin{align}
    \Lop(S)
    &= -\frac{\de}{\Abf} + \Lgstar(S) \frac{\frac{\de \nu \kappag \Agf^\rho \Lgstar(S)^{\rho-1}}{\Abf}   +\rho (1-\alpha-\nu) \kappab \de^\rho S^{\rho-1}}{(1-\alpha)\kappag \Agf^\rho \Lgstar(S)^{\rho}+(1-\rho)(1-\alpha-\nu) \kappab (\de\,S)^{\rho}} \nonumber
    \\
    &= -\frac{\de}{\Abf} \left(1 -\frac{ \nu \kappag \Agf^\rho \Lgstar(S)^{\rho}   +\rho (1-\alpha-\nu) \kappab \Abf (\de\,S)^{\rho-1}\Lgstar(S)}{(1-\alpha)\kappag \Agf^\rho \Lgstar(S)^{\rho}+(1-\rho)(1-\alpha-\nu) \kappab (\de\,S)^{\rho}}\right)
    \nonumber
    \\
    &= -\frac{\de}{\Abf} 
    \frac{ (1-\alpha-\nu)\kappag \Agf^\rho \Lgstar(S)^{\rho}+(1-\alpha-\nu) \kappab (\de\,S)^{\rho-1}\left( (1-\rho)\de\,S-\rho\Abf\Lgstar(S) \right)}{(1-\alpha)\kappag \Agf^\rho \Lgstar(S)^{\rho}+(1-\rho)(1-\alpha-\nu) \kappab (\de\,S)^{\rho}}
    \label{eq:Lo-prime}.
\end{align}
Since $\rho < 0$, both the numerator and denominator in~\eqref{eq:Lo-prime} are positive, hence $\Lop(S) < 0$ for all $0 < S \leq \Sigma$. This shows that $\Lof(\cdot)$ is decreasing on $\left(0, \Sigma\right]$.

Since $\Lgstar(S)$ is well defined on the whole interval 
$(0,\frac{\Abf \Lf}{\de})$, the previous argument applies verbatim. 
In particular, when $\rho < 0$, the numerator and denominator in~\eqref{eq:Lo-prime} remain positive, so that $-\frac{\de}{\Abf}-\Lgsp(S) < 0$ for all $0<S<\frac{\Abf \Lf}{\de}$.
\end{proof}

\begin{lemma}\label{lem:intermediate-result}
    For any $0<S\leq\Sigma$, we have
    \[
        \frac{1}{S}-\frac{\Lgsp(S)}{\Lgstar(S)}>0.
    \]
\end{lemma}
\begin{proof}

By definition, we have
\begin{align*}
        \frac{1}{S} &-\frac{\Lgsp(S)}{\Lgstar(S)} = \frac{1}{S}  +  \frac{\frac{\de \nu \kappag \Agf^\rho \Lgstar(S)^{\rho-1}}{\Abf}   +\rho (1-\alpha-\nu) \kappab \de^\rho S^{\rho-1}}{(1-\alpha)\kappag \Agf^\rho \Lgstar(S)^{\rho}+(1-\rho)(1-\alpha-\nu) \kappab (\de\,S)^{\rho}}
         \\
         &= \frac{ \kappag \Agf^\rho \Lgstar(S)^{\rho-1} \left((1-\alpha)\Abf\Lgstar(S) + \nu \de\,S \right) +(1-\alpha-\nu) \kappab \Abf (\de\,S)^{\rho}}{\Abf S\left((1-\alpha)\kappag \Agf^\rho \Lgstar(S)^{\rho}+(1-\rho)(1-\alpha-\nu) \kappab (\de\,S)^{\rho} \right)}.
\end{align*}
Both the numerator and the denominator are positive, so the expression is positive. This completes the proof.
\end{proof}

\section{Proofs for Section~\ref{s:Stationary} (continued)}\label{app:solving-SP}
\begin{lemma}\label{lem:lnK-bounded-above}
    The sequence $\ln(K_{u})$ is bounded above uniformly over time steps $u\geq0$ and admissible controls.
\end{lemma}
\begin{proof}

Since $K_{u+1} = \tY_u - C_u \leq \tY_u$ recalling~\eqref{eq:dynamics-SP}, one has $\ln(K_{u+1}) \leq \ln(\tY_u)$. Using $e^{-\gammaf S_u}\leq1$, $0<L_{i,u}\leq \Lf$ and $E_u \leq \Lf(\kappab\Abf^\rho+\kappag\Agf^\rho)^{1/\rho}$, this gives $\ln(K_{u+1}) \leq M + \alpha\ln(K_u)$, with $M:=\ln(\Aof)+\ln\!\bigl(\Lf^{1-\alpha}
(\kappab\Abf^\rho+\kappag\Agf^\rho)^{\nu/\rho}\bigr)$. By induction, for every $u\geq0$,
\begin{equation}\label{eq:lnK-upper-resolved}
    \ln(K_u)\leq \alpha^u \ln(K_0)+(1-\alpha^u)\frac{M}{1-\alpha}
    \leq \overline{x}:=\max\left\{\ln(K_0),\frac{M}{1-\alpha}\right\},
\end{equation}
since the middle term is a convex combination of $\ln(K_0)$ and $\frac{M}{1-\alpha}$.
\end{proof}

\begin{lemma}\label{lem:lim-sum-inf-exists}
   For any $K_0>0$, $S_0>0$, and any admissible path $\{(K_u, S_u)\}_{u\ge1}\in 
   \Pi((K_0, S_0))$, the limit \(\lim\limits_{n\to\infty} 
   \sum_{u=0}^{n}\beta^u\ln(C_u)\) exists in $\overline{\eR}$.
\end{lemma}
\begin{proof}
Fix $K_0>0$, $S_0>0$, and let $\{(K_{u+1}, S_{u+1})\}_{u\ge0}\in 
\Pi((K_0, S_0))$. By~\textcite[p.~69]{stokey1989vrecursive}, a sufficient condition 
for the limit $\lim_{n\to\infty}\sum_{u=0}^{n}\beta^u\ln(C_u)$ to exist in 
$\overline{\eR}$ is that
\[
    \lim_{n\to\infty} \sum_{u=0}^{n}\beta^u\max\{0,\ln(C_u)\} < +\infty.
\]
Since $C_u \leq \tY_u$, we have $\ln(C_u) \leq \ln(\tY_u)$. Using 
$0 < L_{i,u} \leq \Lf$ and $E_u \leq \Lf(\kappab\Abf^\rho+\kappag\Agf^\rho)^{1/\rho}$, 
one has
\[
    \ln(\tY_u) \leq \eM + \alpha \ln(K_u),
\]
with $\eM := \ln(\Aof)+\ln\!\bigl(\Lf^{1-\alpha}
(\kappab\Abf^\rho+\kappag\Agf^\rho)^{\nu/\rho}\bigr)$. Hence, by~\eqref{eq:lnK-upper-resolved}, for any $u\geq0$,
\[
    \max\{0,\ln(C_u)\} \leq \overline{C}:=\max\left\{0,\eM+\alpha\,\overline{x}\right\}<+\infty.
\]
Therefore,
\[
    \sum_{u=0}^{n}\beta^u\max\{0,\ln(C_u)\} \leq \overline{C}\sum_{u=0}^{n}\beta^u 
    \leq \frac{\overline{C}}{1-\beta} < +\infty,
\]
which yields the desired result.
\end{proof}

\begin{lemma}\label{lem:S-bounds}
For any attainable sequence $(S_u)_{u\ge0}$,
\begin{equation}\label{eq:bound-S-u}
   (1-\de)^{u+1}S_0 \;\leq\; S_{u+1} \;\leq\; (1-\de)^{u+1}S_0+\frac{\Abf \Lf}{\de}, \quad u\ge0.
\end{equation}
\end{lemma}
\begin{proof}
Since $0<L_{b,u}<\Lf$ by~\eqref{eq:constraints-SP},~\eqref{eq:dynamics-SP} implies that $S_{u+1}\geq(1-\de)S_u$; iterating this inequality gives the lower bound. For the upper bound, $S_{u+1}\leq(1-\de)S_u+\Abf\Lf$; summing the resulting geometric series yields $S_{u+1}\leq(1-\de)^{u+1}S_0+\Abf\Lf\sum_{j=0}^{u}(1-\de)^j
\leq(1-\de)^{u+1}S_0+\frac{\Abf\Lf}{\de}$.
\end{proof}

\begin{lemma}\label{lem:lim-tE-0}
Assume $\rho<0$. Along any attainable sequence $(S_u)_{u\ge0}$,
\[
    \lim_{u \to \infty} \beta^u \ln(E(S_u)) = 0.
\]
\end{lemma}

\begin{proof}
Let $(S_u)_{u\ge0}$ be an attainable sequence.
Throughout this proof, $E(S_u)$ denotes the energy composite~\eqref{eq:Ef} obtained by evaluating the candidate labor allocation functions at $S_u$. The sequence $(S_u)$ may be generated by any admissible policy; its actual energy input $E_u$ need not equal $E(S_u)$.
\par\medskip

\noindent \emph{Step 1. Upper bound} \\

It follows from~\eqref{eq:Ef} and the fact that $0<\Lbf(S_u), \Lgf(S_u) \leq \Lf$ that
\begin{equation}\label{eq:E-upper}
    E(S_u) \leq (\kappab\Abf^\rho+\kappag \Agf^\rho)^{\frac{1}{\rho}} \Lf.
\end{equation}

Therefore, 
\begin{equation}\label{eq:limsup:ESu}
\limsup_{u \rightarrow \infty} \beta^u \ln(E(S_u)) \leq 0. 
\end{equation}

\noindent \emph{Step 2. Lower bound}\\
Set $p:=\frac{\rho}{\rho-1}.
$ Since $\rho<0$, we have $p\in(0,1)$. For \(\rho<0\), the inequality \(a+b\leq 2\max\{a,b\}\), applied to the two
positive terms in \(E(S_u)^\rho\), gives
\[
E(S_u)^{\rho}
\leq
2\max\left\{
    \kappab\Abf^\rho \Lbf(S_u)^\rho,
    \kappag\Agf^\rho \Lgf(S_u)^\rho
\right\}.
\]
Since \(x\mapsto x^{1/\rho}\) is decreasing, we obtain
\begin{equation}\label{eq:E-lower-min-Lb-Lg}
E(S_u)
\geq
2^{1/\rho}
\min\left\{
    \kappab^{1/\rho}\Abf\Lbf(S_u),
    \kappag^{1/\rho}\Agf\Lgf(S_u)
\right\}.
\end{equation}

We now distinguish three cases.

Let $\varepsilon_0$ be the threshold provided by Lemma~\ref{lem:limits-Lg-S}, and use the same $\varepsilon=\min\{\varepsilon_0,\Sigma/2\}$ as in Remark~\ref{rem:constants-order}. In particular, $0<\varepsilon<\Sigma$. Define
\[
 c_g:=\frac12\left(\frac{\nu\kappag\Agf^\rho\Lf}
 {(1-\alpha-\nu)\kappab\de^\rho}\right)^{\frac1{1-\rho}}>0.
\]
By~\eqref{eq:lower-g-small-S}, $\Lgstar(S)\ge c_gS^p$ for all $S\in(0,\varepsilon]$.

First, let $S_u\in(0,\varepsilon)$. Table~\ref{tab:optimal-controls} gives
\[
    \Lbf(S_u)=\frac{\de S_u}{\Abf},
    \qquad
    \Lgf(S_u)=\Lgstar(S_u),
\]
and thus
\[
    \Lgf(S_u)\geq c_g S_u^p.
\]
Using~\eqref{eq:E-lower-min-Lb-Lg}, we get
\[
E(S_u)
\geq
2^{1/\rho}
\min\left\{
    \kappab^{1/\rho}\de S_u,
    \kappag^{1/\rho}\Agf c_g S_u^p
\right\}.
\]
By Lemma~\ref{lem:S-bounds},
\[
    S_u\geq (1-\de)^uS_0.
\]
Hence
\[
    S_u^p\geq S_0^p(1-\de)^{pu}.
\]
Since \(p\in(0,1)\), we have
\[
    (1-\de)^{pu}\geq (1-\de)^u.
\]
Therefore there exists a constant \(C_1>0\) such that, whenever
\(S_u\in(0,\varepsilon)\),
\[
    E(S_u)\geq C_1(1-\de)^u.
\]

Second, let \(S_u\in[\varepsilon,\Sigma]\). By Lemma~\ref{lem:Lg-prime-S-exists},
\(\Lgstar\) is continuous and strictly positive on the compact interval
\([\varepsilon,\Sigma]\). Hence there exists \(c_\varepsilon>0\) such that
\[
    \Lgstar(S)\geq c_\varepsilon,
    \qquad S\in[\varepsilon,\Sigma].
\]
On this interval,
\[
    \Lbf(S)\geq \frac{\de\varepsilon}{\Abf}>0.
\]
Thus, by~\eqref{eq:E-lower-min-Lb-Lg}, there exists \(C_2>0\) such that, whenever
\(S_u\in[\varepsilon,\Sigma]\),
\[
    E(S_u)\geq C_2.
\]
Since \((1-\de)^u\leq1\), we also have
\[
    E(S_u)\geq C_2(1-\de)^u.
\]

Third, let \(S_u\geq\Sigma\). By Table~\ref{tab:optimal-controls},
\[
    \Lbf(S_u)=\elb,
    \qquad
    \Lgf(S_u)=\elg.
\]
Therefore, again by~\eqref{eq:E-lower-min-Lb-Lg},
\[
E(S_u)
\geq
2^{1/\rho}
\min\left\{
    \kappab^{1/\rho}\Abf\elb,
    \kappag^{1/\rho}\Agf\elg
\right\}
=:C_3>0.
\]
Since \((1-\de)^u\leq1\), this implies
\[
    E(S_u)\geq C_3(1-\de)^u.
\]

Combining the three cases, and setting
\[
    c_E:=\min\{C_1,C_2,C_3\}>0,
\]
we obtain
\[
    E(S_u)\geq c_E(1-\de)^u,
    \qquad u\geq0.
\]
Taking logarithms and multiplying by $\beta^u$, we get
\[
    \beta^u\ln(E(S_u))
    \geq
    \beta^u\ln(c_E)
    +
    u\beta^u\ln(1-\de).
\]
Since \(\beta\in(0,1)\), \(\beta^u\to0\) and \(u\beta^u\to0\). Hence
\[
    \liminf_{u\to\infty}\beta^u\ln(E(S_u))\geq0.
\]
Together with~\eqref{eq:limsup:ESu}, this yields
\[
    0
    \leq
    \liminf_{u\to\infty}\beta^u\ln(E(S_u))
    \leq
    \limsup_{u\to\infty}\beta^u\ln(E(S_u))
    \leq
    0.
\]
Hence
\[
    \lim_{u\to\infty}\beta^u\ln(E(S_u))=0.\qedhere
\]
\end{proof}

\begin{lemma}\label{lem:lim-Vans-0}
Let $K_0>0, S_0>0$. Under Assumption~\ref{assum:stationary-regime}(i)--(ii), for any $\{(K_{u}, S_{u})\}_{u\ge1}$ in $\Pi((K_0, S_0))$, we have
\[
    \lim_{u\to\infty} \beta^{u+1} \Vans(K_{u+1}, S_{u+1}) = 0.
\]
\end{lemma}
\begin{proof}

Recall that
\[
  \Vans(K_{u+1},S_{u+1})
  = \frac{\alpha}{1-\ab}\ln(K_{u+1}) + \f(S_{u+1}).
\]
Set $x_u:=\ln(K_u)$, $r:=1-\de$ and $p:=\frac{\rho}{\rho-1}\in(0,1)$. By the mandate and Lemma~\ref{lem:S-bounds}, $r^uS_0\leq S_u\leq S_0$.

\noindent \emph{Step 1. Asymptotics of $\f(S_u)$.}

By the definition of $\f$ in \eqref{eq:f}, we have
    \begin{multline*}
        (1-\ab)(1-\beta) \f(S_{u+1}) =  \ln((\ab)^{\ab}(1-\ab)^{1-\ab}\Aof)+ (1-\alpha-\nu)\ln(\Lof(S_{u+1}))
        \\ \quad +\nu\ln(E(S_{u+1}))
        -\frac{\beta\gammaf\Abf\Lbf(S_{u+1})+(1-\beta)\gammaf S_{u+1}}
        {1-\beta(1-\de)}.
    \end{multline*}
Since $\uLo\leq\Lof(S_{u+1})\leq\Lf$ for all $u\ge0$, the second term on the right-hand side remains bounded.
The stock constraint gives $0<S_{u+1}\leq S_0$, and the candidate labor allocation satisfies $0<\Lbf(S_{u+1})\leq\Lf$. Hence
\[
  0\leq
  \frac{\beta\gammaf\Abf\Lbf(S_{u+1})+(1-\beta)\gammaf S_{u+1}}
       {1-\beta(1-\de)}
  \leq
  \frac{\beta\gammaf\Abf\Lf+(1-\beta)\gammaf S_0}
       {1-\beta(1-\de)}.
\]
The damage term is therefore bounded along every admissible path, and its contribution multiplied by $\beta^{u+1}$ tends to zero.
Here $E(S_{u+1})$ is the candidate composite~\eqref{eq:Ef}, not the energy input $E_{u+1}$ of the path, which is treated in Step~2.
Together with Lemma~\ref{lem:lim-tE-0}, this yields
\begin{equation}\label{lim:fSu}
    \lim\limits_{u\to\infty} \beta^{u+1} \f(S_{u+1}) = 0.
\end{equation}

\noindent \emph{Step 2. Lower bound on $E_u$.}

By~\eqref{eq:Lb-bounded-below} and~\eqref{eq:Lg-bounded-below}, using $r^{pu}\geq r^u$,
\[
    L_{b,u}\geq\underline{c}_b\,r^u,\quad \underline{c}_b:=\min\{b\,S_0,\uLb\},
    \qquad
    L_{g,u}\geq\underline{c}_g\,r^u,\quad \underline{c}_g:=\min\{\theta\,S_0^{p},\uLg\}.
\]
Since $\rho<0$, bounding $E_u^\rho$ by twice the larger of its two terms gives
\begin{equation}\label{eq:Eu-lower-admissible}
    E_u\geq 2^{1/\rho}\min\left\{\kappab^{1/\rho}\Abf L_{b,u},\ \kappag^{1/\rho}\Agf L_{g,u}\right\}
    \geq \underline{c}_E\,r^u,
\end{equation}
with $\underline{c}_E:=2^{1/\rho}\min\{\kappab^{1/\rho}\Abf\,\underline{c}_b,\ \kappag^{1/\rho}\Agf\,\underline{c}_g\}>0$.

\noindent \emph{Step 3. Asymptotics of $\beta^u\ln(K_u)$.}

By~\eqref{eq:min-savings-rate}, \eqref{eq:Lo-bounded-below}, $S_u\leq S_0$ and~\eqref{eq:Eu-lower-admissible},
\begin{equation}\label{ineq:ln:Kup1}
\begin{aligned}
    x_{u+1}
    &\geq \ln(s)-\gammaf S_u+\ln(\Aof)+\alpha x_u+(1-\alpha-\nu)\ln(L_{o,u})+\nu\ln(E_u)\\
    &\geq \alpha x_u + D + \nu\,u\ln(r),
\end{aligned}
\end{equation}
where $D:=\ln(s)-\gammaf S_0+\ln(\Aof)+(1-\alpha-\nu)\ln(\uLo)+\nu\ln(\underline{c}_E)$. By induction,
\[
    x_u\geq \alpha^u x_0+\sum_{j=0}^{u-1}\alpha^{u-1-j}\big(D+\nu\,j\ln(r)\big)
    \geq-|x_0|-\frac{|D|+\nu|\ln(r)|\,u}{1-\alpha}.
\]
Together with~\eqref{eq:lnK-upper-resolved}, both bounds on $\beta^u x_u$ tend to zero, hence
\begin{equation}\label{eq:lim-beta-u-ln-Ku}
    \lim_{u\to\infty} \beta^{u+1}\ln(K_{u+1}) = 0.
\end{equation}
The previous limit together with~\eqref{lim:fSu} concludes the proof.
\end{proof}

\subsection{Proof of Lemma~\ref{lem:kkt-solution-Vans} (Feedback Controls)}\label{subs:kkt}
To prove Lemma~\ref{lem:kkt-solution-Vans}, we exhibit a candidate point and non-negative multipliers satisfying the KKT first-order and complementary slackness conditions described by~\textcite[pp.~308--309]{bertsekas1999nonlinear}, and conclude by a saddle-point sufficiency argument: although the problem is not a convex program in standard form (some of the constraint functions are non-convex), the multipliers found in Steps~4--7 vanish on exactly those constraints, so the resulting Lagrangian $\cL(\cdot,m^*)$ is convex (Lemma~\ref{lem:convexity}) and the
standard KKT sufficiency argument for convex problems in~\textcite[\S~5.5.3]{boyd2004convex} applies unchanged (Remark~\ref{rem:kkt-sufficiency}).

Consider the maximization problem on the right-hand side of~\eqref{eq:BE} for $V=\Vans$ under Assumption~\ref{assum:stationary-regime}. Setting $c=\ln(C)$, $\kp=\ln(\Kp)$, $l_i=\ln(L_i)$ for $i\in\{o,b,g\}$, and taking $\Sp$ as the optimization variable in place of $l_b$ via $e^{l_b} = \frac{\Sp-(1-\de)S}{\Abf}$, we can rewrite this problem as:
\begin{equation}\label{eq:log-optim}
    \min\limits_{\{\kp, \Sp , l_o, l_g \in \eR;~\eqref{eq:constraints}\}} -\ln(\tY(e^{l_o}, \frac{\Sp-(1-\de)S}{\Abf} , e^{l_g} )-e^{\kp}) - \beta  \Vans(e^{\kp},\Sp),
\end{equation}
where
\begin{equation}
\label{eq:constraints}
    \left\{\begin{aligned}
         e^{l_o} + \frac{\Sp-(1-\de)S}{\Abf} + e^{l_g} - \Lf &\leq 0 \\
        \Sp & \leq S \\
        0 & \leq \Sp \\
        {s \tY(e^{l_o}, \frac{\Sp-(1-\de)S}{\Abf} , e^{l_g} ) -e^{\kp} } &\leq 0 
        \\
        {\uLo -e^{l_o}} &\leq 0 
        \\
        \min\left\{b\,S\,,\,\underline{L}_{b} \right\} -  \frac{\Sp-(1-\de)S}{\Abf}&\le0
        \\
         \min\left\{\theta\,S^{\frac{\rho}{\rho-1}}\,,\,\uLg \right\} - e^{l_g} &\leq 0,
    \end{aligned}\right.
\end{equation}
with 
\begin{equation}\label{eq:tY-output}
    \tY(e^{l_o}, \frac{\Sp-(1-\de)S}{\Abf} , e^{l_g} )  = e^{-\gammaf S} \Aof K^{\alpha} \Lof^{1-\alpha-\nu}(\kappab (\Sp-(1-\de)S)^{\rho} + \kappag \Agf^{\rho} e^{\rho l_g})^{\frac{\nu}{\rho}}.
\end{equation}
Above, brown labor is reparameterized via $\Sp=(1-\de)S+\Abf e^{l_b}$, so $\Sp>(1-\de)S$ is an implicit domain condition, not a KKT constraint. Similarly, $\tY-e^{\kp}>0$ is enforced by the logarithmic objective diverging at the boundary and is not assigned a multiplier.

{
\begin{lemma}[Convexity for $\rho<0$]\label{lem:convexity}
Let $\rho<0$ and fix a state $(K,S)\in(0,+\infty)^2$. Writing $\widehat\tY(\Sp,l_o,l_g):=\tY(e^{l_o},\frac{\Sp-(1-\de)S}{\Abf},e^{l_g})$ as in~\eqref{eq:tY-output}, the domain
\[
    \Ce_{K,S}:=\Big\{(\kp,\Sp,l_o,l_g)\in\eR^4:\ \Sp>(1-\de)S,\ e^{\kp}<\widehat\tY(\Sp,l_o,l_g)\Big\}
\]
is convex, and the objective function of~\eqref{eq:log-optim} is jointly convex on $\Ce_{K,S}$.
\end{lemma}
\begin{proof}

Let $g(\Sp,l_o,l_g):=\ln\bigl(\widehat\tY(\Sp,l_o,l_g)\bigr)$. By~\eqref{eq:tY-output},
\[
    g = -\gammaf S + \ln(\Aof K^{\alpha}) + (1-\alpha-\nu)\,l_o + \frac{\nu}{\rho}\ln\Big(\kappab\big(\Sp-(1-\de)S\big)^{\rho} + \kappag\Agf^{\rho}e^{\rho l_g}\Big).
\]
For $\rho<0$, the map $w\mapsto w^{\rho}$ is log-convex on $(0,\infty)$ (its logarithm $\rho\ln(w)$ is convex) and $l_g\mapsto e^{\rho l_g}$ is log-affine; since a sum of log-convex functions is log-convex, the map $(\Sp,l_g)\mapsto \ln\big(\kappab(\Sp-(1-\de)S)^{\rho}+\kappag\Agf^{\rho}e^{\rho l_g}\big)$ is convex. Multiplying by $\frac{\nu}{\rho}<0$ and adding affine terms shows that $g$ is concave. In particular, $\Ce_{K,S}=\{\Sp>(1-\de)S\}\cap\{\kp<g(\Sp,l_o,l_g)\}$ is the intersection of a half-space with the strict hypograph of a concave function, hence convex.

Next, the function $(u,v)\mapsto \ln(e^{u}-e^{v})$ is concave on $\{u>v\}$: its Hessian equals
$\frac{e^{u+v}}{(e^{u}-e^{v})^{2}}\begin{psmallmatrix}-1&1\\ 1&-1\end{psmallmatrix}$,
which is negative semi-definite; it is also non-decreasing in $u$. By the composition rules for concave functions (concave and non-decreasing in $u$, composed with the concave $g$ and the affine $\kp$), the map $(\kp,\Sp,l_o,l_g)\mapsto \ln\big(e^{g(\Sp,l_o,l_g)}-e^{\kp}\big)=\ln\big(\widehat\tY-e^{\kp}\big)$ is concave on $\Ce_{K,S}$, so that $-\ln(\widehat\tY-e^{\kp})$ is convex.

Finally, recalling~\eqref{eq:Vans}, $-\beta\Vans(e^{\kp},\Sp)=-\frac{\alpha\beta}{1-\ab}\,\kp-\beta\f(\Sp)$ is convex, since $\f$ is concave on $(0,\infty)$ ($\fp$ being nonincreasing by Lemmas~\ref{lem:fp-decreasing} and~\ref{lem:f-is-diff-Sigma}). The objective of~\eqref{eq:log-optim} is the sum of these two convex functions.
\end{proof}
}
\begin{remark}[Sufficiency of the KKT conditions]\label{rem:kkt-sufficiency}
Some constraint functions in~\eqref{eq:constraints}, such as $s\widehat\tY - e^{\kp}$, $\uLo-e^{l_o}$ and $\min\{\theta S^{\frac{\rho}{\rho-1}},\uLg\}-e^{l_g}$, are not convex in the variables $x:=(\kp,\Sp,l_o,l_g)$, so~\eqref{eq:log-optim}-\eqref{eq:constraints} is not a convex program in standard form and the standard KKT sufficiency theorem does not directly apply. Optimality of the candidate points exhibited in Steps~4--7 below follows instead from the classical saddle-point argument, which we spell out. Write $F$ for the objective of~\eqref{eq:log-optim}, $c_1(x),\dots,c_7(x)$ for the constraint functions of~\eqref{eq:constraints} (in that order), and $m:=(\lambda,\mu,\eta,\zeta_1,\zeta_2, \zeta_3,\zeta_4)\in\eR_+^7$ for the corresponding multipliers, so that, recalling~\eqref{eq:lagrangian}, $\cL(x,m)=F(x)+\lambda c_1(x)+\mu c_2(x)+\eta c_3(x)+\sum_{i=1}^{4}\zeta_i c_{3+i}(x)$. Steps~4--7 exhibit a point $x^*$ and multipliers $m^*$ with $\eta^*=\zeta_1^*=\zeta_2^*=\zeta_3^*=\zeta_4^*=0$, $\lambda^*>0$ and $\mu^*\ge0$ (Lemma~\ref{lem:mu-decreasing-rho-neg} below, where $\rho<0$ is used), such that (a)~$x^*$ is feasible; (b)~$m_i^*c_i(x^*)=0$ for every $i$ (complementary slackness); and (c)~$\nabla_x\cL(x^*,m^*)=0$ (the first-order conditions~\eqref{eq:focs}). Global optimality of $x^*$ then follows, by the same argument that proves sufficiency of the KKT conditions for convex programs in~\textcite[\S~5.5.3]{boyd2004convex}, in three steps.
\begin{enumerate}[label=(\roman*)]
\item \emph{$\cL(\cdot,m^*)$ is convex and $x^*$ minimizes it globally.} Since $\eta^*=\zeta_1^*=\cdots=\zeta_4^*=0$,
\[
    \cL(x,m^*)=F(x)+\lambda^*\Big(e^{l_o}+\frac{\Sp-(1-\de)S}{\Abf}+e^{l_g}-\Lf\Big)+\mu^*(\Sp-S),
\]
the sum of the objective (convex on the convex domain $\Ce_{K,S}$ by Lemma~\ref{lem:convexity}), a non-negative multiple of a convex function, and a non-negative multiple of an affine function: the non-convex constraint functions simply do not appear. Moreover, $\cL(\cdot,m^*)$ is differentiable on $\Ce_{K,S}$; here the $\mathcal{C}^1$ regularity of $\f$ across $\Sigma$ (Lemma~\ref{lem:f-is-diff-Sigma}) is used, $\Vans$ entering $\cL$ through $\f(\Sp)$. The gradient inequality for differentiable convex functions and~(c) then give, for every $x\in\Ce_{K,S}$,
\[
    \cL(x,m^*)\ \ge\ \cL(x^*,m^*)+\nabla_x\cL(x^*,m^*)\cdot(x-x^*)\ =\ \cL(x^*,m^*).
\]
\item \emph{$\cL(\cdot,m^*)$ minorizes $F$ on the feasible set.} Any point $x$ that is feasible for~\eqref{eq:log-optim}-\eqref{eq:constraints} lies in $\Ce_{K,S}$ (the conditions $C>0$ and $\Lbf>0$ are encoded in the domain) and satisfies $c_i(x)\le0$ for all $i$. Since $m^*\ge0$, each term $m_i^*c_i(x)$ is non-positive, whence
\[
    \cL(x,m^*)\ =\ F(x)+\sum_i m_i^*c_i(x)\ \le\ F(x).
\]
This step uses only feasibility and the non-negativity of the multipliers and does not require convexity, so the non-convex constraints cause no difficulty (their multipliers vanish in any case).
\item \emph{No gap at $x^*$.} By complementary slackness~(b), $\cL(x^*,m^*)=F(x^*)$.
\end{enumerate}
Combining (i)--(iii), for every feasible $x$,
\[
    F(x)\ \overset{\mathrm{(ii)}}{\ge}\ \cL(x,m^*)\ \overset{\mathrm{(i)}}{\ge}\ \cL(x^*,m^*)\ \overset{\mathrm{(iii)}}{=}\ F(x^*),
\]
and, $x^*$ being feasible by~(a), it is a global minimizer of~\eqref{eq:log-optim}-\eqref{eq:constraints}. Equivalently, $(x^*,m^*)$ is a saddle point of $\cL$: the companion inequality $\cL(x^*,m)\le\cL(x^*,m^*)$ for $m\in\eR_+^7$ follows from $c_i(x^*)\le0$ and~(b). This sufficiency argument requires no constraint qualification: the candidate controls and non-negative multipliers are constructed explicitly below, and global optimality follows from convexity of the resulting Lagrangian. Step~2 independently establishes strict feasibility of the primal constraints.
\end{remark}

\medskip \noindent \emph{Step 1. Derivation of the dual problem of~\eqref{eq:log-optim}-\eqref{eq:constraints}}\\
The Lagrangian associated with~\eqref{eq:log-optim}-\eqref{eq:constraints} is
    \begin{multline}\label{eq:lagrangian}
        \cL({\kp, \Sp, l_o, l_g}, \lambda, \mu, \eta, \zeta_1, \zeta_2, \zeta_3, \zeta_4 )  = - \ln(\tY-e^{\kp}) - \beta \Vans(e^{\kp}, \Sp) + \lambda \Big( e^{l_o} + \frac{\Sp-(1-\de)S}{\Abf} + e^{l_g}
        \\-\Lf \Big)+ \mu (\Sp - S)- \eta \Sp + {\zeta_1(s\tY - e^{\kp}) +\zeta_2(\uLo -e^{l_o})}
        \\
        +\zeta_3(\min\left\{b\,S\,,\,\uLb \right\} - \frac{\Sp- (1-\de)S}{\Abf} ) + \zeta_4(\min\left\{\theta\,S^{\frac{\rho}{\rho-1}}\,,\,\uLg \right\} - e^{l_g}),
    \end{multline}
    where $\lambda,\mu,\eta,\zeta_1, \zeta_2, \zeta_3, \zeta_4 \in \eR_+$ are the Lagrange multipliers associated with the constraints~\eqref{eq:constraints}. 
    
    The dual problem is
    \begin{equation}\label{eq:dual-problem}
        \max\limits_{\lambda , \mu ,\eta , \zeta_1, \zeta_2, \zeta_3, \zeta_4 \in \eR_{+}} D(\lambda , \mu, \eta, \zeta_1, \zeta_2, \zeta_3, \zeta_4),
    \end{equation}
    where the function $D$ is obtained by minimizing $\cL$ over the primal variables $(\kp,\Sp,l_o,l_g)$ for fixed multipliers, i.e.,
    \begin{equation}\label{eq:dual-function}
        D(\lambda , \mu ,\eta , \zeta_1, \zeta_2, \zeta_3, \zeta_4) = \inf_{(\kp,\Sp,l_o,l_g)\in\Ce_{K,S}} \cL(\kp, \Sp, l_o, l_g, \lambda, \mu, \eta, \zeta_1, \zeta_2, \zeta_3, \zeta_4).
    \end{equation}
    Here $\Ce_{K,S}$ is the domain defined in Lemma~\ref{lem:convexity}:
    \[
      \Ce_{K,S}=\left\{(\kp,\Sp,l_o,l_g)\in\mathbb R^4:
      \Sp>(1-\de)S,\quad e^{\kp}<\widehat Y(\Sp,l_o,l_g)\right\}.
    \]
    These domain conditions ensure that brown labor and consumption are strictly positive, so all terms of the Lagrangian are well-defined. The remaining primal constraints are retained in the Lagrangian through their multipliers; they are not imposed in the infimum defining $D$.
    The complementary slackness conditions are
    \begin{equation}\label{eq:complementary-slackness}
        \left\{\begin{aligned}
             e^{l_o} +  \frac{\Sp-(1-\de)S}{\Abf} + e^{l_g} -\Lf &\leq 0,
             \qquad
             \lambda \Big( e^{l_o} +  \frac{\Sp-(1-\de)S}{\Abf} + e^{l_g} - \Lf \Big) = 0&&  \\ 
             \Sp - S& \leq 0, 
             \qquad 
             \mu (\Sp - S) =0&& \\
            -\Sp & \leq 0 , 
             \qquad 
             \eta \Sp = 0&&\\
             s \tY-e^{\kp} & \leq 0, 
             \qquad 
             \zeta_1 (s \tY-e^{\kp}) =0&&
             \\
             \uLo -e^{l_o}& \leq 0,
             \qquad 
             \zeta_2 (\uLo -e^{l_o}) =0&&\\
             \min\left\{b\,S\,,\,\uLb \right\}- \frac{\Sp-(1-\de)S}{\Abf} &\leq 0
             \qquad 
             \zeta_3 (\min\left\{b\,S\,,\,\uLb \right\} - \frac{\Sp-(1-\de)S}{\Abf}) =0&&\\
             \min\left\{\theta\,S^{\frac{\rho}{\rho-1}}\,,\,\uLg \right\}- e^{l_g}&\leq 0,
             \qquad 
             \zeta_4 ( \min\left\{\theta\,S^{\frac{\rho}{\rho-1}}\,,\,\uLg \right\} - e^{l_g}) =0.&&\\
        \end{aligned}\right.
    \end{equation}

\noindent \emph{Step 2. Verification of strict feasibility of the primal problem}\\
\noindent For any fixed $K>0$ and $S>0$, we exhibit a point $(\kp,\Sp,l_o,l_g)\in\Ce_{K,S}$ satisfying all inequalities in~\eqref{eq:constraints} strictly, that is,
    \begin{equation}\label{eq:Slater-conditions-log-h}
        \left\{\begin{aligned}
            e^{l_o} + \frac{\Sp-(1-\de)S}{\Abf} + e^{l_g} - \Lf             & < 0   \\
            \Sp- S            & < 0   \\
                 0            &< \Sp  \\
            {s\tY-e^{\kp}}    &<0  \\
            {\uLo -e^{l_o}}   &< 0    \\
            \min\left\{b\,S\,,\,\uLb \right\} - \frac{\Sp-(1-\de)S}{\Abf}   &<0   \\
             \min\left\{\theta\,S^{\frac{\rho}{\rho-1}}\,,\,\uLg \right\} - e^{l_g}
                              &<0.
        \end{aligned}\right.
    \end{equation}
Let us define
\[
    m_b(S) := \min\{b\,S, \uLb \} \quad \mbox{ and } \quad  m_g(S) := \min\{\theta\,S^{\frac{\rho}{\rho-1}}, \uLg \}.
\]
Assumption~\ref{assum:stationary-regime}(ii) guarantees that
\[
     m_b(S) \leq b\,S < \frac{\de \, S}{\Abf},
\]
\noindent so that
\[
    \Delta_b(S):=\frac{\de \, S}{\Abf}- m_b(S) >0.
\]

Similarly,
\[
    \uLo +  m_b(S) +  m_g(S) \leq \uLo + \uLb + \uLg <\Lf,
\]
so that
\[
    \Delta_L(S) := \Lf -\uLo - m_b(S) -  m_g(S) >0.
\]
We then set
\[
    \epsilon_b(S) := \frac{1}{2} \min\{\Delta_b(S),\,\frac{\Delta_L(S)}{3} \}\sp  \quad  \epsilon_o(S):=\frac{\Delta_L(S)}{3}, \quad \mbox{ and } \quad 
    \epsilon_g(S):= \frac{\Delta_L(S)}{3},
\]
\noindent and introduce the strictly feasible variables
\begin{equation}\label{eq:Slater-var-stat}
    \left\{\begin{aligned}
        \Sp &= (1-\de) S+\Abf ( m_b(S)+\epsilon_b(S) )>0
        \\
        e^{l_o} &= \uLo + \epsilon_o(S) = \uLo+\frac{\Delta_L(S)}{3} 
        \\
        e^{l_g} &= m_g(S) + \epsilon_g(S)=  \min\{\theta\,S^{\frac{\rho}{\rho-1}}, \uLg \}+\frac{ \Lf -\uLo - m_b(S) -  m_g(S)}{3}
        \\
        \kp &= \ln\Big(\frac{(1+s)\tY(e^{l_o},\frac{\Sp-(1-\de)S}{\Abf} ,e^{l_g})}{2}\Big).
    \end{aligned}\right.
\end{equation}
It follows immediately that
\[
    s\tY - e^{\kp} 
    = \frac{(s-1)\tY(e^{l_o},\frac{\Sp-(1-\de)S}{\Abf} ,e^{l_g})}{2}<0,
\]
\[
    e^{l_o}>\uLo \sp e^{l_g}>\min\{\theta\,S^{\frac{\rho}{\rho-1}}, \uLg \} \sp \frac{\Sp-(1-\de)S}{\Abf}>\min\left\{b\,S\,,\,\uLb \right\},
\]
\[
    e^{l_o} -\Lf = \uLo+\frac{\Delta_L(S)}{3} -\Lf = \frac{ \Lf -\uLo - m_b(S) -  m_g(S)}{3} -(\Lf- \uLo) = -\frac{2(\Lf- \uLo)}{3} -\frac{m_b(S) +  m_g(S)}{3}<0,
\]
\noindent and
\[
        \Sp - S = -\de \, S+ \Abf ( m_b(S)+\epsilon_b(S)) =\Abf(-\frac{\de \, S}{\Abf} +m_b(S)+\epsilon_b(S))= \Abf(-\Delta_b(S)+\epsilon_b(S)) <0.
\]

Finally, we check that
\begin{align*}
    e^{l_o} + \frac{\Sp -(1-\de)S}{\Abf} + e^{l_g} - \Lf
    &=\uLo + \epsilon_o(S) +m_b(S)+\epsilon_b(S)+ m_g(S) + \epsilon_g(S) - \Lf
    \\
    & \le \uLo + m_b(S) +  m_g(S) + \frac{5\Delta_L(S)}{6} - \Lf
    \\
    & =  -\Delta_L(S) + \frac{5\Delta_L(S)}{6} =  - \frac{\Delta_L(S)}{6} < 0.
\end{align*}
We have $e^{\kp}=(1+s)\widehat Y/2<\widehat Y$ since $0<s<1$, and $\Sp>(1-\de)S$ by construction. Thus the point belongs to $\Ce_{K,S}$. The variables defined in~\eqref{eq:Slater-var-stat} satisfy all primal inequalities strictly, establishing strict feasibility of the primal problem.\\

\noindent \emph{Step 3. Deriving and streamlining the first-order conditions of Problem~\eqref{eq:dual-problem}-\eqref{eq:dual-function}}\\
\noindent 
To avoid ambiguity, in this proof we write
\[
\widehat Y(\Sp,l_o,l_g)
:=
Y\left(
    e^{l_o},
    \frac{\Sp-(1-\de)S}{\Abf},
    e^{l_g}
\right),
\]
where the current state \((K,S)\) is fixed and
\[
    L_b=\frac{\Sp-(1-\de)S}{\Abf}.
\]

The first-order derivatives of the Lagrangian~\eqref{eq:lagrangian} w.r.t.~$(\kp, \Sp, l_o, l_g)$ are given by
    \begin{align}
        & \partial_{\kp} \cL 
        = \frac{e^{\kp}}{\tY - e^{\kp}} -\beta {e^{\kp}\frac{\partial \Vans(e^{\kp}, \Sp)}{\partial K} }- \zeta_1 e^{\kp}
        \label{eq:derivative-Kp},\\
        &\partial_{\Sp} \cL = -\frac{{\frac{\partial \widehat \tY}{\partial \Sp}}}{\tY-e^{\kp}}- \beta\frac{\partial \Vans(e^{\kp}, \Sp)}{\partial \Sp} +\frac{\lambda}{\Abf} +\mu -\eta+\zeta_1 s \frac{\partial \widehat \tY}{\partial \Sp} -\frac{\zeta_3}{\Abf}
        \label{eq:derivative-Sp},\\
        &\partial_{l_o} \cL = -\frac{{\frac{\partial \widehat \tY}{\partial l_o}}}{\tY-e^{\kp}} + \lambda e^{l_o}-\zeta_2 e^{l_o} + \zeta_1 s \frac{\partial \widehat \tY}{\partial l_o}
         \label{eq:derivative-lo},\\
        & \partial_{l_g} \cL = -\frac{{\frac{\partial \widehat \tY}{\partial l_g}}}{\tY-e^{\kp}} + \lambda e^{l_g} +  \zeta_1 s \frac{\partial \widehat \tY}{\partial l_g} - \zeta_4 e^{l_g}
        \label{eq:derivative-lg}.
    \end{align}
    
Recalling~\eqref{eq:tY-output}, we have
    \begin{equation}\label{eq:partial-derivatives-tY}
        \left\{\begin{aligned}
        \frac{\partial \widehat\tY}{\partial \Sp}   
        & = \frac{\nu \kappab (\Sp-(1-\de)S)^{\rho-1} \tY}{\kappab (\Sp-(1-\de)S)^{\rho} + \kappag \Agf^{\rho} e^{\rho l_g}}
        \\
        \frac{\partial \widehat \tY}{\partial l_o}  
        &= (1-\alpha-\nu) \tY    \\
        \frac{\partial \widehat \tY}{\partial l_g}
        &= \frac{\nu \kappag \Agf^{\rho} e^{\rho l_g} \tY}{\kappab (\Sp-(1-\de)S)^{\rho} + \kappag \Agf^{\rho} e^{\rho l_g}}.
        \end{aligned}\right.
    \end{equation}
Therefore, the first-order conditions can be written as follows:
    \begin{equation}
    \label{eq:foc-L-1}
        \left\{\begin{aligned}
         &\frac{e^{{\kp}}}{\tY - e^{{\kp}}} = \beta e^{\kp} \frac{\partial \Vans(e^{\kp}, \Sp)}{\partial K}+ \zeta_1 e^{\kp}    \\
         &\frac{\nu \kappab (\Sp-(1-\de)S)^{\rho-1}}{\kappab (\Sp-(1-\de)S)^{\rho} + \kappag \Agf^{\rho} e^{\rho l_g}}\frac{\tY}{\tY-e^{\kp}}+\beta\frac{\partial \Vans(e^{\kp}, \Sp)}{\partial \Sp} = \frac{\lambda}{\Abf} + \mu - \eta +\zeta_1 s \frac{\partial \widehat \tY}{\partial \Sp} -\frac{\zeta_3}{\Abf}
         \\
         & \frac{(1-\alpha-\nu) \tY}{\tY-e^{\kp}} = \lambda e^{l_o}+ \zeta_1 s \frac{\partial \widehat \tY}{\partial l_o}-\zeta_2 e^{l_o} \\
         & \frac{\nu \kappag \Agf^{\rho} e^{\rho l_g}}{\kappab (\Sp-(1-\de)S)^{\rho} + \kappag \Agf^{\rho} e^{\rho l_g}}\frac{\tY}{\tY-e^{\kp}} = (\lambda -\zeta_4) e^{l_g} + \zeta_1 s \frac{\partial \widehat \tY}{\partial l_g}.
    \end{aligned}\right.
    \end{equation}

Setting $\zeta_i=0$ in~\eqref{eq:foc-L-1}, the third equation gives $\lambda e^{l_o}=\frac{(1-\alpha-\nu)\tY}{\tY-e^{\kp}}>0$, hence $\lambda>0$,
and by complementary slackness the labor constraint binds, i.e.,
$e^{l_o}+\frac{\Sp-(1-\de)S}{\Abf}+e^{l_g}=\Lf$. Since
$\Sp=(1-\de)S+\Abf e^{l_b}>0$, complementary slackness gives $\eta=0$.
Therefore, the first-order conditions~\eqref{eq:foc-L-1} reduce to the following system
in $\kp, \Sp, l_o, l_g, \lambda$ and $\mu$:
    \begin{equation}\label{eq:focs}
        \left\{\begin{aligned}
        &\frac{e^{{\kp}}}{\tY - e^{{\kp}}} = \beta e^{{\kp}}\frac{\partial \Vans(e^{\kp}, \Sp)}{\partial K}
        \\
        &\frac{\nu \kappab (\Sp-(1-\de)S)^{\rho-1}}{\kappab (\Sp-(1-\de)S)^{\rho} + \kappag \Agf^{\rho} e^{\rho l_g}}\frac{\tY}{\tY-e^{\kp}}+\beta \frac{\partial \Vans(e^{\kp}, \Sp)}{\partial S}= \frac{\lambda}{\Abf} +\mu
        \\
        &  \frac{(1-\alpha-\nu) \tY}{\tY-e^{\kp}} = \lambda e^{l_o}
        \\
        & \frac{\nu \kappag \Agf^{\rho} e^{\rho l_g}}{\kappab (\Sp-(1-\de)S)^{\rho} + \kappag \Agf^{\rho} e^{\rho l_g}}\frac{\tY}{\tY-e^{\kp}} =\lambda e^{l_g}
        \\
        & e^{l_o}+\frac{\Sp-(1-\de)S}{\Abf}+e^{l_g}=\Lf
      \end{aligned}\right.
    \end{equation}
    to be considered jointly with the residual complementary slackness condition 
    \begin{equation}
    \label{eq:residual-slack-cond}
        \Sp - S  \leq 0, \quad \mu (\Sp - S) =0.
    \end{equation}   
    Since
    $\partial_K \Vans(K, S) =  \frac{\alpha}{(1-\ab)K}$ and $\partial_S \Vans(K, S)=\fp(S)$ by \eqref{eq:Vans}, the first equation in~\eqref{eq:focs} becomes
    \begin{equation}\label{eq:Kprime}
      e^{\kp} = \ab \tY,
    \end{equation}
  so that
    \[
        \frac{\tY}{\tY-e^{\kp}} = \frac{1}{1-\ab}
        \quad\text{and}\quad
        e^{\kp}-s\tY = (\ab-s)\tY.
    \]
The remaining equations in~\eqref{eq:focs} take the form
\begin{equation}\label{eq:system}
    \left\{\begin{aligned}
        &\frac{\nu \kappab (\Sp-(1-\de)S)^{\rho-1}}{(1-\ab)(\kappab (\Sp-(1-\de)S)^{\rho} + \kappag \Agf^{\rho} e^{\rho l_g})}+\beta \fp(\Sp)= \frac{\lambda}{\Abf} +\mu
        \\
        & \frac{1-\alpha-\nu}{1-\ab}= \lambda e^{l_o}
        \\
        & \frac{\nu \kappag \Agf^{\rho} e^{\rho l_g}}{(1-\ab)(\kappab (\Sp-(1-\de)S)^{\rho} + \kappag \Agf^{\rho} e^{\rho l_g})} =\lambda e^{l_g}
        \\
        & e^{l_o}+\frac{\Sp-(1-\de)S}{\Abf}+e^{l_g}=\Lf.
    \end{aligned}\right.
\end{equation}
We next distinguish between two disjoint cases: $S\geq \Sigma$ and $S<\Sigma$, recalling $\Sigma$ from~\eqref{eq:Sigma}.\\

\noindent \emph{Step 4. Finding the optimizers of Problem~\eqref{eq:dual-problem}-\eqref{eq:dual-function} in the case \texorpdfstring{$S\geq \Sigma$}{S>=Sigma}}\label{sec:S-geq-Sigma}\\

Recall that $\Sigma=\frac{\Abf \elb}{\de}$, where $\elb$ is the first component of the unique solution to the system~\eqref{eq:system-lb-lg}. We set 
$$
\mu=0 \quad \mbox{ and } \quad \Sp=(1-\de)S+\Abf \elb,
$$

\noindent which yields
\[
    \Sp -S = (1-\de)S+ \Abf \elb- S = \de (\Sigma-S) \leq 0,
\]
\noindent so that~\eqref{eq:residual-slack-cond} is verified. 
We also have
\begin{equation}\label{eq:Sp-ge-Sigma}
    \Sp-\Sigma= (1-\de)S + \Abf \elb -\Sigma = (1-\de)S+\de\Sigma-\Sigma = (1-\de)(S-\Sigma)\ge0.
\end{equation}
Therefore, $\fp(\Sp)=-\frac{\gamma}{(1-\ab)(1-\beta(1-\de))}$, recalling~\eqref{eq:f} and Lemma~\ref{lem:f-is-diff-Sigma}, and the system~\eqref{eq:system} takes the form
\begin{equation}\label{eq:system-S-sup-Sig}
    \left\{\begin{aligned}
        &\frac{\nu \kappab (\Abf \elb)^{\rho-1}}{(1-\ab)(\kappab (\Abf \elb)^{\rho} + \kappag \Agf^{\rho} e^{\rho l_g})}-\frac{\beta \gammaf}{(1-\ab)(1-\beta(1-\de))}= \frac{\lambda}{\Abf}    \\
        &  e^{l_o}=\frac{1-\alpha-\nu}{(1-\ab)\lambda}  \\
        & \frac{\nu \kappag \Agf^{\rho} e^{\rho l_g}}{(1-\ab)(\kappab (\Abf \elb)^{\rho} + \kappag \Agf^{\rho} e^{\rho l_g})} =\lambda e^{l_g}  \\
        & e^{l_o}+\elb+e^{l_g}=\Lf.
    \end{aligned}\right.
\end{equation}
Substituting the second equation of~\eqref{eq:system-S-sup-Sig} into the fourth and eliminating $\lambda$ via the third, the system reduces exactly to~\eqref{eq:system-lb-lg}, so $e^{l_g}=\elg$ by uniqueness (Lemma~\ref{lem:system-lb-lg-general}).\\

\noindent \emph{Step 5. Verification of the complementary slackness conditions~\eqref{eq:complementary-slackness} relative to Problem~\eqref{eq:dual-problem}-\eqref{eq:dual-function} in the case \texorpdfstring{$S\geq\Sigma$}{S>=Sigma}}\\
By Assumption~\ref{assum:stationary-regime}(ii), the constants 
$\uLo,\uLb,\uLg,b,\theta$ are positive and satisfy $\uLo+\uLb+\uLg < \Lf$. 
We consider \begin{equation}\label{eq:minimisers-Sp-ge-Sigma}
    \left\{\begin{aligned}
        &\Sp = (1-\de)S + \Abf \elb
        \\
        &l_g = \ln( \elg)
        \\
        &l_o =  \ln(\Lf - e^{l_b} - e^{l_g})
        \\
        &\kp= \ln(\ab \tY(K, S, e^{l_o},\elb, \elg))
    \end{aligned}\right.
    \end{equation}
paired with the following Lagrange multipliers
\begin{equation}\label{eq:L-mult-Sp-ge-S}
\left\{\begin{aligned}
    \eta &= 0    \\
    \lambda &= \frac{1-\alpha-\nu}{(1-\ab) (\Lf - \elb - \elg)}       \\
    \mu &= 0     \\
    \zeta_1 &=\zeta_2 = \zeta_3= \zeta_4=0.
\end{aligned}\right.
\end{equation}
We have
\[
  e^{l_o}=\Lf-(\elb+\elg)\geq \uLo,\qquad
  e^{l_b}=\elb \geq \min\{b\,S, \uLb\},\qquad
  e^{l_g}=\elg \geq \min\{\theta\,S^{\frac{\rho}{\rho-1}}, \uLg\}.
\]
Since $e^{\kp}=\ab\tY$ and $s\le\ab$ by Assumption~\ref{assum:stationary-regime}(i),
\[
 e^{\kp}-s\tY=(\ab-s)\tY\ge0.
\]
If $s<\ab$, this constraint is slack; if $s=\ab$, it is active. In both cases the choice $\zeta_1=0$ satisfies complementary slackness and the first-order conditions. The labor lower bounds may likewise hold with equality while their multipliers $\zeta_2,\zeta_3,\zeta_4$ remain zero.\\

In conclusion, for any $K>0$, $ S \geq \Sigma$, the variables given by~\eqref{eq:minimisers-Sp-ge-Sigma} satisfy both the first-order conditions~\eqref{eq:foc-L-1}, and the complementary slackness conditions~\eqref{eq:complementary-slackness} relative to Problem~\eqref{eq:dual-problem}-\eqref{eq:dual-function}. Therefore, by the saddle-point argument of Remark~\ref{rem:kkt-sufficiency}, the variables in~\eqref{eq:minimisers-Sp-ge-Sigma} are a solution to the primal problem~\eqref{eq:log-optim}-\eqref{eq:constraints}.

\noindent \emph{Step 6. Finding the optimizers for Problem~\eqref{eq:dual-problem}-\eqref{eq:dual-function} in the case $S < \Sigma$}\label{sec:S-le-Sigma}\\

Let $0<S<\Sigma$ and set $\Sp=S$. The state equation then gives $\Lbf=\de S/\Abf$, so that $l_b=\ln(\de S/\Abf)$. The system~\eqref{eq:system} takes the form
\begin{equation}\label{eq:focs-S-eq-Sp}
    \left\{\begin{aligned}
    &\frac{\nu \kappab (\de \, S)^{\rho-1}}{(1-\ab)(\kappab (\de \, S)^{\rho} + \kappag \Agf^{\rho} e^{\rho l_g})}+\beta \fp(S)= \frac{\lambda}{\Abf} + \mu   \\
    & e^{l_o}=\frac{1-\alpha-\nu}{(1-\ab)\lambda}   \\
    & \frac{\nu \kappag \Agf^{\rho} e^{\rho l_g}}{(1-\ab)(\kappab (\de \, S)^{\rho} + \kappag \Agf^{\rho} e^{\rho l_g})} =\lambda e^{l_g}  \\
    & e^{l_o}+\frac{\de \, S}{\Abf}+e^{l_g}=\Lf.
  \end{aligned}\right.
\end{equation}
The second and fourth equations in~\eqref{eq:focs-S-eq-Sp} yield
    \[
        \lambda = \frac{(1-\alpha-\nu)}{(1-\ab)(\Lf - \frac{\de \, S}{\Abf}- e^{l_g})}.
    \]
Substituting this expression for $\lambda$ into the third equation of~\eqref{eq:focs-S-eq-Sp} yields
\begin{equation*}
    \frac{\nu \kappag \Agf^{\rho} e^{\rho l_g}}{\kappab (\de \, S)^{\rho} + \kappag \Agf^{\rho} e^{\rho l_g}} =\frac{(1-\alpha-\nu)e^{l_g}}{\Lf - \frac{\de \, S}{\Abf}- e^{l_g}}.
\end{equation*} 
With $\Lgstar(S)$ defined as in Lemma~\ref{lem:fixed-pt-lg}, we set
\begin{equation}\label{eq:minimisers-Sp-eq-S}
    \left\{\begin{aligned}
        & \Sp = S             \\
        &l_g = \ln(\Lgstar(S))  \\
        &l_o = \ln\left(\Lf - \frac{\de \, S}{\Abf} - \Lgstar(S)\right)    \\
        &\kp = \ln(\ab \tY(K, S, e^{l_o}, \frac{\de \, S}{\Abf}, \Lgstar(S)))
    \end{aligned}\right.
\end{equation}
with the Lagrange multipliers
\begin{equation}\label{eq:L-mult-Sp-eq-S}
\left\{\begin{aligned}
    \eta &= 0
    \\
    \lambda &= \lambda(S)= \frac{(1-\alpha-\nu)}{(1-\ab)(\Lf - \frac{\de \, S}{\Abf}- \Lgstar(S))}
    \\
    \mu  &= \mu(S) =  \frac{\nu \kappab (\de \, S)^{\rho-1}}{(1-\ab)(\kappab (\de \, S)^{\rho} + \kappag \Agf^{\rho} \Lgstar(S)^{\rho})}+\beta \fp(S)- \frac{\lambda(S)}{\Abf}
    \\
    \zeta_1 & =\zeta_2= \zeta_3 = \zeta_4 = 0.
\end{aligned}\right.
\end{equation}

\noindent \emph{Step 7. Verification of the slackness conditions~\eqref{eq:complementary-slackness} relative to Problem~\eqref{eq:dual-problem}-\eqref{eq:dual-function} and the positivity of the Lagrange multipliers~\eqref{eq:L-mult-Sp-eq-S} in the case $S<\Sigma$}\\
Let $\rho<0$. Let $\varepsilon=\min\{\varepsilon_0,\Sigma/2\}$ be the threshold fixed in Remark~\ref{rem:constants-order}. By~\eqref{eq:lower-g-small-S} and the last inequality in Assumption~\ref{assum:stationary-regime}(ii), for any $S\in(0,\varepsilon]$,
\[
    \Lgstar(S)\ \ge\ \theta\,S^{\frac{\rho}{\rho-1}},\qquad S\in(0,\varepsilon].
\]
By Lemma~\ref{lem:limits-Lg-S}, and recalling the definition of $\mg$ in~\eqref{eq:def-mg},
we have
\[
    \Lgstar(S)\geq \mg,
    \qquad S\in[\varepsilon,\Sigma].
\]
By Assumption~\ref{assum:stationary-regime}(ii), we have \(\uLg\leq\mg\). Hence
\[
    \Lgstar(S)\geq \uLg,
    \qquad S\in[\varepsilon,\Sigma].
\]
Combining the two regions yields
\[
    \Lgstar(S)\ \ge\ \min\!\big\{\theta\,S^{\frac{\rho}{\rho-1}},\,\uLg\big\},\qquad S\in(0,\Sigma),
\]
which verifies the slackness condition.
In addition, we have 
\[
    e^{l_b} = \frac{\de \, S}{\Abf} > b\,S \geq \min\{b\,S, \uLb \},
\]
using $b<\de/\Abf$ from Assumption~\ref{assum:stationary-regime}(ii). By Lemma~\ref{lem:mu-decreasing-rho-neg} below, for \(\rho<0\), the multiplier \(\mu(S)\) given in~\eqref{eq:L-mult-Sp-eq-S} is positive for $S\in(0,\Sigma)$.

\medskip In conclusion, for $\rho<0$ and all $S<\Sigma$, the variables in~\eqref{eq:minimisers-Sp-eq-S} paired with the Lagrange multipliers~\eqref{eq:L-mult-Sp-eq-S} satisfy the first-order conditions~\eqref{eq:foc-L-1} as well as the complementary slackness conditions~\eqref{eq:complementary-slackness} relative to Problem~\eqref{eq:dual-problem}-\eqref{eq:dual-function}. Therefore, by the saddle-point argument of Remark~\ref{rem:kkt-sufficiency}, they are a solution to the primal problem~\eqref{eq:log-optim}-\eqref{eq:constraints}.

\begin{lemma}\label{lem:mu-decreasing-rho-neg}
    If $\rho < 0$, then the map $\mu(\cdot)$ defined in~\eqref{eq:L-mult-Sp-eq-S} is decreasing on $\left(0, \Sigma\right]$ and, for all $0<S\leq\Sigma$, one has
    \[
        \mu(S)\geq 0.
    \]
\end{lemma}
\begin{proof}

Set $a:=1-\ab$ and $B:=1-\beta(1-\de)$. For $0<S<\Sigma$, define
\[
 q(S):=\ln\!\big(\Aof\Lof(S)^{1-\alpha-\nu}E(S)^\nu\big),
 \qquad H:=\ab\ln(\ab)+a\ln(a).
\]
Since $\Abf\Lbf(S)=\de S$, the damage term in~\eqref{eq:f} simplifies to $\gammaf S$, and hence
\[
 \f(S)=\frac{H+q(S)-\gammaf S}{a(1-\beta)},
 \qquad q'(S)=a(1-\beta)\fp(S)+\gammaf.
\]
Introduce
\[
 M_b(S):=\frac{\nu\kappab\Abf^\rho\Lbf(S)^{\rho-1}}{E(S)^\rho},
 \quad M_g(S):=\frac{\nu\kappag\Agf^\rho\Lgstar(S)^{\rho-1}}{E(S)^\rho},
 \quad M_o(S):=\frac{1-\alpha-\nu}{\Lof(S)}.
\]
By the defining equation~\eqref{eq:fixed-pt-lg}, $M_g(S)=M_o(S)$. Using $\Lbp=\de/\Abf$ and $\Lop=-\de/\Abf-\Lgsp$, we obtain
\[
 \begin{aligned}
 q'(S)&=M_o(S)\Lop(S)+M_b(S)\Lbp(S)+M_g(S)\Lgsp(S)\\
 &=\frac\de{\Abf}\bigl(M_b(S)-M_o(S)\bigr).
 \end{aligned}
\]
The definition~\eqref{eq:L-mult-Sp-eq-S} gives $\lambda(S)=M_o(S)/a$ and
\[
 \mu(S)=\frac{M_b(S)-M_o(S)}{a\Abf}+\beta\fp(S)
       =\frac{q'(S)}{a\de}+\beta\fp(S).
\]
Substituting the preceding expression for $q'$ yields the exact identity
\begin{equation}\label{eq:mu-fprime-identity}
 \de\,\mu(S)=B\fp(S)+\frac{\gammaf}{a},\qquad 0<S<\Sigma.
\end{equation}
Differentiating, we find
\begin{equation}\label{eq:mu-prime}
 \mup(S)=\frac{B}{\de}\fs(S)\le0,
\end{equation}
where Lemma~\ref{lem:fp-decreasing} gives $\fs(S)\le0$ without using the sign of $\mu$. In fact, its weighted-variance decomposition gives $\fs(S)<0$: vanishing of both the squared weighted mean and the variance would force $\Lbp(S)/\Lbf(S)=0$, whereas $\Lbp(S)/\Lbf(S)=1/S$. Thus $\mu$ is strictly decreasing on $(0,\Sigma)$. Its defining expression and Lemma~\ref{lem:f-is-diff-Sigma} also ensure continuity up to $\Sigma$.

To compute the endpoint value, we use
\eqref{eq:L-mult-Sp-eq-S} at \(S=\Sigma\) together with
Lemma~\ref{lem:f-is-diff-Sigma}, which gives
\[
    \mu(\Sigma)=\frac{\nu \kappab (\de \Sigma)^{\rho-1}}{(1-\ab) E(\Sigma)^{\rho}}+\beta \fp(\Sigma)- \frac{\lambda(\Sigma)}{\Abf}.
\]
Using~\eqref{eq:L-mult-Sp-eq-S} and~\eqref{eq:fp-Sigma}, we have
\[
      \fp(\Sigma) = -\frac{\gammaf}{(1-\beta(1-\de))(1-\ab)} \quad \mbox{ and } \quad \lambda(\Sigma)= \frac{(1-\alpha-\nu)}{(1-\ab)(\Lf - \elb- \elg)},
\]
\noindent which implies
\begin{equation}\label{eq:mu:Sigma}
    \mu(\Sigma) = \frac{\nu \kappab (\de \Sigma)^{\rho-1}}{(1-\ab)E(\Sigma)^{\rho}}-\frac{\beta\gammaf}{(1-\beta(1-\de))(1-\ab)}- \frac{(1-\alpha-\nu)}{\Abf(1-\ab)(\Lf - \elb- \elg)}.
\end{equation}
The second line of~\eqref{eq:lb-lg-Sigma} yields 
\[
    \frac{1-\alpha-\nu}{\Lf-\elb-\elg}=\frac{\nu \kappag \Agf^{\rho} \elg^{\rho-1}}{E(\Sigma)^{\rho}}.
\]
Plugging the previous identity into~\eqref{eq:mu:Sigma} and using the first line of~\eqref{eq:lb-lg-Sigma} eventually gives
\[
    \mu(\Sigma) = 0.\qedhere
\]
\end{proof}

\subsection{Proof of Proposition~\ref{prop:V-ans-solves-BE} \texorpdfstring{($\Vans$ solves the Bellman equation~\eqref{eq:BE})}{(Vans solves the Bellman equation)}}
\label{subs:Bellman-verif} 
Let $K>0$, $S>0$ and $\rho<0$. We consider the candidate controls $(\Lbf,\Lgf,\Lof,\Cf)$ given in Table~\ref{tab:optimal-controls}, which produce the next states
\[
    \Kp=\ab\,\tY(K,S), \qquad \Sp=(1-\de)S+\Abf\Lbf(S).
\]
We then check the identity
\[
    \ln(\Cf)+\beta \Vans(\Kp,\Sp) =\Vans(K,S).
\]

\subsubsection{\texorpdfstring{Verification of the Bellman equation~\eqref{eq:BE} for $V=\Vans$ and $S<\Sigma$.}{Verification of the Bellman equation for V=Vans and S<Sigma.}}
For $S < \Sigma$, the optimizers are given by
\[
    \Lbf(S)=\frac{\de \, S}{\Abf} \sp \Lgf(S)=\Lgstar(S)
    \sp \Lof=\Lf-\frac{\de \, S}{\Abf} - \Lgstar(S)
    \sp \Cf=(1-\ab)\,\tY(K,S).
\]
Therefore, we have $\Sp=S$ and thus
\begin{align*}
    & \ln(\Cf)+ \beta \Vans(\Kp, \Sp) 
     = \ln((1-\ab)\,\tY(K, S)) + \frac{\ab \ln(\ab \tY)}{1-\ab} + \beta \f(S) \\
    &= \frac{\ln((1-\ab)^{1-\ab}(\ab)^{\ab})}{1-\ab} + \frac{\ln(\tY(K, S))}{1-\ab} +  \frac{\beta}{{(1-\ab)(1-\beta)}} \Big[ \ln\left((\ab)^{\ab}(1-\ab)^{1-\ab}\right) + 
    \\
    &\ln\left(\Aof \Lof(S)^{1-\alpha-\nu} E(S)^{\nu}\right) - \frac{\beta\gammaf\Abf \Lbf(S) + (1-\beta)\gammaf S}{1-\beta(1-\de)} \Big]
    \\
    &= \frac{\ln((1-\ab)^{1-\ab}(\ab)^{\ab})}{(1-\ab)(1-\beta)}+\frac{\alpha\ln(K)}{(1-\ab)}  +\frac{\ln\left(\Aof \Lof(S)^{1-\alpha-\nu} E(S)^{\nu}\right)}{(1-\ab)(1-\beta)} -\frac{\gammaf S }{1-\ab} 
    \\
    &- \frac{\beta}{{(1-\ab)(1-\beta)}}\frac{\beta\gammaf\de \, S + (1-\beta)\gammaf S}{1-\beta(1-\de)} 
    \\
    &= \frac{\ln((1-\ab)^{1-\ab}(\ab)^{\ab})}{(1-\ab)(1-\beta)}+\frac{\alpha\ln(K)}{(1-\ab)}  +\frac{\ln\left(\Aof \Lof(S)^{1-\alpha-\nu} E(S)^{\nu}\right)}{(1-\ab)(1-\beta)} -\frac{\gammaf S }{1-\ab} 
    \\
    &- \frac{\beta}{{(1-\ab)(1-\beta)}}\frac{(1-\beta(1-\de))\gammaf S}{1-\beta(1-\de)} 
    \\
    &=  \frac{\ln((1-\ab)^{1-\ab}(\ab)^{\ab})}{(1-\ab)(1-\beta)}+\frac{\alpha\ln(K)}{(1-\ab)}  +\frac{\ln\left(\Aof \Lof(S)^{1-\alpha-\nu} E(S)^{\nu}\right)}{(1-\ab)(1-\beta)} - \frac{\gammaf S}{{(1-\ab)(1-\beta)}}.
\end{align*}
We conclude that
\begin{align*}
     \ln(\Cf)+ \beta \Vans(\Kp, \Sp) = \frac{\alpha\ln(K)}{(1-\ab)} + \f(S) = \Vans(K,S).
\end{align*}

\subsubsection{\texorpdfstring{Verification of the Bellman equation~\eqref{eq:BE} for $S\geq\Sigma$.}{Verification of the Bellman equation for S>=Sigma.}}
For $S \geq \Sigma$, the optimizers are given by
\[
    \Lbf(S)=\elb \sp \Lgf(S)=\elg 
    \sp \Lof=\Lf-(\elb+\elg) 
    \sp \Cf=(1-\ab)\,\tY(K,S).
\]
The next state values are given by
\[
    \Kp=\ab \tY(K,S) \sp \Sp=(1-\de)S+\Abf\,\elb.
\]
Expanding $\ln(\Cf)+\beta\Vans(\Kp,\Sp)$ as in the case $S<\Sigma$ yields
\begin{equation}\label{step:expansion:vans}
\begin{aligned}
    \ln(\Cf)+\beta \Vans(\Kp,\Sp) &= \frac{1}{1-\ab}\ln((\ab)^{\ab}(1-\ab)^{1-\ab})
    + \frac{\alpha}{1-\ab}\ln(K) \\
    & + \frac{1}{1-\ab}\ln\!\big(\Aof \Lof(S)^{1-\alpha-\nu}E(S)^\nu\big) 
    - \frac{\gammaf S}{1-\ab}
    + \beta \f(\Sp).
\end{aligned}
\end{equation}
Recall that 
\begin{multline*}
     \f(S) = \frac{1}{(1-\ab)(1-\beta)}\Big[
    \ln\!\big((\ab)^{\ab}(1-\ab)^{1-\ab}\big)
    +\ln\!\big(\Aof \Lof(S)^{1-\alpha-\nu} E(S)^{\nu}\big)
    \\
    -\frac{\beta\gammaf\Abf \elb + (1-\beta)\gammaf S}{1-\beta(1-\de)}
    \Big].
\end{multline*}
When \emph{$S\ge\Sigma$}, we have $\Sp =  (1-\de)S+\Abf \elb$. By~\eqref{eq:Sp-ge-Sigma}, $\Sp-\Sigma=(1-\de)(S-\Sigma)\ge0$, with equality when $S=\Sigma$. Therefore,
\begin{multline*}
     \f(\Sp) 
     = \frac{1}{(1-\ab)(1-\beta)}\Big[
    \ln\!\big((\ab)^{\ab}(1-\ab)^{1-\ab}\big)
    +\ln\!\big(\Aof \elo^{1-\alpha-\nu} (\kappab\Abf^\rho\elb^\rho+\kappag\Agf^\rho\elg^\rho)^{\frac{\nu}{\rho}}\big)
    \\
    -\frac{\beta\gammaf\Abf \elb + (1-\beta)\gammaf ((1-\de)S+\Abf \elb)}{1-\beta(1-\de)}\Big].
\end{multline*}
To make the signs explicit, set $a:=1-\ab$, $B:=1-\beta(1-\de)$ and
\[
 \mathcal H:=\ln\!\big((\ab)^{\ab}(1-\ab)^{1-\ab}\big)
       +\ln\!\big(\Aof\elo^{1-\alpha-\nu}{\Elf}^\nu\big).
\]
On this branch, the expression above reads
\[
 \f(\Sp)=\frac{\mathcal H}{a(1-\beta)}
   -\frac{\beta\gammaf\Abf\elb}{a(1-\beta)B}
   -\frac{\gammaf\Sp}{aB}.
\]
Substituting this into~\eqref{step:expansion:vans}, with $\Sp=(1-\de)S+\Abf\elb$, gives
\begin{align*}
 \ln(\Cf)+\beta\Vans(\Kp,\Sp)
 &=\frac\alpha a\ln(K)+\frac{\mathcal H}{a}-\frac{\gammaf S}{a}
   +\frac{\beta\mathcal H}{a(1-\beta)}\\
 &\quad-\frac{\beta^2\gammaf\Abf\elb}{a(1-\beta)B}
   -\frac{\beta\gammaf[(1-\de)S+\Abf\elb]}{aB}\\
 &=\frac\alpha a\ln(K)+\frac{\mathcal H}{a(1-\beta)}
   -\frac{\gammaf S}{a}-\frac{\beta\gammaf(1-\de)S}{aB}
   -\frac{\beta\gammaf\Abf\elb}{a(1-\beta)B}\\
 &=\frac\alpha a\ln(K)+\frac{\mathcal H}{a(1-\beta)}
   -\frac{\gammaf S}{aB}
   -\frac{\beta\gammaf\Abf\elb}{a(1-\beta)B}\\
 &=\frac\alpha a\ln(K)+\f(S)=\Vans(K,S).
\end{align*}
Here the penultimate equality uses $B+\beta(1-\de)=1$.

\subsection{Proof of Proposition~\ref{prop:Vlf}
\texorpdfstring{{($\Vbau$ is the solution to the social planner's problem in the unconstrained regime)}}
{(Vunr is the solution to the social planner's problem in the unconstrained regime)}}
\label{subs:proof-unreg}
\begin{proof}
We first verify one-period optimality. Relative to the regulated problem, the constraint $\Sp\le S$ is absent and the brown and green labor lower bounds are constant. Take $\mu=0$ and $\zeta_1=\cdots=\zeta_4=0$. The first-order conditions give $\Kp=\ab\tY$ and system~\eqref{eq:system-lb-lg-general} with
\[
 c=\frac{\beta\gammaf\Abf}{(1-\ab)[1-\beta(1-\de)]},
\]
whose solution is $(\elb,\elg)$ by Lemma~\ref{lem:system-lb-lg-general}; set $\elo=\Lf-\elb-\elg$. The savings and labor lower bounds are satisfied by Assumption~\ref{assum:stationary-regime}, with zero multipliers even if equality holds. The labor multiplier is positive, and the labor resource constraint binds. Since $\flf$ is affine in $S$, the convexity and saddle-point sufficiency argument of Lemma~\ref{lem:convexity} and Remark~\ref{rem:kkt-sufficiency} applies with $\flf$ in place of $\f$ and with the carbon constraint removed. Thus these controls attain the Bellman maximum. Direct substitution of~\eqref{eq:flf} and $\Sp=(1-\de)S+\Abf\elb$ gives the Bellman identity for $\Vbau$.

To pass to the infinite horizon, fix an arbitrary admissible policy. The proof of Lemma~\ref{lem:S-bounds} uses only the stock dynamics and $0<L_{b,u}\le L$, so it also applies without the stock constraint. In particular,
\[
 0<S_u\le\overline S:=S_0+\frac{\Abf\Lf}{\de}.
\]
By monotonicity of the CES composite and the constant labor lower bounds,
\[
 0<E_-:=\bigl[\kappab(\Abf\uLb)^\rho
                 +\kappag(\Agf\uLg)^\rho\bigr]^{1/\rho}
 \le E_u\le E_+:=\Lf(\kappab\Abf^\rho+\kappag\Agf^\rho)^{1/\rho}.
\]
Writing $x_u=\ln(K_u)$, the inequalities $sY_u\le K_{u+1}<Y_u$ imply
\[
 D_-+\alpha x_u\le x_{u+1}\le D_++\alpha x_u,
\]
where the finite constants may be chosen as
\[
 \begin{aligned}
 D_-&=\ln(s)-\gammaf\overline S+\ln(\Aof)
          +(1-\alpha-\nu)\ln(\uLo)+\nu\ln(E_-),\\
 D_+&=\ln(\Aof)+(1-\alpha-\nu)\ln(\Lf)+\nu\ln(E_+).
 \end{aligned}
\]
Iteration therefore yields, uniformly in $u$ and over admissible policies from $(K_0,S_0)$,
\[
 \underline x:=\min\left\{x_0,\frac{D_-}{1-\alpha}\right\}
 \le x_u\le
 \overline x:=\max\left\{x_0,\frac{D_+}{1-\alpha}\right\}.
\]
Since $\flf$ is affine and $S_u$ is bounded, $\Vbau(K_u,S_u)$ is bounded and hence
\[
 \lim_{u\to\infty}\beta^u\Vbau(K_u,S_u)=0.
\]
Moreover, $\ln(C_u)\le\ln(Y_u)\le D_++\alpha\overline x$, so
\[
 \sum_{u=0}^\infty\beta^u\max\{0,\ln(C_u)\}
 \le\frac{\max\{0,D_++\alpha\overline x\}}{1-\beta}<\infty.
\]
Thus every discounted utility sum has a limit in the extended real line. Summing the Bellman inequalities gives
\[
 \sum_{u=0}^N\beta^u\ln(C_u)
 \le\Vbau(K_0,S_0)-\beta^{N+1}\Vbau(K_{N+1},S_{N+1}).
\]
Passing to the limit proves that $\Vbau$ bounds the utility of every admissible policy from above. Under the candidate feedback controls these are equalities, so the limit equals $\Vbau(K_0,S_0)$. This establishes both the value and attainment of the maximum.
\end{proof}

\subsection{Derivation of~\texorpdfstring{\eqref{eq:tau-scc}}{(\ref{eq:tau-scc})}}\label{subs:tau-scc}
Assume $V_t$ is differentiable in $S$, and consider the Lagrangian of the problem at date~$t$, written as in~\eqref{eq:lagrangian} with $V_{t+1}$ in place of $\Vans$, and assume the multipliers $\eta,\zeta_1,\dots,\zeta_4$ are zero at the optimum, as in Subsection~\ref{subs:kkt}.
$\tY_t$ depends on $S$ directly through damages and on $(S,\Sp)$ through emissions $\Sp-(1-\de)S$, so that
\[
    \partial_S \tY_t=-\gamma_t\tY_t-(1-\de)\,\partial_{\Sp}\tY_t .
\]
By the envelope theorem,
\[
    -\partial_S V_t  =\frac{\gamma_t\tY_t}{C_t}+(1-\de)\frac{\partial_{\Sp}\tY_t}{C_t}-(1-\de)\frac{\lambda_t}{A_{b,t}}-\mu_t .
\]
The first-order condition in $\Sp$ gives
\[
    \frac{\lambda_t}{A_{b,t}}=\frac{\partial_{\Sp}\tY_t}{C_t}+\beta\,\partial_S V_{t+1}-\mu_t .
\]
Substituting and multiplying by $C_t$ yields
\[
    \chi_t=\gamma_t\tY_t-\de\, C_t\mu_t+\beta(1-\de)\frac{C_t}{C_{t+1}}\,\chi_{t+1}.
\]
Iterating forward, with $\beta^{n}(1-\de)^{n}C_t\,\partial_S V_{t+n}\to 0$, gives
\[
    \chi_t=C_t\sum_{u\ge t}\beta^{u-t}(1-\de)^{u-t}\Big(\frac{\gamma_u\tY_u}{C_u}-\de\,\mu_u\Big),
\]
and the damage terms $\gamma_u\tY_u/C_u$ sum to $\mathrm{SCC}_t$ by~\eqref{eq:def-scc}.

\clearpage

\section*{Declaration of generative AI and AI-assisted technologies used in the manuscript preparation process}
The authors used Claude Opus 5.5 (Anthropic) to assist with manuscript review and identify potential mathematical, numerical and bibliographic inconsistencies. All suggestions were independently assessed by the authors, who determined the final revisions and remain responsible for the manuscript's accuracy and conclusions.

\printbibliography

\end{document}